\documentclass[10pt,letterpaper,twocolumn]{article}

\usepackage[margin=0.75in,columnsep=0.24in]{geometry}
\usepackage[T1]{fontenc}
\usepackage[utf8]{inputenc}
\usepackage{amsmath,amsthm}
\usepackage{newtxtext,newtxmath}
\usepackage[table]{xcolor}
\usepackage{microtype}
\usepackage{graphicx}
\usepackage{booktabs,tabularx,array,multirow,threeparttable}
\usepackage{float}
\usepackage[font=small,labelfont=bf]{caption}
\usepackage{subcaption}
\usepackage[ruled,vlined]{algorithm2e}
\usepackage{siunitx}
\usepackage{listings}
\usepackage{etoolbox,xspace,textcomp,newunicodechar}
\usepackage[numbers,sort&compress]{natbib}
\usepackage[hidelinks]{hyperref}

\newunicodechar{≈}{\ensuremath{\approx}}
\newunicodechar{̇}{}
\newunicodechar{−}{\textminus}
\newunicodechar{≥}{\ensuremath{\geq}}

\title{\textbf{DAFEX: Direction-Aware Behavioral Filtering and\\
Statistical Fingerprinting in Android System Call Analysis}}

\author{
Faseela M H\thanks{
Corresponding author: faseela.phd2104@iiitkottayam.ac.in.
\protect\newline
The final published version of this article appears in
\textit{Journal of Information Security and Applications},
99 (2026), 104437.
\protect\newline
DOI: \protect\url{https://doi.org/10.1016/j.jisa.2026.104437}.
}
\and
Manjith B C
}
\date{\small Indian Institute of Information Technology Kottayam\\
Department of Computer Science and Engineering -- Cybersecurity\\
Kottayam, 686635, Kerala, India\\[2pt]
\texttt{faseela.phd2104@iiitkottayam.ac.in}\quad
\texttt{manjithbc@iiitkottayam.ac.in}}

\begin{document}
\maketitle

\begin{abstract}

Behavioral analysis through system call monitoring provides
a robust basis for dynamic Android malware detection.
However, many benign applications exhibit malicious-like
behaviors within datasets, thereby degrading model
reliability and limiting practical deployment.
We propose \textbf{DAFEX}
(\textbf{D}irection-\textbf{A}ware \textbf{F}eature
\textbf{EX}ceedance), a \textbf{statistical filtering
framework} designed to improve the reliability and
trustworthiness of behavioral malware detection systems.
DAFEX models system call sequences using interpretable
statistical descriptors. These include entropy, burstiness,
volatility, and suspicious call ratios that capture
behavioral irregularities. It employs a direction-aware
percentile thresholding mechanism with a $k$-of-$n$
voting scheme to eliminate benign samples that exhibit
malware-like statistical patterns. The approach quantifies
the impact of filtering through \textit{discriminative gap},
\textit{effect size}, and \textit{bootstrap stability}
metrics. Experiments on 5,820 Android applications
demonstrate that a moderate configuration
($k = 3$, $P_{80}$) provides the best trade-off between
benign pruning and malware coverage, improving both
detection accuracy and dataset integrity. Combining
interpretability, efficiency, and statistical rigor,
DAFEX offers a lightweight, explainable enhancement to
behavioral security pipelines, especially for Android
and Internet of Things environments.

\end{abstract}

\section{Introduction}
Android remains a primary target for mobile and embedded malware due to its global prevalence, open-source architecture, and heterogeneous third-party application ecosystem \cite{1}. The growing integration of Android within the Internet of Things (IoT) devices, such as smart home controllers, connected sensors, unmanned aerial vehicles, and edge gateways, has further expanded the attack surface. This expansion enables large-scale adversarial activities, including data exfiltration, privilege escalation, and persistent control. These evolving threats demand \textbf{dependable and interpretable security mechanisms} to maintain trust, forensic traceability, and decision transparency in real-world deployments.

Static~\cite{26,27} and dynamic~\cite{29} malware detection methodologies have significantly advanced. However, adversaries continue to evade these systems through code obfuscation, repackaging, and polymorphic transformations \cite{2}. Static approaches often fail to detect latent malicious logic, as they operate without observing code execution in context. Consequently, they are unable to capture runtime-dependent behaviors, conditional payloads, or late-bound malicious operations. In contrast, dynamic analysis, particularly \textit{system call-based behavioral simulation}, provides deeper visibility into an application's runtime behavior \cite{5}. This approach thus remains flexible and adaptable, a foundation for future detection techniques.

Despite these strengths, the dependability of dynamic pipelines remains constrained by several practical challenges \cite{3} \cite{4}. Dynamic malware detectors that rely on deep learning models often behave as opaque black boxes \cite{30}, limiting forensic interpretability and trust. Moreover, benign applications frequently exhibit bursty execution, high-entropy call sequences, or low-level kernel interactions that resemble malicious behavior. These behaviour overlaps increase false positive rates and reduce generalization to unseen threats \cite{31}, particularly in mission-critical environments where decision transparency is essential. A further concern arises from the quality of behavioral datasets themselves \cite{36}\cite{37}. Factors such as behavioral noise \cite{38}, mislabeled samples \cite{39} \cite{40}, and artifacts introduced by emulation environments directly affect the \textit{trustworthiness of AI-driven defense systems}. False positives can trigger unnecessary incident responses, while false negatives may allow stealthy intrusions to persist. To support dependable operation, a malware detection pipeline should offer (i) \textit{behavioral interpretability}, (ii) \textit{statistical confidence estimation}, and (iii) \textit{dataset-level sanitization} to eliminate adversarial or mislabeled noise.

To address these challenges, we propose a novel framework that is \textbf{interpretable}, \textbf{statistically verifiable}, and \textbf{simulation-aware}, aimed at improving dataset integrity and detection robustness. To the best of our knowledge, this is the first work to integrate interpretable system call descriptors with a direction-aware statistical filtering mechanism, offering a principled approach to enhance trust, explainability, and reliability in behavioral malware detection. \textbf{DAFEX} (\textbf{D}irection-\textbf{A}ware \textbf{F}eature \textbf{EX}ceedance), presents a transparent, statistically grounded solution to behavioral dataset sanitization, bridging the gap between conventional detection pipelines and explainability-driven security analytics.

\subsection{Contributions}
The main contributions of this work are as follows:

\begin{itemize}
    \item \textbf{Suspicious system call discovery:} We identify a compact, high-signal subset of system calls that are highly discriminative of malware using log-odds ratios (LOR), confidence intervals, and false discovery rate (FDR) correction.  
    \item \textbf{Interpretable behavioral descriptors:} We define transparent, statistically grounded features, including suspicious presence ratio, entropy, burstiness, and skewness for explainable malware-behavior characterization.
    \item \textbf{DAFEX framework:} Introduction of \textbf{DAFEX}\\(\textit{Direction-Aware Feature Exceedance}), a percentile-based anomaly filtering mechanism using a $k$-of-$n$ exceedance voting rule, where $k$ is the number of features exceeding their respective thresholds, and $n$  is the total number of interpretable statistical descriptors considered in the filtering process. This framework aims to remove benign traces mimicking malicious activity.
    \item \textbf{Discriminative gap and stability analysis:} We quantify dataset filtering impact using discriminative gap, ROC AUC, and bootstrap stability metrics to assess robustness and separability.  
    \item \textbf{Deployment readiness:} We demonstrate DAFEX as a lightweight, efficient, and interpretable enhancement for Android and IoT malware detection pipelines.
    \item \textbf{Simulation-aware integration:} DAFEX functions as a simulation-informed trace sanitization tool that models dynamic system behavior, reinforcing dataset quality and improving downstream classifier robustness.
\end{itemize}

The remainder of this paper is organized as follows. Section~\ref{sec:2} reviews related work on behavioral and system call-based malware detection. Section~\ref{sec:3} introduces the proposed \textbf{DAFEX} framework, detailing its statistical foundation, feature engineering process, and direction-aware filtering mechanism. Section~\ref{sec:4} describes the experimental setup and dataset configuration. Section~\ref{sec:5} presents the results and comparative evaluations with baseline filtering methods. Section~\ref{sec:6} discusses broader implications, limitations, and deployment considerations. Finally, Section~\ref{sec:7} concludes the paper and outlines future research directions.

%@@@@@@@@@@@@@@@@@@@@ Related work @@@@@@@@@@@@@@@@@@@@@@@@@@@@@@ 
\section{Related work}
\label{sec:2}
System call-based behavioral analysis remains one of the most effective paradigms for dynamic Android malware detection. Its primary strength lies in its ability to observe low-level kernel interactions that are difficult to obfuscate through static techniques. However, much prior research emphasized raw classification accuracy over interpretability, robustness, and dataset integrity, factors that are crucial for real-world, security-sensitive environments.

Early works such as Crowdroid \cite{6} pioneered cloud-assisted dynamic monitoring by clustering system call frequencies from running Android applications. Although achieving accuracies between 85\% and 100\%, these approaches relied solely on frequency statistics and ignored the sequential and contextual relationships among system calls. Subsequent extensions employed TF–IDF and histogram-based models to improve scalability, yet remained insensitive to execution order and semantic dependencies, limiting generalization against obfuscated or previously unseen malware variants. Probabilistic approaches attempted to address this by modeling sequential dependencies. For instance, \cite{19} represented system call traces using first-order ergodic Markov chains, showing that Android malware families exhibit stable transition dynamics. Despite reporting 95\% accuracy under class imbalance, their model primarily captured intra-family similarities and did not explicitly identify benign samples that mimic malicious behaviors, thereby restricting its generalizability. Graph-based representations have further enriched behavioral modeling. GSDroid \cite{18} applied graph signal processing to encode system call dependencies into low-dimensional embeddings, achieving 99\% accuracy with a Random Forest classifier. Likewise, a Tree-Augmented Na\"{i}ve Bayes model \cite{17} combined static and dynamic features to mitigate feature correlation, reaching 97\% accuracy. However, both methods traded interpretability for compactness and assumed ideal, noise-free datasets, an assumption often violated in real-world scenarios, where benign applications can exhibit irregular or overlapping system call behaviors.

More recently, \cite{35} proposed a lightweight and interpretable machine learning framework for detecting previously unseen obfuscated malware variants. Their method limited training to the five most discriminative memory features identified through Random Forest importance, enabling high interpretability and computational efficiency (average processing time of \SI{5.7}{\micro\second} per file). The model relies on feature-driven generalization and emphasizes post-training adaptability to novel and obfuscated threats, rather than relying on a deep network dependence. \cite{32} developed AIM, the interpretable Android malware detector, which combines neural networks with hybrid (static and dynamic) analysis and a novel application class modeling strategy to improve both detection accuracy and transparency. AIM models each application class through its associated APIs and permissions, facilitating fine-grained localization of malicious components. While the framework achieves high interpretability via neural attention mechanisms, its performance remains strongly dependent on the quality of training labels. Consequently, AIM is vulnerable to degradation under label noise or benign contamination issues that frequently arise in large-scale, real-world Android datasets. Ensemble learning approaches have also been used to improve robustness through feature fusion. For example, \cite{16} combined system call and Binder features using recursive feature elimination with bagging, boosting, and stacking techniques, achieving 98\% accuracy on the CICMalDroid2020 dataset. However, such ensemble models often function as black boxes, offering limited forensic interpretability. Another key contribution addressing data reliability is the Differential Training (DT) framework~\cite{34}, designed to mitigate label noise in deep learning–based malware detection. DT employs a dual-model training scheme that compares loss distributions across two networks trained on distinct subsets, identifying mislabeled samples through loss divergence and Wasserstein distance. Although DT effectively improves robustness to label noise, it remains computationally expensive and model-dependent, requiring repeated training iterations. Furthermore, its loss-based filtering criterion lacks behavioral interpretability.

Deep learning architectures such as CNNs, RNNs, and LSTMs have been widely adopted for learning latent behavioral representations from system call sequences \cite{15}. While these models achieve high detection accuracy, they suffer from high computational cost, lack transparency, and depend on large, cleanly labeled datasets-conditions rarely met in practice. Prior studies \cite{15} have shown that analyzing only the first 3,000 system calls using multilayer perceptrons can yield nearly 99\% accuracy. Yet these models often misclassify benign applications that naturally generate bursty or high-entropy patterns similar to those of malware, resulting in inflated false-positive rates. To overcome these challenges, recent studies have turned toward mitigating label noise and data contamination in Android malware datasets. \cite{33} introduced M {\footnotesize AL}C{\footnotesize LEANSE}, a denoising framework combining uncertainty estimation and unsupervised anomaly detection to handle emergent malware (EM) label noise in deep neural networks. By analyzing temporal inconsistencies across 23,299 samples, they demonstrated that DNNs trained on noisy datasets struggle to differentiate obfuscated malware from benign applications. While M{\footnotesize AL}C{\footnotesize LEANSE} successfully reduces label noise through Bayesian calibration and clustering-based refinement, it remains reliant on complex neural architectures and provides limited interpretability at the behavioral level.

In prior works, a recurring limitation persists. Despite substantial progress in feature modeling and label denoising, most frameworks operate during or after model training and rely on complex neural architectures that implicitly assume dataset reliability. In practice, this assumption rarely holds-benign applications often exhibit partial or transient overlaps with malicious behaviors, introducing both semantic and behavioral label noise that compromises classifier reliability and interpretability.

%\subsection*{Positioning of DAFEX}
%@@@@@@@@@@@@@@@@@@@@@@@@@@@@@@@@ Methodology @@@@@@@@@@@@@@@@@@@@@@@@@@@@@@ 
%@@@@@@@@@@@@@@@@@@@@@@@@@@@@@@@@ Methodology @@@@@@@@@@@@@@@@@@@@@@@@@@@@@@ 
\section{DAFEX Framework}
\label{sec:3}
%@@@@@@@@@@@@@@@@@@@@@@@@@@@@@@@@
This section introduces our proposed method, \textbf{DAFEX}, a statistically interpretable framework designed to enhance the reliability and forensic transparency of Android malware detection. Rather than relying on deep or opaque models, DAFEX integrates a pre-training sanitization layer that operates directly on system call-derived behavioral features. It statistically identifies benign traces that exhibit malware-like patterns and removes them before model training. In doing so, DAFEX enhances dataset purity while maintaining a discriminative balance, emphasizing that data quality, rather than quantity, forms the foundation of robust and interpretable Android malware detection.
 
\begin{figure*}
    \centering
    \includegraphics[width=\linewidth]{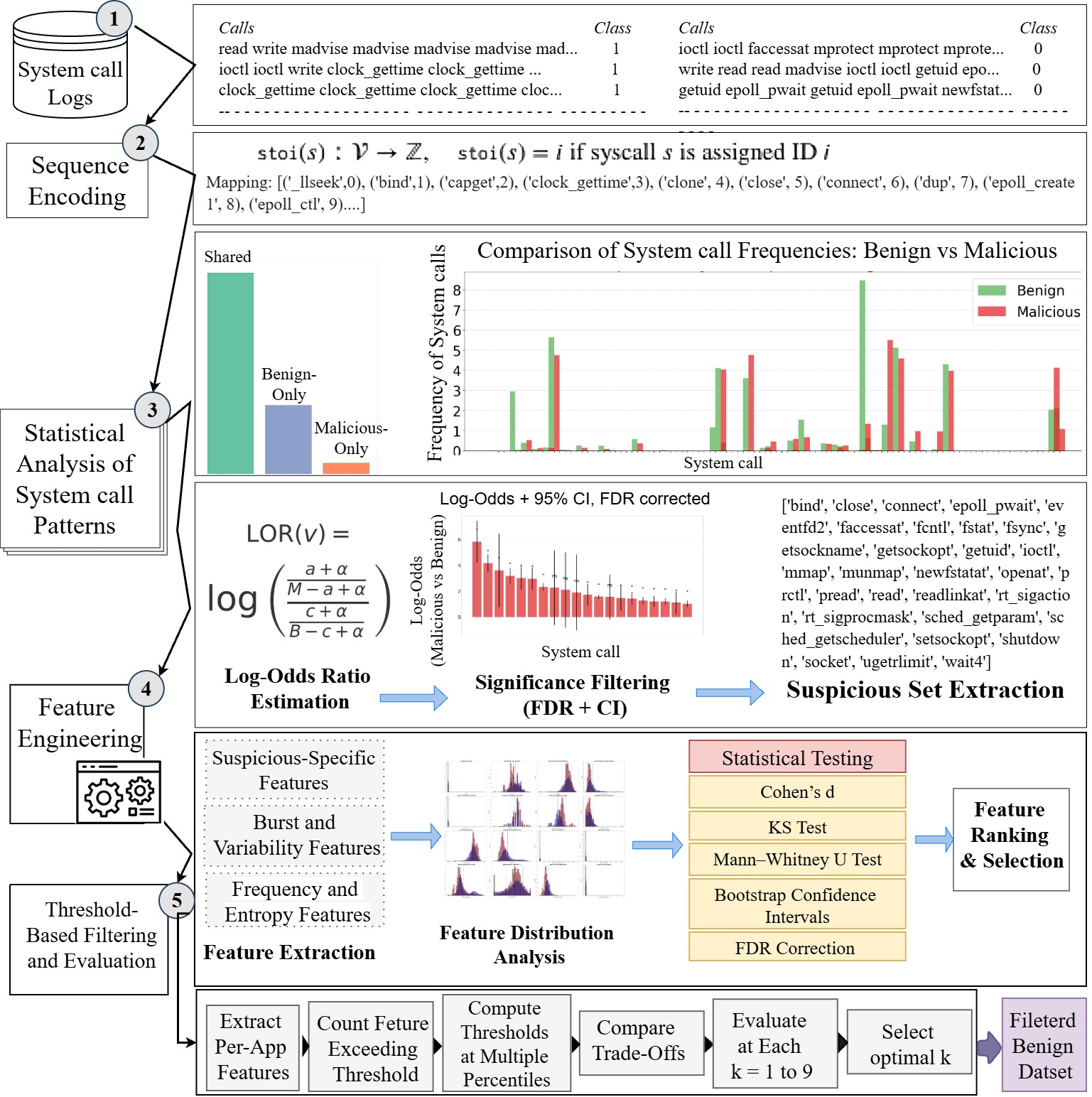}
    \caption{End-to-end workflow for system call-based benign dataset sanitization. 
    \textit{\textbf{(Step 1 \& 2):} Raw system call logs collection, followed by sequence encoding into numerical form. 
    \textbf{(Step 3):} Statistical analysis compares call frequency and presence across classes using LOR with FDR filtering to extract a suspicious call set.
    \textbf{(Step 4):} Features are engineered and ranked using effect sizes and statistical tests. 
    \textbf{(Step 5):} Direction-aware percentile sweeping identifies optimal sanitization thresholds for benign filtering using $k$-of-$n$ voting.}}
    \label{fig:workflow}
\end{figure*}

\paragraph{Positioning of DAFEX}: 
In contrast to traditional learning-based detectors that prioritize model complexity, DAFEX introduces a \textit{data-centric and interpretable} approach. It is characterized by the combination of (i) statistically validated behavioral features and (ii) a direction-aware percentile filtering mechanism that attenuates benign noise while preserving and maintaining authentic behavioral diversity. This dual strategy enables DAFEX to function as a transparent pre-classification layer, strengthening the foundations of behavioral security analytics rather than merely optimizing classifier performance. As illustrated in Figure~\ref{fig:workflow}, the approach enhances dataset integrity and strengthens the dependability of the Android malware dataset through five structured stages of transparent, statistically grounded analysis.

In Stage 1, raw system call traces are collected during controlled application execution. In Stage 2, each trace is tokenized, normalized, and numerically encoded to ensure consistency and statistical comparability. In Stage 3, a log-odds-based statistical profiling procedure identifies system calls that are significantly enriched in malware relative to benign samples, with confidence intervals and FDR correction applied to construct a suspicious call set. In Stage 4, each application is transformed into a 16-dimensional vector of interpretable behavioral descriptors, including entropy, burstiness, skewness, suspicious-call ratios, and frequency irregularity. Finally, in Stage 5, direction-aware thresholding with a $k$-of-$n$ consensus rule is applied, flagging benign traces for removal only when their features consistently exceed malware-aligned percentile thresholds.

This multi-stage design ensures that filtering decisions are both data-driven and interpretable, producing cleaner, benign subsets while maintaining forensic traceability. Unlike generic outlier detectors, DAFEX explicitly models the \textit{direction of deviation} and removes only those benign traces that drift toward the malware distribution. This targeted filtering reduces false positives, preserves benign behavioral diversity, and enhances the reliability of downstream threat analysis. Because DAFEX is computationally lightweight and does not require a learning phase, it is well-suited for on-device or pre-deployment integration within Android and IoT malware detection pipelines.
%@@@@@@@@@@@@@@@@@@@@@@@@

%@@@@@@@@@@@@@@@@@@@@@@@@@@@@@@@@@@@@@@@@@@@@@@@@@@@@@@@@@@@@@@@
%@@@@@@@@@@@@@@@@@@@@@@@@@@@@@@@@ Methodological Framework @@@@@@@@@@@@@@@@@@@@@@@@@@@@@@ 
\subsection{Methodological framework for interpretable dataset filtering}
The methodological foundation of DAFEX is built on reproducible, statistically validated filtering. 
The framework consists of six sequential stages:
\begin{enumerate}
    \item \textbf{Dataset preprocessing}
    \item \textbf{Suspicious system call discovery}
    \item \textbf{Interpretable feature engineering and selection}
    \item \textbf{Threshold-based dataset sanitization}
    \item \textbf{Discriminative gap evaluation}
    \item \textbf{Comparative benchmarking with baseline filtering methods}
\end{enumerate}

Each component reinforces the principles of transparency, statistical validation, and explainability, core requirements for secure, auditable behavioral malware detection.

%@@@@@@@@@@@@@@@@@@@@@@@@@@@@@@@@@@@@@@@@@@@@@@@@@@@@@@@@@@@@@@@@@@@@@@@@@@@@@@@@@@@@@@@@@@@@@@@@@@@@@@@@@@@@@@@@@@@@@@@@@@@@@@@@@@@@@@
\subsubsection{Dataset preprocessing}

Let benign(b) and malicious(m) corpora be defined as:
\[
B = \{ S_1^b, \dots, S_m^b \}, \quad M = \{ S_1^m, \dots, S_n^m \},
\]
where each system calls trace \( S = \langle s_1, \dots, s_L \rangle \) consists of tokens \( s_i \in V \), with \(V\) denoting the global vocabulary:
\[
V = \{ s \mid s \in S_i^b \vee s \in S_j^m \}.
\]
A bijective mapping \texttt{stoi}: \(V \rightarrow \mathbb{Z}\) ensures consistent numerical encoding. All tokens are normalized to harmonize case, remove malformed entries, and standardize formatting, as shown in Algorithm~\ref{alg:preprocess}.

To quantify local randomness within a trace, we compute the windowed Shannon entropy:

\begin{equation}
H_w = -\sum_{s \in V} p_w(s) \log p_w(s),
\label{eq:entropy}
\end{equation}
where \( p_w(\cdot) \) is the empirical frequency within a sliding window of size \( w = 200 \). This localized entropy captures transient irregularities and burst patterns, which are useful for distinguishing benign variability from malicious volatility.

Descriptive metrics such as trace length \( L(S) = |S| \), distinct calls \( D(S) = |\{s \in S\}| \), and vocabulary overlap between benign and malicious sets provide initial statistical indicators of class-specific behavioral traits.

%@@@@@@@@@@@@@@@@@@@@@@@@@@@@@@@@@@@@@@@@@@@@@@@@@@@@@@@@@@@@@@@
%@@@@@@@@@@@@@@@@@@@@@@  Algorithm 1  @@@@@@@@@@@@@@@@@@@@@@@@@@@@@@@@@@@@@@@@@
%@@@@@@@@@@@@@@@@@@@@@@@@@@@@@@@@@@@@@@@@@@@@@@@@@@@@@@@@@@@@@@@
\begin{algorithm}[h]
\caption{Dataset Preprocessing and Normalization}
\label{alg:preprocess}
\KwIn{Raw system call traces from benign apps $\mathcal{B}_{raw}$ and malicious apps $\mathcal{M}_{raw}$}
\KwOut{Normalized sequences $\mathcal{S}$ and global vocabulary $\mathcal{V}$}
\BlankLine
\ForEach{trace $S_i \in \mathcal{B}_{raw} \cup \mathcal{M}_{raw}$}{
  Tokenize raw log: $S_i = \langle s_1, s_2, \dots, s_L \rangle$\;
  Normalize tokens (trim, lowercase, remove malformed entries)\;
}
Construct vocabulary $\mathcal{V} = \bigcup_i S_i$ and define bijections \texttt{stoi}, \texttt{itos}\;
\ForEach{sequence $S_i$}{
  Encode $S_i \leftarrow [\texttt{stoi}(s) \mid s \in S_i, s \in \mathcal{V}]$\;
  Compute local entropy $H_w$ using Eq.~\eqref{eq:entropy}\;
}
\Return $\mathcal{S}$, $\mathcal{V}$, and descriptive statistics $(|S_i|, |V|, H_w)$\;
\end{algorithm}

%@@@@@@@@@@@@@@@@@@@@@@@@@@@@@@@@@@@@@@@@@@@@@@@@@@@@@@@@@@@@@@@
%@@@@@@@@@@@@@@@@@@@@@@@@@@@@@@@@@@@@@@@@@@@@@@@@@@@@@@@@@@@@@@@
%@@@@@@@@@@@@@@@@@@@@@@@@@@@@@@@@@@@@@@@@@@@@@@@@@@@@@@@@@@@@@@@
%@@@@@@@@@@@@@@@@@@@@@@@@@@@@@@@@@@@@@@@@@@@@@@@@@@@@@@@@@@@@@@@

\subsubsection{Suspicious system calls discovery (LOR + FDR)}

To identify system calls that are statistically discriminative between benign and malicious classes, we construct a binary matrix \( X \in \{0,1\}^{(|B|+|M|) \times |V|} \), where \( X_{ij} = 1 \) if system calls \( v_j \) are present in trace \( S_i \).

We then estimate smoothed class-conditional probabilities using Jeffreys prior \cite{8}:
\begin{equation}
\tilde{p}_b(v)=\frac{c_b(v)+\tfrac{1}{2}}{|B|+1},\quad
\tilde{p}_m(v)=\frac{c_m(v)+\tfrac{1}{2}}{|M|+1},
\label{eq:smoothed}
\end{equation}
where \(c_b(v)\) and \(c_m(v)\) are the number of benign and malicious apps, respectively, containing system call \(v\). This smoothing ensures non-zero, symmetric estimates for rare events or low-frequency system calls. The full procedure is outlined in Algorithm~\ref{alg:lor_fdr}.

We compute the LOR:
\begin{equation}
\mathrm{LOR}(v) = \log\frac{\tilde{p}_m(v)}{1 - \tilde{p}_m(v)} - \log\frac{\tilde{p}_b(v)}{1 - \tilde{p}_b(v)}.
\label{eq:lor}
\end{equation}

To assess statistical uncertainty, the variance is:

\begin{equation}
\begin{aligned}
\sigma^2(v)
&= \frac{1}{c_m(v)+\tfrac{1}{2}}
 + \frac{1}{|M|-c_m(v)+\tfrac{1}{2}}\\
&\quad+
\frac{1}{c_b(v)+\tfrac{1}{2}}
 + \frac{1}{|B|-c_b(v)+\tfrac{1}{2}}.
\end{aligned}
\label{eq:variance}
\end{equation}

We then compute the z-score and apply Benjamini–Hochberg FDR correction:
\begin{equation}
z(v) = \frac{\mathrm{LOR}(v)}{\sqrt{\sigma^2(v)}}, \quad p_{\text{FDR}}(v) < \alpha.
\label{eq:zscore}
\end{equation}

Based on significance and directionality, we define:
\begin{equation}
\begin{aligned}
\mathcal{V}_m
&= \left\{v \mid
\mathrm{LOR}(v)>0,\;
p_{\mathrm{FDR}}(v)<\alpha
\right\},\\
\mathcal{V}_b
&= \left\{v \mid
\mathrm{LOR}(v)<0,\;
p_{\mathrm{FDR}}(v)<\alpha
\right\}.
\end{aligned}
\label{eq:sig_system calls}
\end{equation}
%@@@@@@@@@@@@@@@@@@@@@@@@@@@@
%@@@@@@@@@@@@@@@@@@@@@@@@@@@@@@@@@@@@
%@@@@@@@@@@@@@@@@@@@@@@@@@@@@@

%===== Algorithm 2 ===============
%@@@@@@@@@@@@@@@@@@@@@@@@@@@@
%@@@@@@@@@@@@@@@@@@@@@@@@@@@@@@@@@@@@
%@@@@@@@@@@@@@@@@@@@@@@@@@@@@@
%======================== Algorithm 2 ========================

\begin{algorithm}[h]
\caption{Suspicious System Call Discovery via LOR Ratio with FDR}
\label{alg:lor_fdr}
\KwIn{Benign traces $\mathcal{B}$, Malicious traces $\mathcal{M}$, vocabulary $\mathcal{V}$}
\KwOut{Malicious-biased set $\mathcal{V}_m$, benign-biased set $\mathcal{V}_b$}
\BlankLine
\textbf{Initialize:} $\mathcal{V}_m \leftarrow \emptyset$, $\mathcal{V}_b \leftarrow \emptyset$\;

\ForEach{system call $v \in \mathcal{V}$}{
    Count presence across classes:\\
    \hspace{0.5cm} $c_b(v) \leftarrow$ \# benign apps containing $v$;\\
    \hspace{0.5cm} $c_m(v) \leftarrow$ \# malicious apps containing $v$\;
    
    Compute smoothed probabilities:\\
    \hspace{0.5cm} $\tilde{p}_b(v) \leftarrow \frac{c_b(v)+\tfrac{1}{2}}{|\mathcal{B}|+1}$;\\
    \hspace{0.5cm} $\tilde{p}_m(v) \leftarrow \frac{c_m(v)+\tfrac{1}{2}}{|\mathcal{M}|+1}$\;

    Compute LOR and variance:\\
    \hspace{0.5cm} $\mathrm{LOR}(v) \leftarrow 
    \log\!\frac{\tilde{p}_m(v)}{1 - \tilde{p}_m(v)} -
    \log\!\frac{\tilde{p}_b(v)}{1 - \tilde{p}_b(v)}$\;

    \hspace{0.5cm} $\sigma^2(v) \leftarrow$ as in Eq.~\eqref{eq:variance};\\
    \hspace{0.5cm} $z(v) \leftarrow \mathrm{LOR}(v) / \sqrt{\sigma^2(v)}$\;
}
Apply FDR correction at level $\alpha$\;

\ForEach{$v \in \mathcal{V}$}{
    \If{$\mathrm{LOR}(v) > 0$ and $p_{\text{FDR}}(v) < \alpha$}{
        $\mathcal{V}_m \leftarrow \mathcal{V}_m \cup \{v\}$\;
    }
    \If{$\mathrm{LOR}(v) < 0$ and $p_{\text{FDR}}(v) < \alpha$}{
        $\mathcal{V}_b \leftarrow \mathcal{V}_b \cup \{v\}$\;
    }
}
\Return $\mathcal{V}_m$, $\mathcal{V}_b$\;
\end{algorithm}

%@@@@@@@@@@@@@@@@@@@@@@@@@@@@@@@@@@@@@@@@@@@@@@@@@@@@@@@@@@@@@@@@@@@@@@@@@@

\subsubsection{Behavioral feature engineering}
Each trace is transformed into a structured vector of interpretable statistical descriptors that quantify the intensity, structure, and irregularity of suspicious activity. Using the set of suspicious system calls \( \mathcal{V}_m \) identified earlier, we define higher-order features that capture frequency trends, burst dynamics, and localized density patterns.
\paragraph{Key descriptors:}
\begin{equation}
f_1(S) = \frac{|\{ s \in S \mid s \in \mathcal{V}_m \}|}{|S|}, \quad \text{(Suspicious Ratio)}
\label{eq:f1}
\end{equation}

\begin{equation}
f_2(S) = \max\{ k \mid s_i, \dots, s_{i+k-1} \in \mathcal{V}_m \}, \quad \text{(Max Burst)}
\label{eq:f2}
\end{equation}
{\footnotesize
\begin{equation}
f_3(S;w,\theta) = \frac{1}{|S|-w+1} \sum_{i=1}^{|S|-w+1} \mathbb{1}
\left[
\frac{1}{w} \sum_{j=i}^{i+w-1} \mathbb{1}[s_j \in \mathcal{V}_m] > \theta 
\right],
\label{eq:f3}
\end{equation}}

where \( w \) denotes the sliding window size and \( \theta \in [0, 1] \) is the suspicious density threshold. This third feature, \( f_3 \), captures dense local bursts of suspicious activity.

In addition to these primary indicators, we compute statistical descriptors such as:
\begin{itemize}

 \item Entropy and normalized entropy of the full trace
    \item Volatility across sliding windows (std. of local entropy)
    \item Dominant system call ratio
    \item Skewness and burstiness of the frequency distribution
    \item Rare suspicious presence and max run length of repeated calls

\end{itemize}
These features collectively form the application’s behavioral signature \( F(S) \). The complete engineering process is presented in Algorithm~\ref{alg:feature_engineering}.
%@@@@@@@@@@@@@@@@@@@@@@@@@@@@@@@@@@@@@@@@@@@@@@@@@@@@@@@@@@@@@@@@@@@@@@@@@@@@@@@@@@@@@@@@@@@@@@@@@@@@@@@@@@@@@@@@@@@@@@@@@@@@@@@@@@@@@@@@@@@@@@@@@@@@@@@@@@@@@@@@@@@@@@@@@@@@@@@@@@@@@@
%======================== Algorithm 3 ========================

%======================== Algorithm 3 ========================
\begin{algorithm}[h]
\caption{Interpretable Behavioral Feature Engineering}
\label{alg:feature_engineering}
\KwIn{System call trace $S$, suspicious system call set $\mathcal{V}_m$, window size $w$}
\KwOut{Feature vector $F(S)$}
\BlankLine

\textbf{Initialize:}\\
\Indp 
Compute frequency distribution $f(s)$ for all $s \in S$\;
Set total sequence length $L = |S|$ and unique system call count $D = |f|$\;
\Indm

\BlankLine
\textbf{Entropy family:}\\
\Indp 
Compute Shannon entropy: $H(S) = -\sum_{s} p(s)\log_2 p(s)$\;
Normalize: $H_{\text{norm}} = H / \log_2(D + 1)$\;
\For{each sliding window of size $w$}{
    Compute local entropy $H_w(S; w)$\;
}
Compute volatility: $\sigma_H = \mathrm{std}(H_w)$\;
\Indm

\BlankLine
\textbf{Frequency family:}\\
\Indp 
Compute dominant ratio: $r_{\text{dom}} = \max(f(s)) / L$\;
Compute top-2 frequency gap: $\Delta_{(1,2)} = (f_{(1)} - f_{(2)}) / L$\;
\Indm

\BlankLine
\textbf{Suspicious family:}\\
\Indp 
Compute suspicious ratio: $r_s = \frac{|\{ s \in S : s \in \mathcal{V}_m \}|}{L}$\;
Compute distinct suspicious count: $p_s = |\{ s \in \mathcal{V}_m \cap S \}|$\;
\For{each system call $v \in \mathcal{V}_m$}{
    \If{$0 < f(v) < 3$}{
        Increment rare suspicious counter $r_{\text{rare}}$\;
    }
}
\Indm

\BlankLine
\textbf{Shape Family:}\\
\Indp 
Compute burstiness: $B = \mathrm{std}(f) / \mathrm{mean}(f)$\;
Compute skewness: $\mathrm{Skew}(f)$\;
Scan for maximum contiguous burst: $\mathrm{MaxBurst}(S)$\;
\Indm

\BlankLine
\textbf{Aggregation:}\\
\Indp

Construct feature vector:

{\footnotesize
\[
\begin{aligned}
F(S) = [&H_{\mathrm{norm}}, \sigma_H,
r_{\mathrm{dom}},\\
&\Delta_{(1,2)}, r_s, p_s,
r_{\mathrm{rare}}, B,\\
&\mathrm{Skew}(f),
\mathrm{MaxBurst}(S), D]
\end{aligned}
\]
}

\Indm

\Return $F(S)$\;
\end{algorithm}
%============================================================
%@@@@@@@@@@@@@@@@@@@@@@@@@@@@@@@@@@@@@@@@@@@@@@@@@@@@@@@@@@@@@@@@@@@@@@@@@@@@@@@@%@@@@@@@@@@@@@@@@@@@@@@@@@@@@@@@@@@@@@@@@@%@@@@@@@@@@@@@@@@@@@@@@@@@@@@@@@@@@@@@@@@@
%========= Algorithm 4 =============
%=============================================================
\begin{algorithm}[h]
\caption{Statistics-based Feature Selection with FDR and Stability Analysis}
\label{alg:selection_fdr}
\KwIn{Feature matrix $F$, class labels $y$, FDR level $\alpha$, redundancy threshold $\tau$, number of bootstrap resamples $N_{boot}$}
\KwOut{Final feature subset $\mathcal{F}^{\star}$}
\BlankLine

\textbf{Step 1: Effect Size and Statistical Testing}\\
\Indp
\ForEach{feature $f \in F$}{
    Compute Cohen’s effect size $d(f)$ using Eq.~\eqref{eq:cohen}\;
    Conduct two-sample Kolmogorov–Smirnov (KS) test $\rightarrow p_{KS}(f)$\;
    Conduct Mann–Whitney $U$ test $\rightarrow p_U(f)$\;
}
\Indm

\BlankLine
\textbf{Step 2: Multiple Hypothesis Correction}\\
\Indp
Apply Benjamini–Hochberg FDR adjustment to all $p_{KS}(f)$ and $p_U(f)$ values\;
Mark features as significant if 
{\footnotesize
\[
|d(f)| \geq d_0, \quad p_{KS,FDR}(f) < \alpha, \quad p_{U,FDR}(f) < \alpha.
\]}
\Indm

\BlankLine
\textbf{Step 3: Bootstrap-Based stability assessment}\\
\Indp
\ForEach{significant feature $f$}{
    Perform $N_{boot}$ bootstrap resamples of $(F, y)$\;
    Recompute $d^{(b)}(f)$ for each resample $b = 1, \dots, N_{boot}$\;
    Compute variance $\sigma_d^2(f) = \mathrm{Var}\{ d^{(b)}(f) \}$\;
    \If{$\sigma_d^2(f)$ exceeds stability threshold}{
        Mark $f$ as unstable and discard\;
    }
}
\Indm

\BlankLine
\textbf{Step 4: Redundancy Pruning}\\
\Indp
Compute pairwise Pearson correlation matrix $\rho(f_i, f_j)$ across remaining features\;
\ForEach{pair $(f_i, f_j)$ where $|\rho(f_i, f_j)| > \tau$}{
    Retain the feature with higher $|d|$ and discard the other\;
}
\Indm

\BlankLine
\textbf{Step 5: Output}\\
\Indp
Return $\mathcal{F}^{\star}$ — the final set of stable, statistically significant, and non-redundant features\;
\Indm

\end{algorithm}

%@@@@@@@@@@@@@@@@@@@@@@@@@@@@@@@@@@@@@@@@@@@@@@@@@@@@@@@@@@@@@@@@@@@@@@@@@@@@@@@@@@@
%@@@@@@@@@@@@@@@@@@@@@@@@@@@@@@@@@@@@@@@@@@@@@@@@
\subsubsection{Feature selection, stability, and reproducibility}

To identify behavioral features that robustly distinguish between malicious and benign traces, we adopt a statistically grounded pipeline that integrates effect size estimation, nonparametric hypothesis testing, FDR control, and bootstrap-based stability analysis. The complete procedure is presented in Algorithm~\ref{alg:selection_fdr}.

\paragraph{Effect size analysis:}  
For each engineered feature \(f\), we compute Cohen’s \(d\) statistic to measure the standardized difference between malware and benign distributions:
\begin{equation}
d(f) = \frac{\mu_M(f) - \mu_B(f)}{\sqrt{\frac{1}{2}(\sigma_M^2(f) + \sigma_B^2(f))}},
\label{eq:cohen}
\end{equation}
where \( \mu_M, \mu_B \) and \( \sigma_M, \sigma_B \) denote the mean and standard deviation of the feature \(f\) across malicious and benign samples, respectively. Larger absolute values of \( d(f) \) indicate stronger discriminative utility.

\paragraph{Nonparametric validation:}  To avoid assumptions of Gaussianity or homoscedasticity, we validate each feature's separability using two complementary nonparametric tests:

\begin{itemize}
    \item \textbf{Kolmogorov–Smirnov (KS) test}~\cite{11}: Evaluates whether the empirical cumulative distribution functions (CDFs) of the two classes differ significantly.
    \item \textbf{Mann–Whitney \( U \) test}~\cite{12}: Assesses whether samples from one class tend to yield larger (or smaller) feature values than the other, capturing rank-order divergence.
\end{itemize}

To control for multiple comparisons across features, we apply the Benjamini–Hochberg FDR procedure at level \( \alpha = 0.05 \). Features passing both tests after FDR correction are retained for further downstream analysis.

\paragraph{Bootstrap stability analysis:}
We estimate the reproducibility of each feature’s discriminative power via stratified bootstrap sampling \cite{13}. For each feature \(f\), 1,000 class-stratified bootstrap resamples are drawn from the benign and malicious sets, and the corresponding Cohen’s \(d(f)\) is recomputed for each replicate. We then measure \( \mathrm{mean}(d(f)) \)for average discriminative effect size and \( \mathrm{std}(d(f)) \) for variability across samples (stability indicator). Features with consistently high effect sizes and low variance are considered statistically stable. This analysis supports flexible top-\(k\) feature selection (\( k \in \{1, \dots, 10\} \)) to balance interpretability and detection. 

\paragraph{Reproducibility protocol:}  
To ensure experimental determinism and replicability, all stochastic elements, including bootstrap sampling, train-test splits, and feature resampling, were initialized using \textit{numpy.random.default\_rng} with a fixed seed of 42. Bootstrap sampling followed a class-stratified strategy to preserve the original benign–malicious ratio and mitigate bias introduced by data imbalance. Evaluation metrics, such as effect size, ROC AUC, and discriminative gap, were averaged over three independent runs to improve statistical stability. Additionally, all random seeds, sampling configurations, and evaluation parameters were logged to facilitate transparent benchmarking and third-party replication. This design adheres to reproducibility standards widely recommended in behavioral malware detection and security-oriented machine learning research.

%@@@@@@@@@@@@@@@@@@@@@@@@@@@@@@@@@@@@@@@@@%@@@@@@@@@@@@@@@@@@@@@@@@@@@@@@@@@@@@
\subsubsection{Threshold-based dataset sanitization (DAFEX)}
We now describe the DAFEX filtering procedure, which eliminates benign samples that exhibit statistically extreme, malware-like behaviors. The process consists of three core stages: direction-aware thresholding, multi-feature $k$-of-$N$ voting, and gap-based evaluation.
\paragraph{Stage 1: Direction-aware thresholding}
For each feature \( f \in \mathcal{F}^\star \), we determine whether malware samples exhibit higher or lower values than benign samples. Based on this directionality, we define a percentile-based threshold computed solely from the malware class:
\begin{equation}
T_f^{(p)} =
\begin{cases}
\text{Percentile}_{p}(f \mid y=1), & \text{if } f \text{ is high-biased} \\
\text{Percentile}_{100-p}(f \mid y=1), & \text{if } f \text{ is low-biased}
\end{cases}
\label{eq:threshold}
\end{equation}
This ensures that only benign samples deviating in a malware-aligned direction are flagged.

\paragraph{Stage 2:Multi-feature $k$-of-$N$ voting rule}

Let \( a \) be a benign application. It is flagged as suspicious if at least \( k \) features in \( \mathcal{F}^\star \) exceed their respective directional thresholds:

{\small
\begin{equation}
\text{Flag}(a) = \mathbb{1} \left[ \sum_{f \in \mathcal{F}^\star} \mathbb{1}(\text{dir\_check}(f(a), T_f^{(p)})) \geq k \right],
\label{eq:kofn}
\end{equation} }
where \texttt{dir\_check} is a direction-aware exceedance check. This voting scheme ensures that only consistent deviations across multiple interpretable features trigger filtering, thus avoiding over-pruning due to isolated anomalies.

\paragraph{Stage 3: Gap-based evaluation.}  
To evaluate the effectiveness of filtering, we define the discriminative gap \( G(p, k) \) as:

\begin{equation}
G(p, k) = 
\underbrace{\frac{\#\{ y = 0 \mid \mathrm{Flag}(a) = 1 \}}{\#\{ y = 0 \}}}_{\text{Malware Flag Rate}} -
\underbrace{\frac{\#\{ y = 1 \mid \mathrm{Flag}(a) = 1 \}}{\#\{ y = 1 \}}}_{\text{Benign Removal Rate}}
\label{eq:gap}
\end{equation}

Maximizing this gap yields a filtering configuration that achieves high malware coverage with minimal benign loss. The full implementation is outlined in Algorithm~\ref{alg:sanitization_cands}.

%@@@@@@@@@@@@@@@@@@@@@@@@@@%@@@@@@@@@@@@@@@@@@@@@@@@===== Algorithm 5 
%@@@@@@@@@@@@@@@@@@@@@@@@@@@@@@@@@@@@@@@@@@@@@%@@@@@@

%=================== Algorithm 5: DAFEX Filtering =====================
\begin{algorithm}[h]
\caption{Direction-aware Benign Sanitization (DAFEX filtering)}
\label{alg:sanitization_cands}
\KwIn{Feature matrix $F$, labels $y$, selected features $\mathcal{F}^{\star}$, percentile grid $\mathcal{P}$, voting parameter $k$, direction map $\mathcal{D}$}
\KwOut{Optimal percentile $p^{\star}$, sanitized benign set $\mathcal{B}_{clean}$, flagged suspicious set $\mathcal{B}_{flag}$}
\BlankLine

\textbf{Stage 1: Threshold Construction}\\
\ForEach{feature $f \in \mathcal{F}^{\star}$ and percentile $p \in \mathcal{P}$}{
    Compute direction-aware threshold:
    
    {\footnotesize
    \[
    T_f^{(p)} =
    \begin{cases}
    \mathrm{Percentile}_p(f \mid y{=}1), & \mathcal{D}(f)=\text{high},\\
    \mathrm{Percentile}_{100-p}(f \mid y{=}1), & \mathcal{D}(f)=\text{low}
    \end{cases}
    \]}
}

\BlankLine
\textbf{Stage 2: Voting-Based Flagging}\\
\ForEach{application $a$}{
    Count directional threshold violations:
     {\footnotesize
    \[
    s(a, p) = \sum_{f \in \mathcal{F}^\star}
    \mathbb{1}\big(\texttt{dir\_check}(F_f(a), T_f^{(p)}, \mathcal{D}(f))\big)
    \]
    Flag $a$ as suspicious if $s(a, p) \geq k$\; }
}

\BlankLine
\textbf{Stage 3: Gap Evaluation}\\
Compute benign removal rate $BR(p)$ and malware flag rate $MR(p)$\;
Calculate gap $\Delta(p) = MR(p) - BR(p)$ across all $p \in \mathcal{P}$\;
Set $p^\star = \arg\max_p \Delta(p)$\;

\BlankLine
\textbf{Stage 4: Final Output}\\
Return:
 {\footnotesize
\[
\mathcal{B}_{clean} = \{ a \mid y = 1, \widehat{y}^{(p^\star)} = 0 \}, \quad
\mathcal{B}_{flag} = \{ a \mid \widehat{y}^{(p^\star)} = 1 \}
\]}
\Return $p^\star$, $\mathcal{B}_{clean}$, $\mathcal{B}_{flag}$, and $\Delta(p)$\;
\end{algorithm}

%@@@@@@@@@@@@@@@@@@@@@@@@@@@@@@@@@@@@@@@@@@@@@
\subsubsection{Comparative filtering methods}
To benchmark the performance of DAFEX, we compare it against the following standard statistical filters:
\begin{itemize}
    \item \textbf{Median Absolute Deviation $\pm$ MAD}~ \cite{22}: A robust filtering strategy based on the median and the median absolute deviation, tolerant to outliers and skewed distributions.

    \item \textbf{Z-Score Thresholding}~\cite{21}: Flags outliers as samples with features deviating beyond \(\pm 2\sigma\) from the mean, assuming Gaussian feature distributions.
\item \textbf{Percentile (feature-wise) filtering}: Applies one-sided filtering using a fixed percentile threshold of the benign distribution.
    \item \textbf{Random Filtering}: A na\"{i}ve baseline
that randomly removes a fixed fraction (20\%) of
benign samples.
\end{itemize}

All methods are implemented under a unified evaluation protocol: compute thresholds based on benign-only data, flag samples using \(k\)-of-\(n\) voting (when applicable), and evaluate detection impact via ROC-AUC, and discriminative gap metrics. In contrast to these generic approaches, DAFEX employs direction-aware, statistically validated filtering, which enhances dataset reliability while preserving behavioral fidelity, making it particularly suited for security-sensitive or audit-intensive environments.

%@@@@@@@@@ Experimental Setup@@@@@@@@@@@@@@@@@@@@@@@@@@@@@ 
%@@@@@@@@@@@@@@@@@@@@@@@@@@@@@@@
\section{Experiment setup}
\label{sec:4}
%%%%%%%%%%%%%%%%%%%%%%%%%%%%%%%%%%%%%%%%%%%%%%%%%
To systematically explore system calls behavior and its discriminative potential for Android malware detection, we pose the following research questions (RQ):

\begin{itemize}
    \item \textbf{RQ1:} What observable differences exist between benign and malicious applications in their raw system calls execution traces? Are there qualitative indicators, such as spike patterns, volatility, or system call concentration, that distinguish the two classes even before statistical modeling?

    \item \textbf{RQ2:} Which higher-order statistical and structural features most effectively capture these behavioral irregularities, and how reliably do they separate benign and malicious traces across distributions

    \item \textbf{RQ3:}  Can a threshold-based sanitization strategy driven by benign-only percentile cutoffs and multi-feature aggregation effectively remove noisy benign samples that mimic malware-like behavior, thereby improving class separability and dataset quality?
\end{itemize}

To address \textbf{RQ1}, we begin with a qualitative visualization of raw system call traces, examining both benign and malicious samples across four perspectives: \textit{spike patterns, system call deltas, rolling volatility, and frequency heatmaps}. These visualizations highlight temporal clustering, execution bursts, and system call concentration, motivating feature design.

In \textbf{RQ2}, we construct a set of interpretable statistical and structural descriptors, capturing \textit{entropy, skewness, burstiness, and suspicious system call ratios,} and evaluate their discriminative power using effect size metrics, distributional divergence (KS and Mann–Whitney tests), and bootstrap-based stability.

Finally, for \textbf{RQ3}, we introduce a percentile-based dataset sanitization framework using \textit{a $k$-of-$n$ voting scheme} over selected features. This approach aims to prune benign traces with malware-like statistical properties, enhancing dataset integrity prior to model training.

%%%%%%%%%%%%%%%%%%%%%%%%%%%%%%%%%%%%%%%%%%%%%%%%%
\section{Experiment result}
\label{sec:5}

This section addresses the research questions outlined in Section \ref{sec:4} through a combination of qualitative visualization, statistical evaluation, and dataset-level sanitization analysis. Sections \ref{sec:5.1} to \ref{sec:5.3} explore \textbf{RQ1} by examining the structural and temporal characteristics of raw system call traces. Sections~\ref{sec:5.4} to \ref{sec:5.7.1} focus on \textbf{RQ2}, quantifying discriminative strength using effect size (\(d\)), distributional divergence (KS and Mann–Whitney \(U\) tests), and bootstrap-based robustness. Finally, Sections~\ref{sec:5.8} to \ref{sec:5.10} address \textbf{RQ3}, evaluating the DAFEX filtering strategy using discriminative gap (\(\Delta\)) and AUC metrics to assess improvements in dataset integrity and class separability.
 
\subsection{Dataset and preliminary analysis}
\label{sec:5.1}
\begin{figure*}[!t]
  \centering
  \includegraphics[width=1\linewidth]{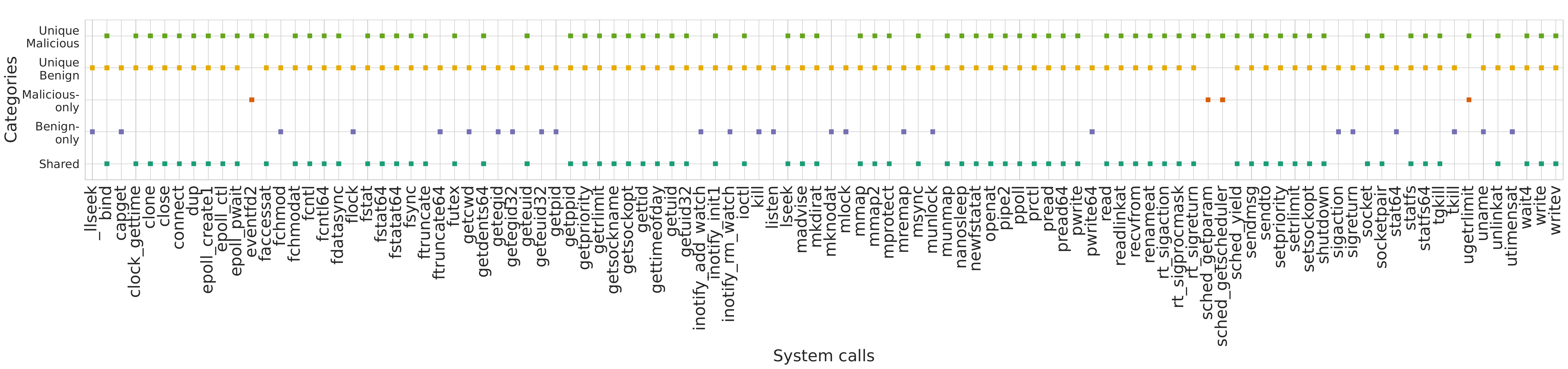}
  \caption{Overview of system calls overlap and uniqueness across benign and malicious application classes.}
  \label{fig:system calls_presence_strip_heatmap}
\end{figure*}

This study uses a publicly available Android system call dataset from GitHub\footnote{\cite{14}}, comprising dynamic execution traces collected per application. Each trace captures an ordered sequence of system calls invoked at runtime, providing a low-level behavioral footprint. To reduce noise, only the system calls ordering is retained; timestamp information is discarded due to inconsistent temporal granularity across samples. In contrast, system call sequences and repetition patterns exhibit a consistent behavioral pattern across samples. This dataset contains 5,820 Android applications, including 3,347 labeled as malicious and 2,473 as benign. In total, it includes over 82.6 million system call events, with 47.8 million from benign and 34.7 million from malicious samples. Sequence length varies widely across the dataset. Benign traces range from a single system call to over 4.2 million (mean $\approx$ 19,344), while malicious traces range from 130 to 1.42 million (mean $\approx$ 12,031). Interestingly, benign applications exhibit longer traces on average, although both classes show substantial variance. These differences are visualized in Figure~\ref{fig:system calls_overlap3} and \ref{fig:system calls_presence_strip_heatmap}, which illustrate overlapping but distinct class characteristics. These initial findings underscore the feasibility of system call-based behavioral modeling for malware detection by leveraging differences in diversity, length, and regularity.
%@@@@@@@@@@@@@@@@@@@@@@@@@@@@@@@@@@@@@@@@@@@@@@@@@@@@@@@@@@@@
\subsection{Vocabulary and frequency analysis}
\label{sec:5.2}
\begin{figure*}[!t]
    \centering
    \includegraphics[
    width=\textwidth,
    height=5cm,
    keepaspectratio
]{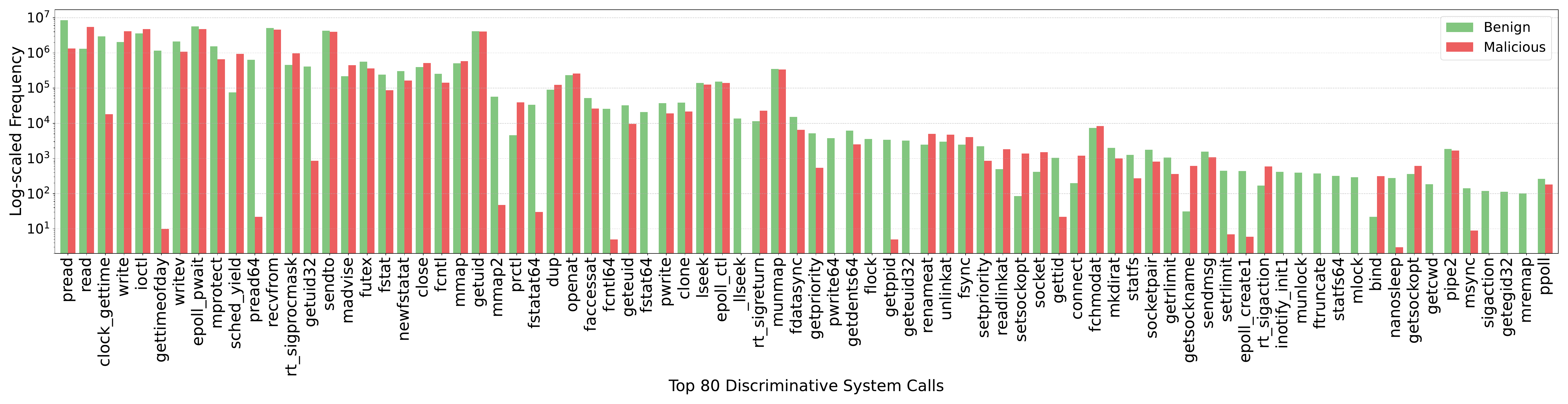}
    \caption{Comparison of system call frequencies between benign and malicious apps. The Top-80 most distinctive system calls (by absolute frequency difference) are shown on a log scale.}
    \label{fig:frequency_comparison2}
\end{figure*}

To further differentiate between benign and malicious applications, we analyze system call vocabulary and frequency distributions across classes. Figure~\ref{fig:frequency_comparison2} visualizes the per-class frequency of the top system calls, selected based on the highest absolute difference in occurrence between benign and malicious samples. The results indicate that benign applications tend to exhibit greater system call diversity and a more uniform distribution across different calls. In contrast, malicious traces are more concentrated, frequently relying on a narrower subset of system calls.
Benign applications frequently use I/O and network-related system calls such as \texttt{pread}, \texttt{sendto}, \texttt{recvfrom}, indicative of legitimate system interactions. Malicious applications, however, tend to invoke control-heavy system calls like \texttt{ioctl}, \texttt{read}, and \texttt{rt\_sigprocmask}, typically within dense clusters. These patterns suggest that while vocabulary overlap exists, class-specific execution behavior differs significantly. Consequently, raw system call counts alone are insufficient to capture these distinctions. This motivates the construction of higher-order statistical descriptors, such as entropy, dominant frequency ratio, rare system call presence, and burst length, explored in subsequent sections.
%@@@@@@@@@@@@@@@@@@@@@@@@@@@@@@@@@@@
\subsection{Qualitative analysis of system calls behavior}
\label{sec:5.3}
\begin{figure*}[!t]
    \centering
    \setlength{\tabcolsep}{2pt}
    \begin{tabular}{@{}cccc@{}}
        % Row 1
        \begin{subfigure}{0.235\textwidth}
            \includegraphics[width=\linewidth]{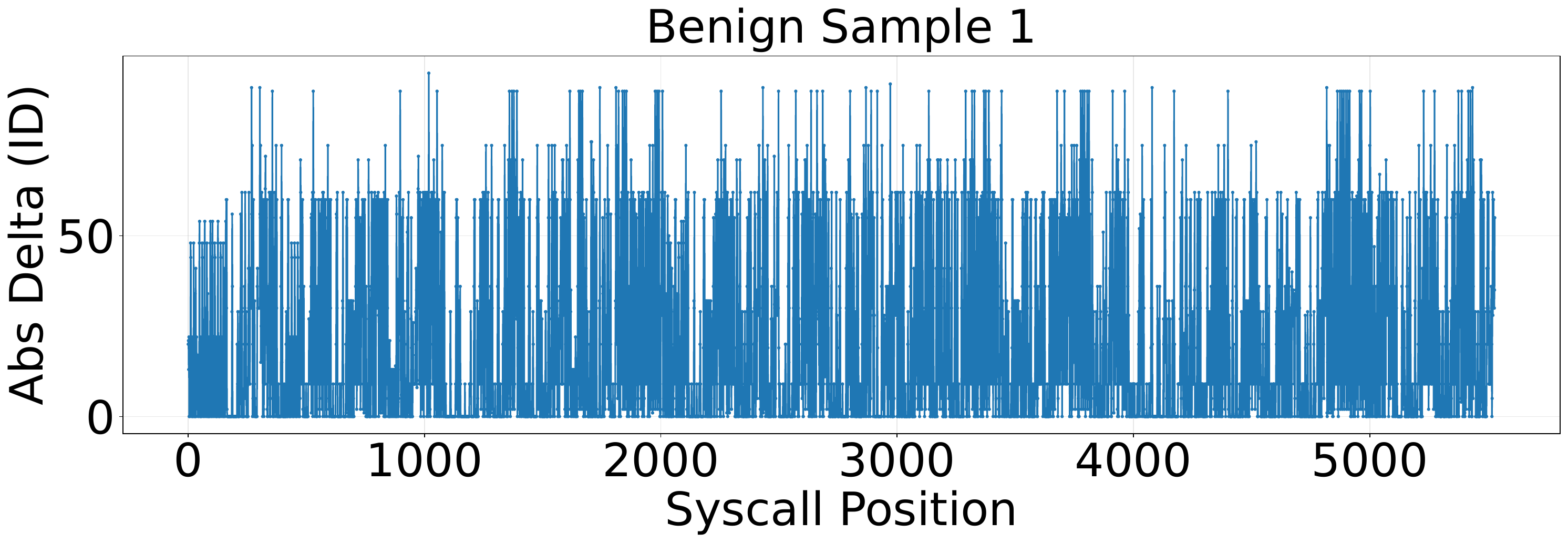}
            \caption{System calls volatility}
        \end{subfigure} &
        \begin{subfigure}{0.235\textwidth}
            \includegraphics[width=\linewidth]{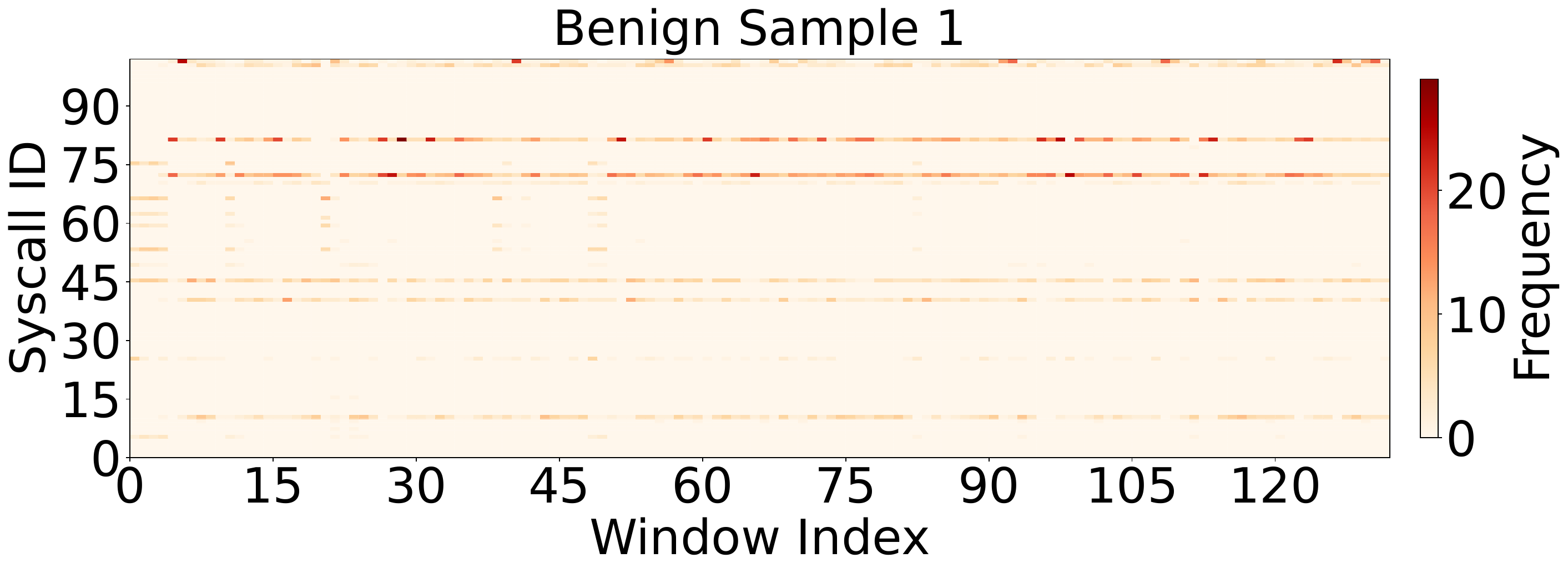}
            \caption{System calls frequency heatmap}
        \end{subfigure} &
        \begin{subfigure}{0.235\textwidth}
            \includegraphics[width=\linewidth]{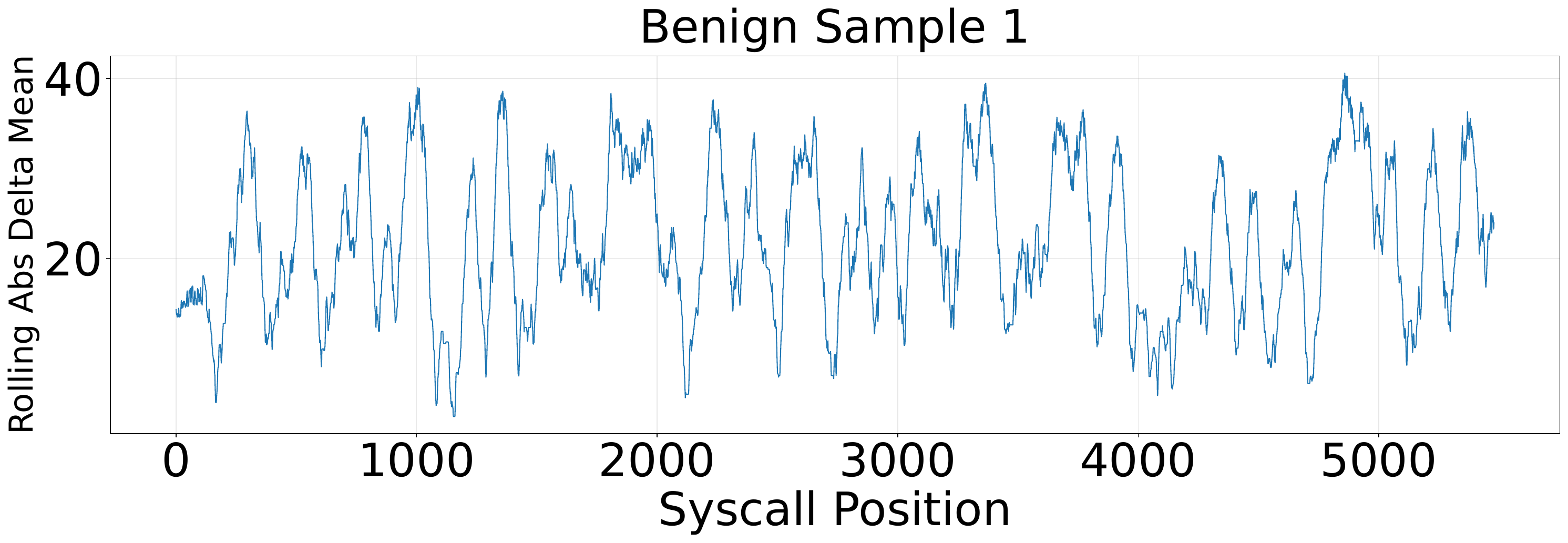}
            \caption{Rolling volatility}
        \end{subfigure} &
        \begin{subfigure}{0.235\textwidth}
            \includegraphics[width=\linewidth]{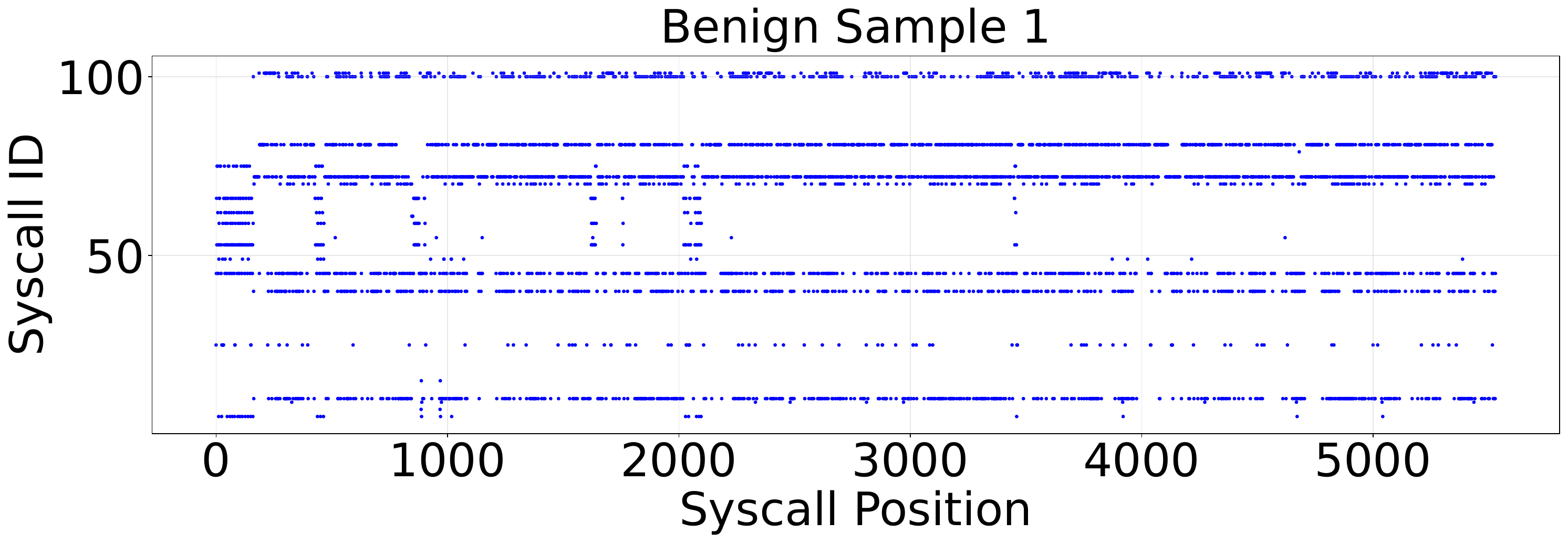}
            \caption{System calls spike pattern}
        \end{subfigure} \\
        % Row 2
        \begin{subfigure}{0.235\textwidth}
            \includegraphics[width=\linewidth]{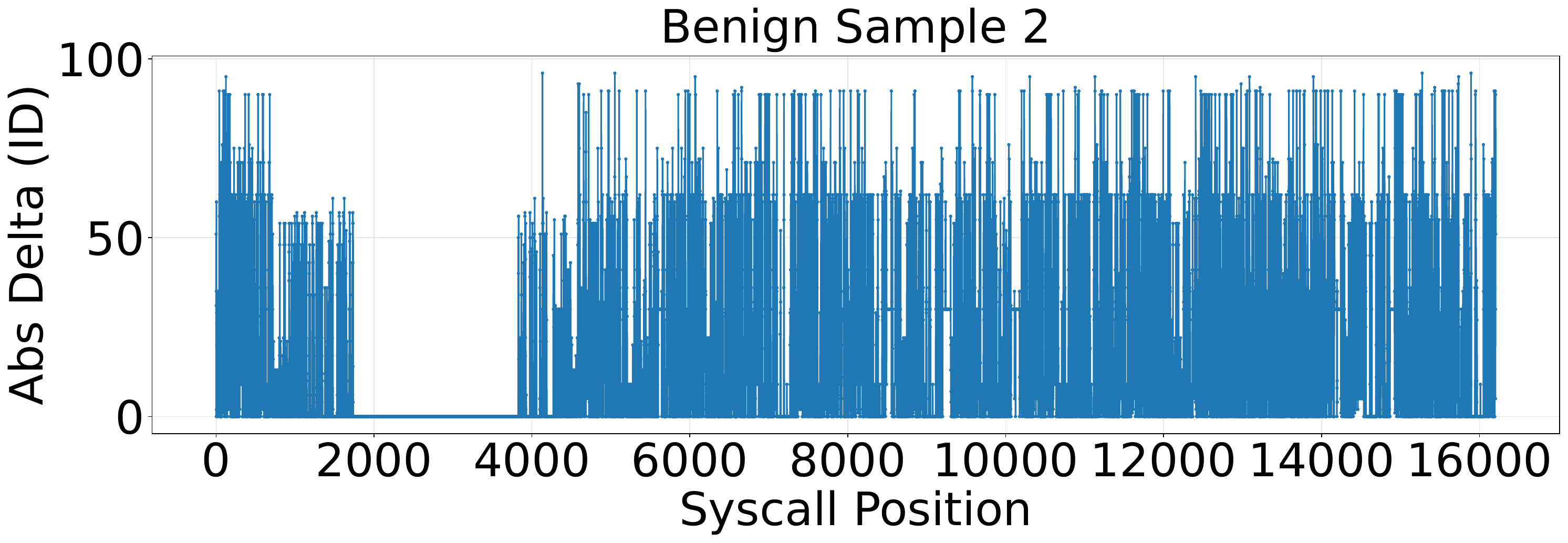}
            \caption{System calls volatility}
        \end{subfigure} &
        \begin{subfigure}{0.235\textwidth}
            \includegraphics[width=\linewidth]{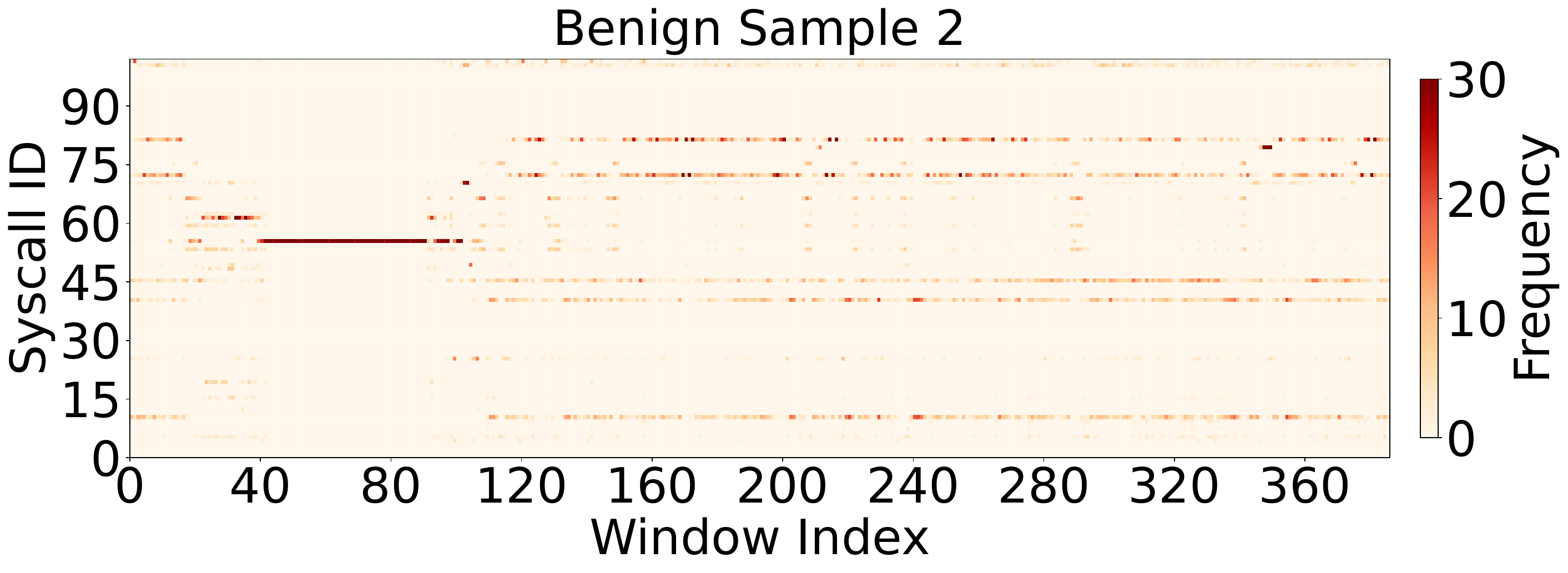}
            \caption{System calls frequency heatmap}
        \end{subfigure} &
        \begin{subfigure}{0.235\textwidth}
            \includegraphics[width=\linewidth]{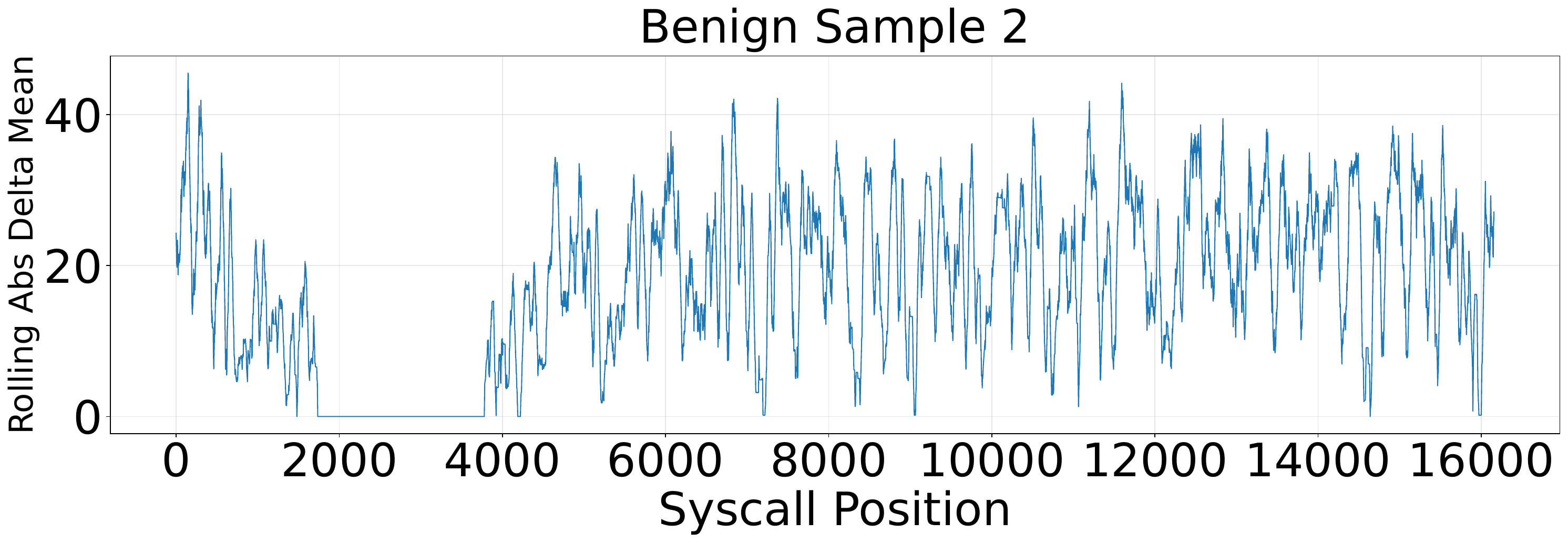}
            \caption{Rolling volatility}
        \end{subfigure} &
        \begin{subfigure}{0.235\textwidth}
            \includegraphics[width=\linewidth]{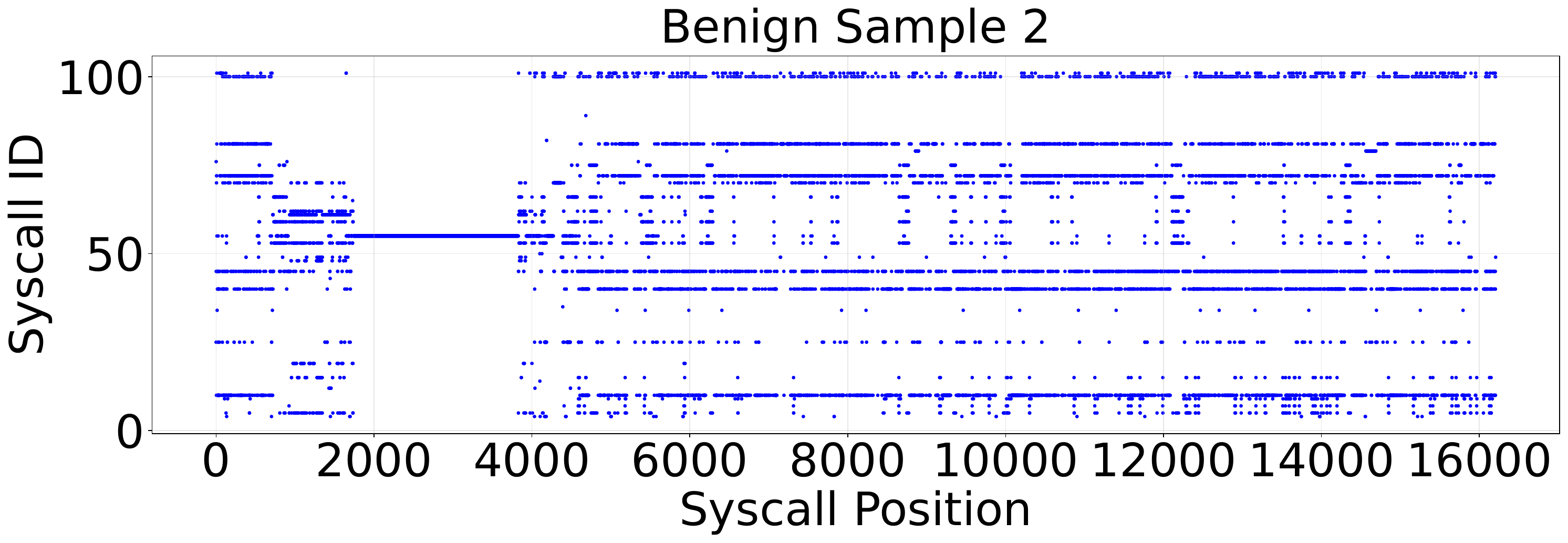}
            \caption{System calls spike pattern}
        \end{subfigure} \\
        % Row 3
        \begin{subfigure}{0.235\textwidth}
            \includegraphics[width=\linewidth]{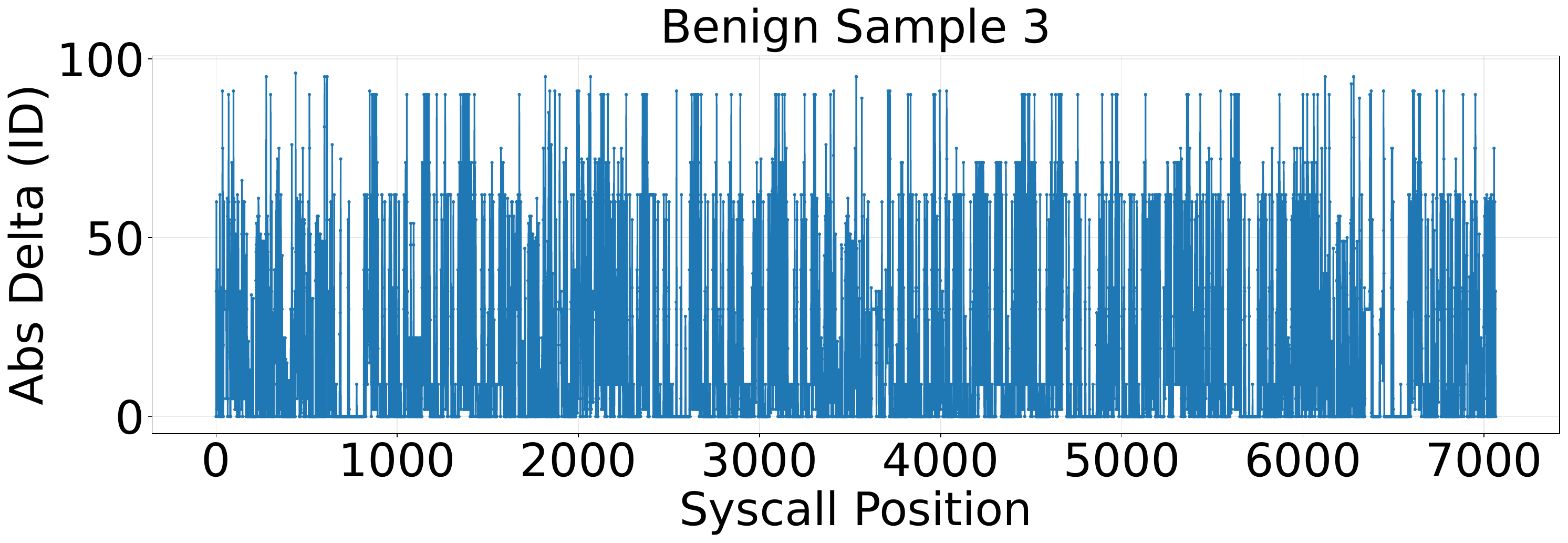}
            \caption{system calls volatility}
        \end{subfigure} &
        \begin{subfigure}{0.235\textwidth}
            \includegraphics[width=\linewidth]{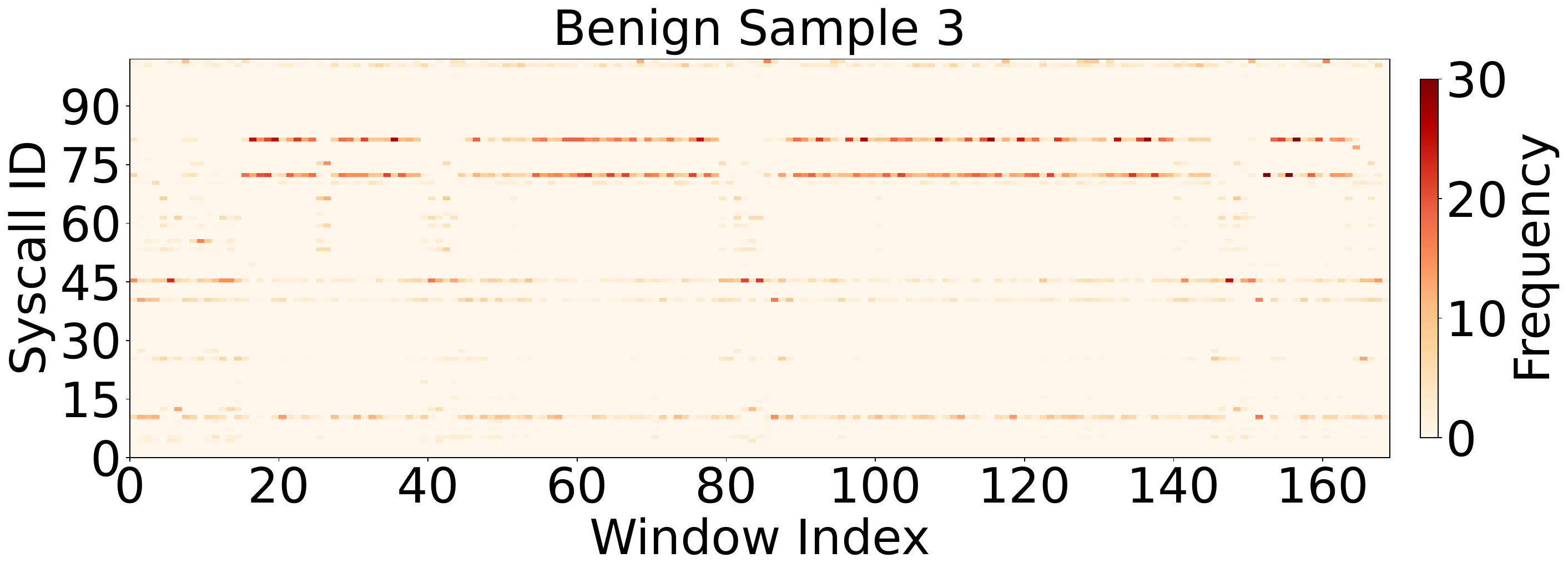}
            \caption{System calls frequency heatmap}
        \end{subfigure} &
        \begin{subfigure}{0.235\textwidth}
            \includegraphics[width=\linewidth]{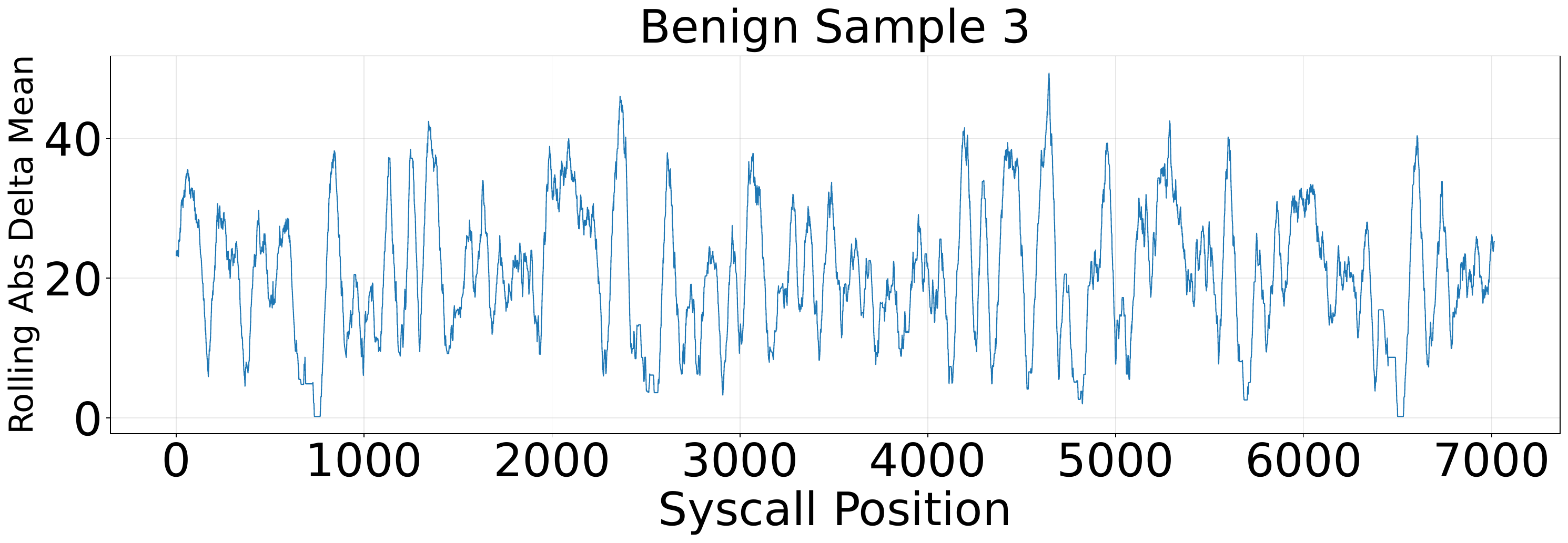}
            \caption{Rolling volatility}
        \end{subfigure} &
        \begin{subfigure}{0.235\textwidth}
            \includegraphics[width=\linewidth]{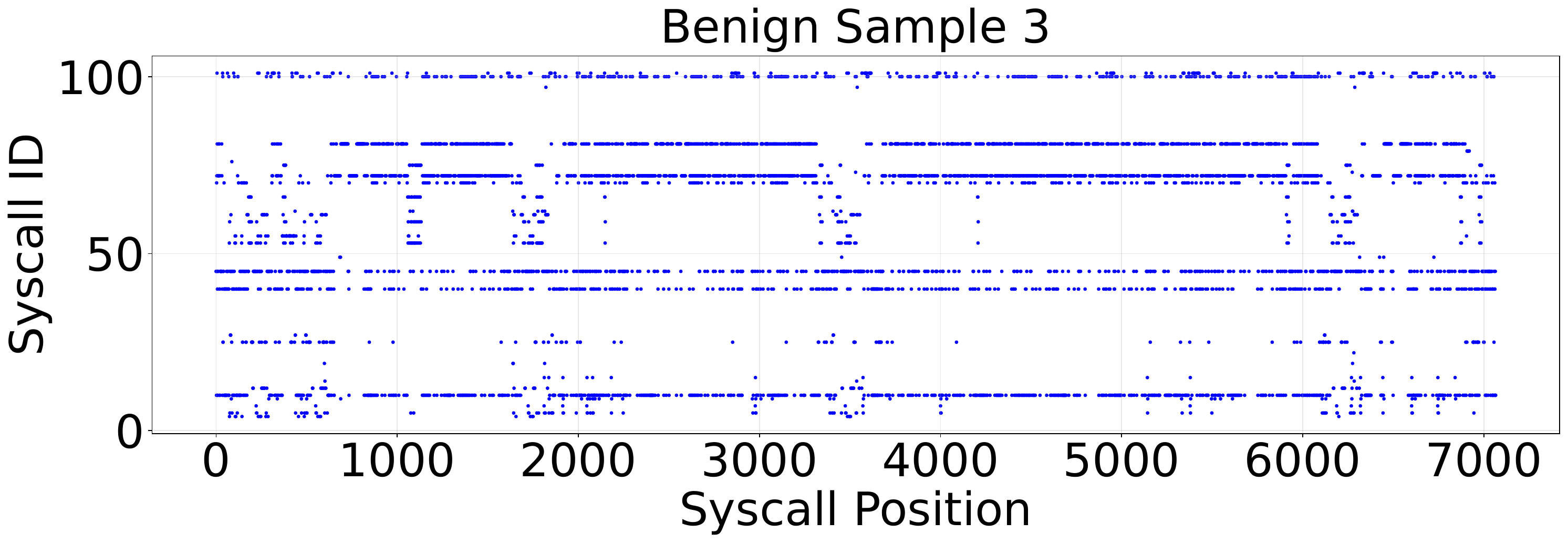}
            \caption{System calls spike pattern}
        \end{subfigure} \\
        % Row 4
        \begin{subfigure}{0.235\textwidth}
            \includegraphics[width=\linewidth]{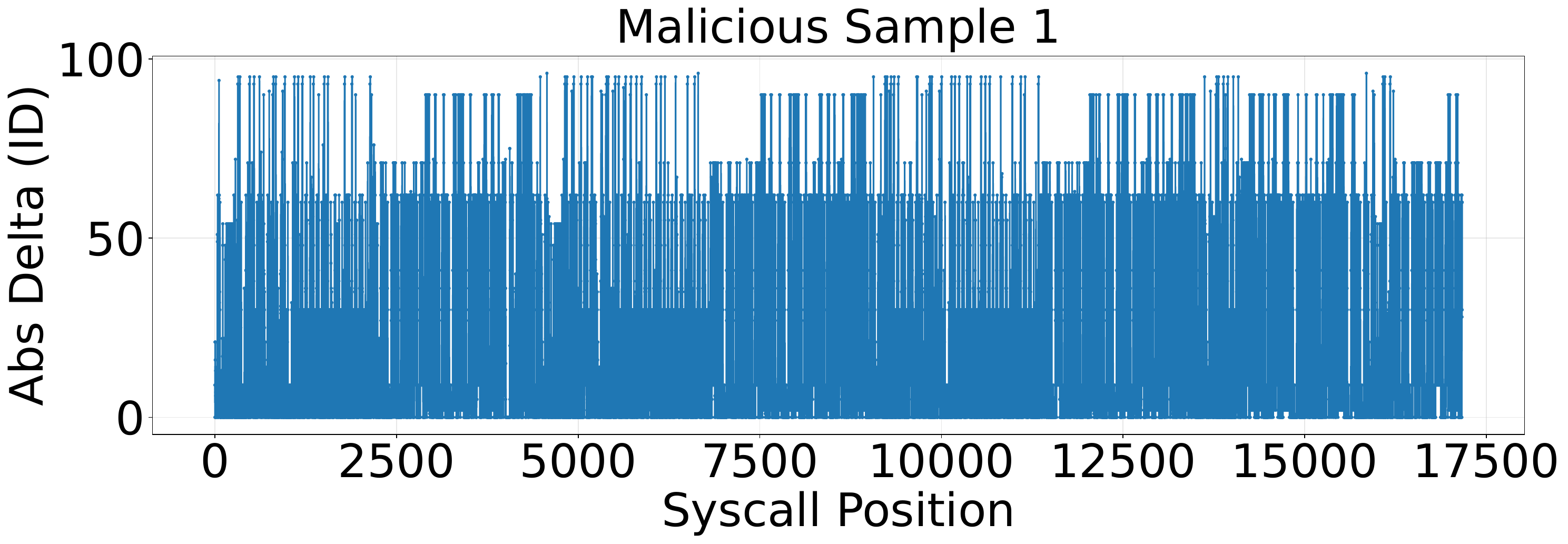}
            \caption{System calls volatility}
        \end{subfigure} &
        \begin{subfigure}{0.22\textwidth}
            \includegraphics[width=\linewidth]{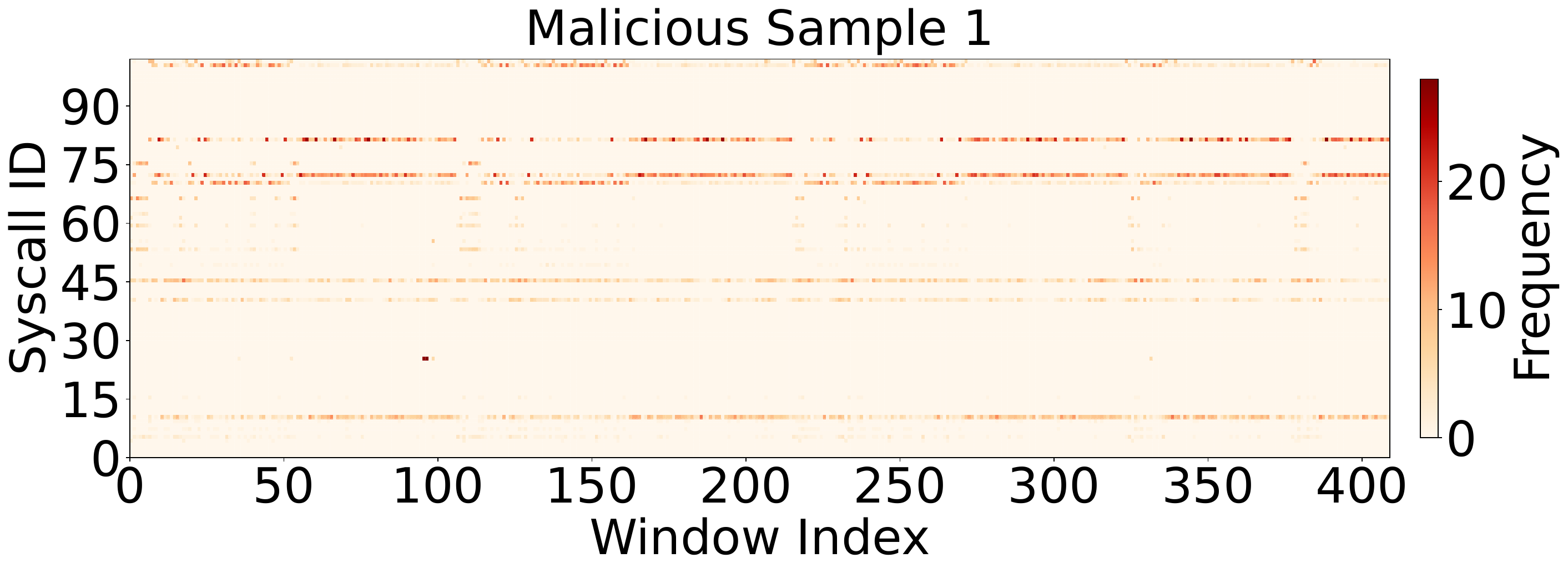}
            \caption{System calls frequency heatmap}
        \end{subfigure} &
        \begin{subfigure}{0.22\textwidth}
            \includegraphics[width=\linewidth]{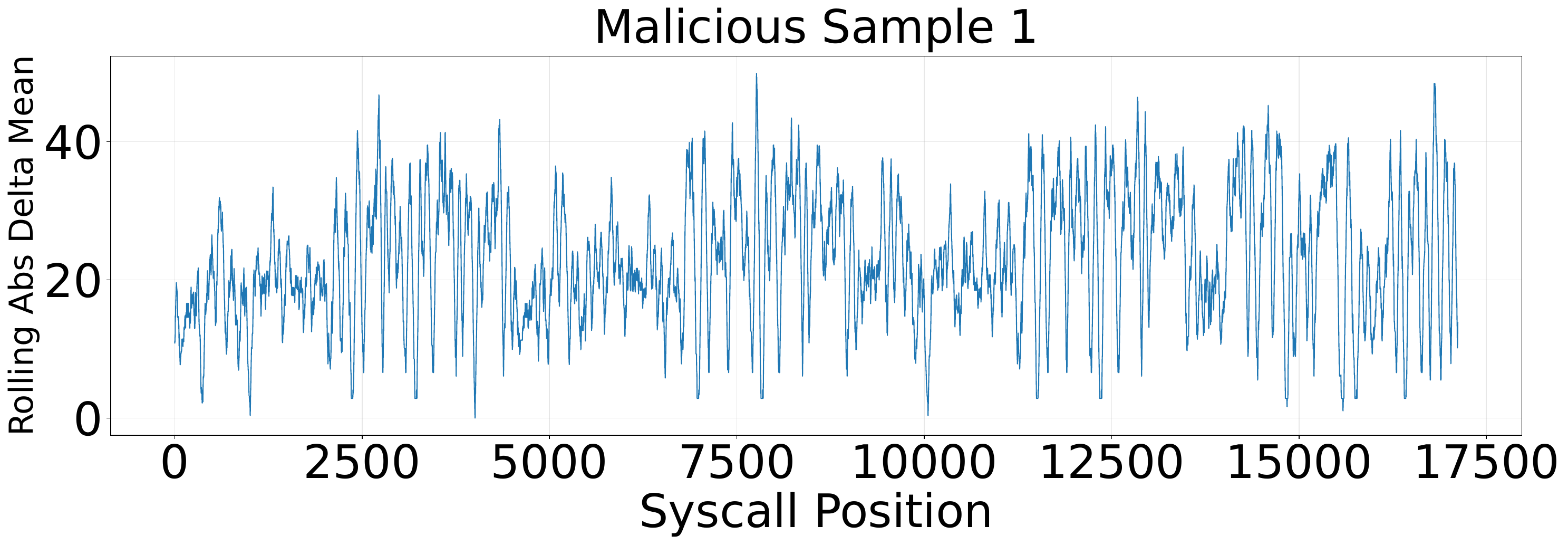}
            \caption{Rolling volatility}
        \end{subfigure} &
        \begin{subfigure}{0.235\textwidth}
            \includegraphics[width=\linewidth]{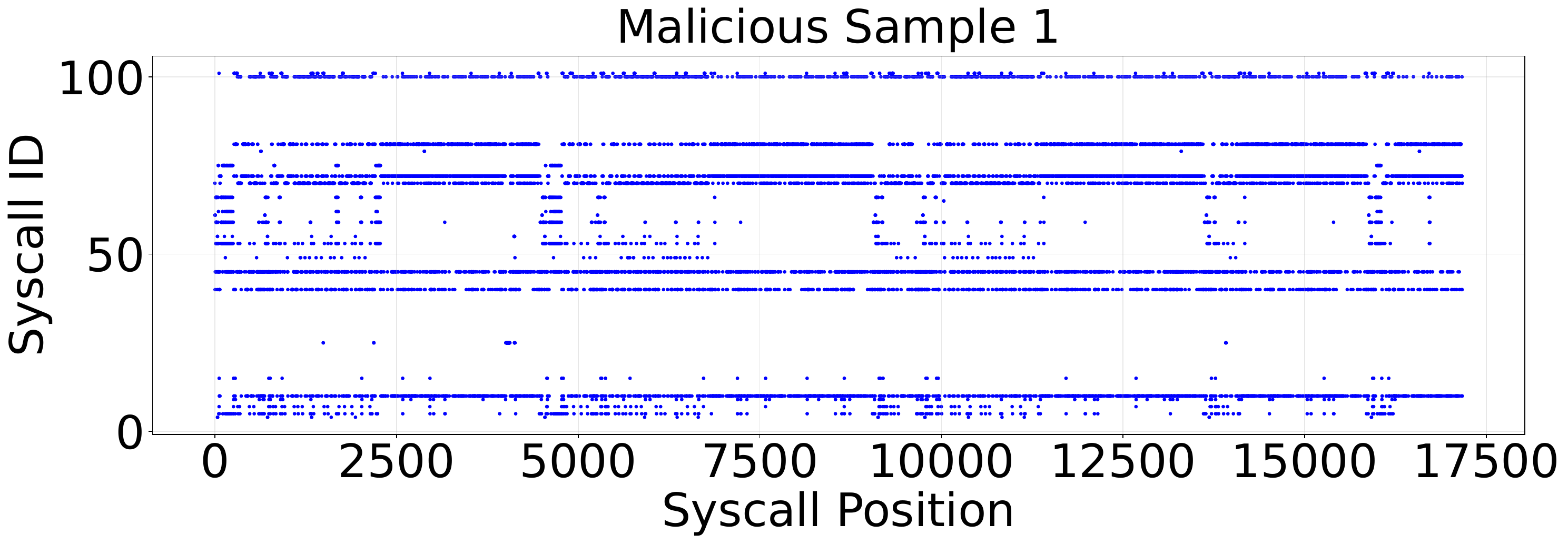}
            \caption{System calls spike pattern}
        \end{subfigure} \\
        % Row 5
        \begin{subfigure}{0.235\textwidth}
            \includegraphics[width=\linewidth]{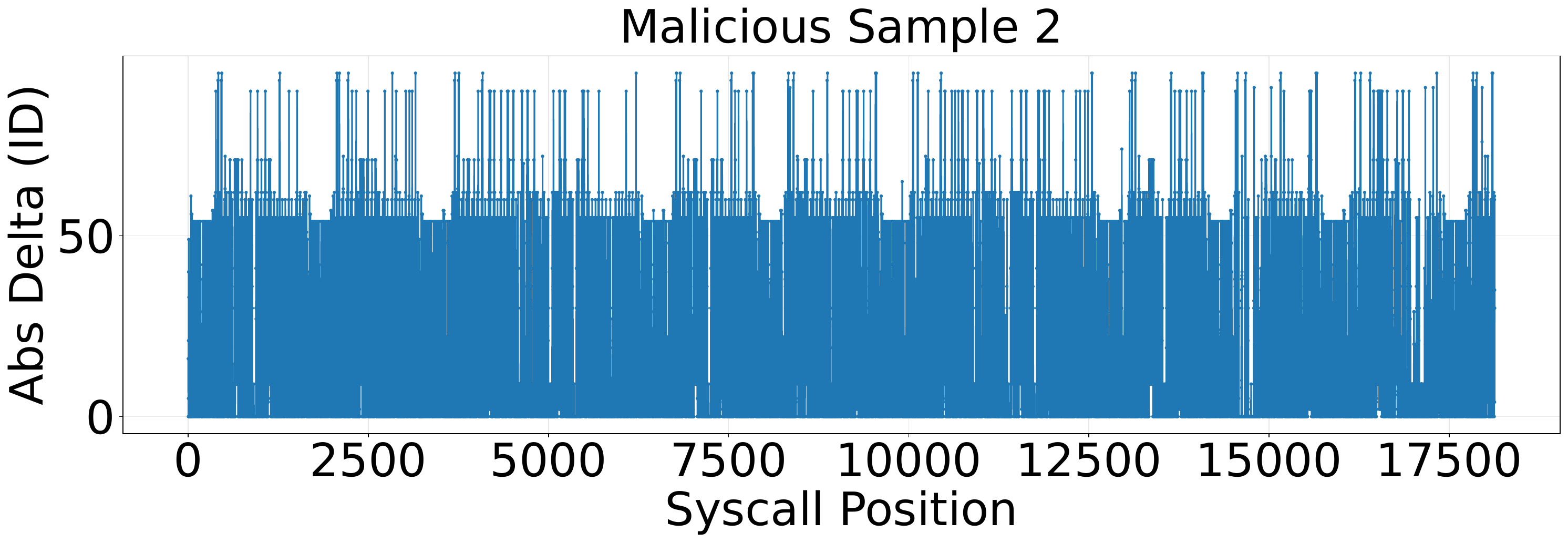}
            \caption{System calls volatility}
        \end{subfigure} &
        \begin{subfigure}{0.235\textwidth}
            \includegraphics[width=\linewidth]{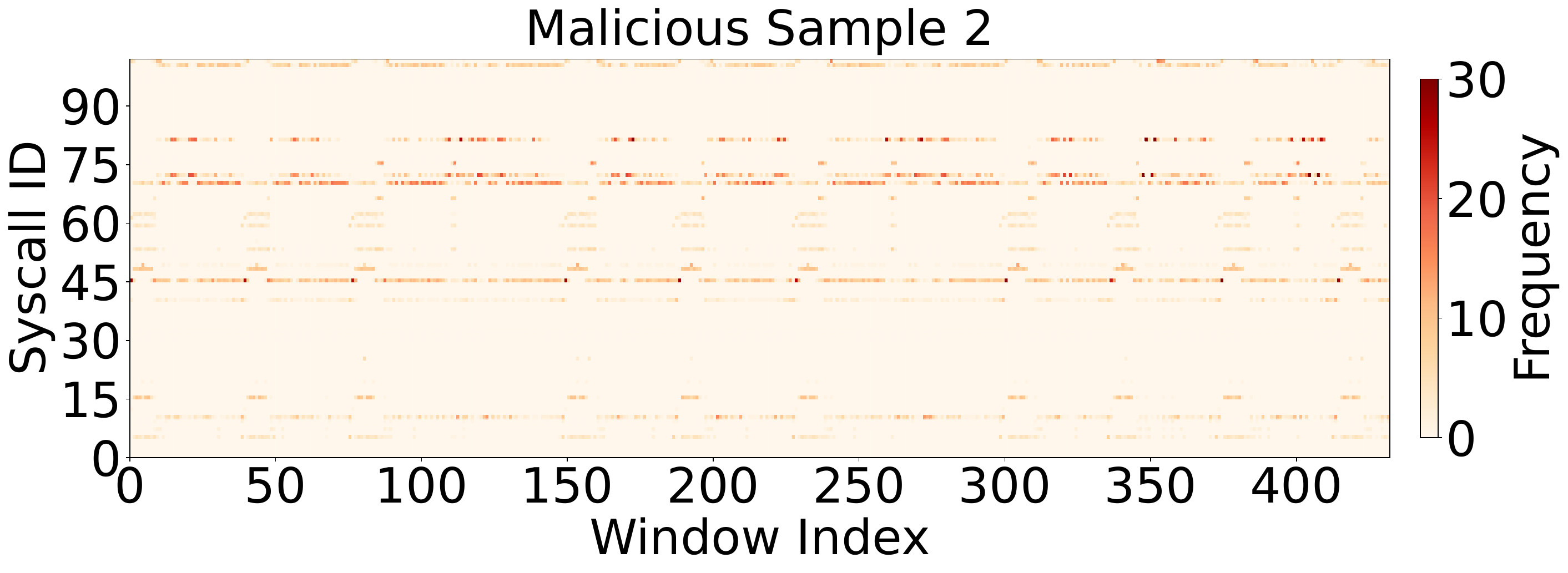}
            \caption{System calls frequency heatmap}
        \end{subfigure} &
        \begin{subfigure}{0.235\textwidth}
            \includegraphics[width=\linewidth]{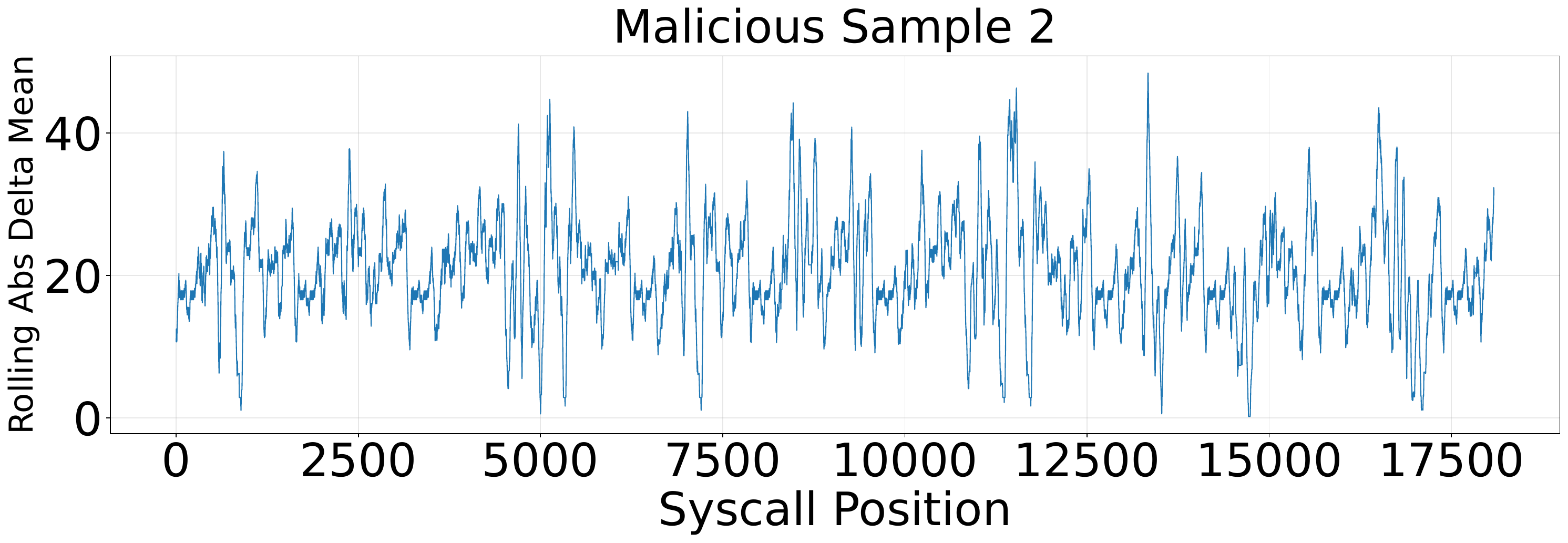}
            \caption{Rolling Volatility}
        \end{subfigure} &
        \begin{subfigure}{0.235\textwidth}
            \includegraphics[width=\linewidth]{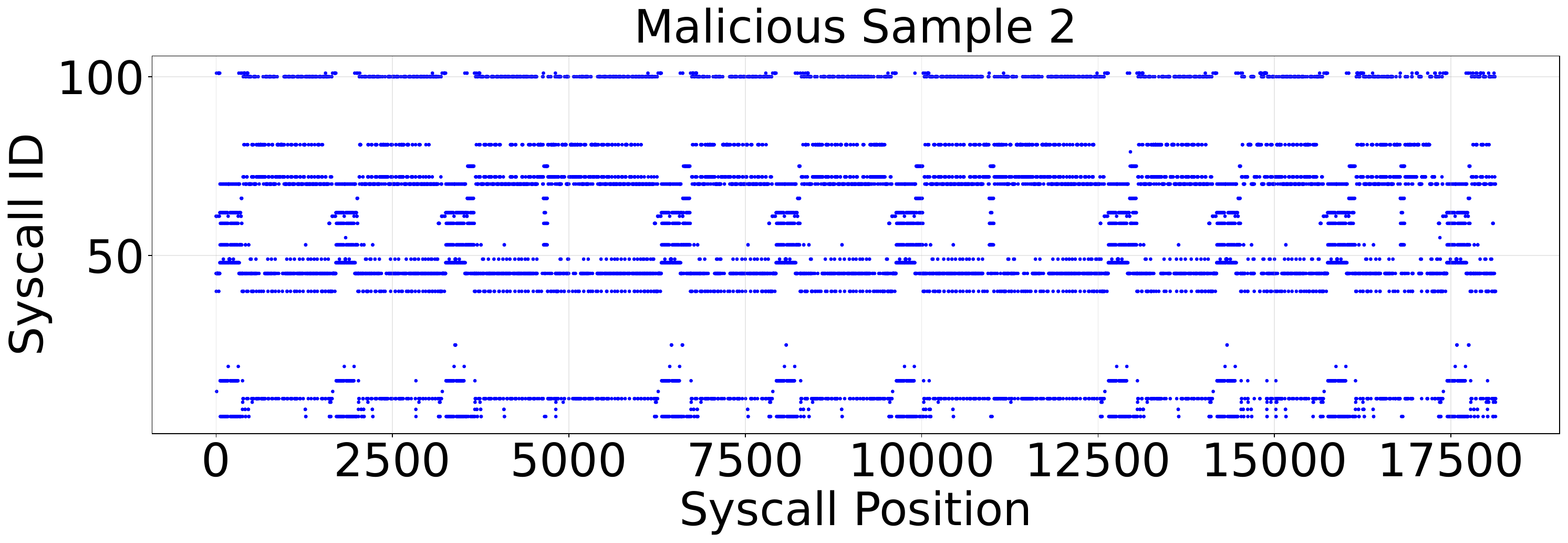}
            \caption{System calls spike pattern}
        \end{subfigure} \\
        % Row 6
        \begin{subfigure}{0.235\textwidth}
            \includegraphics[width=\linewidth]{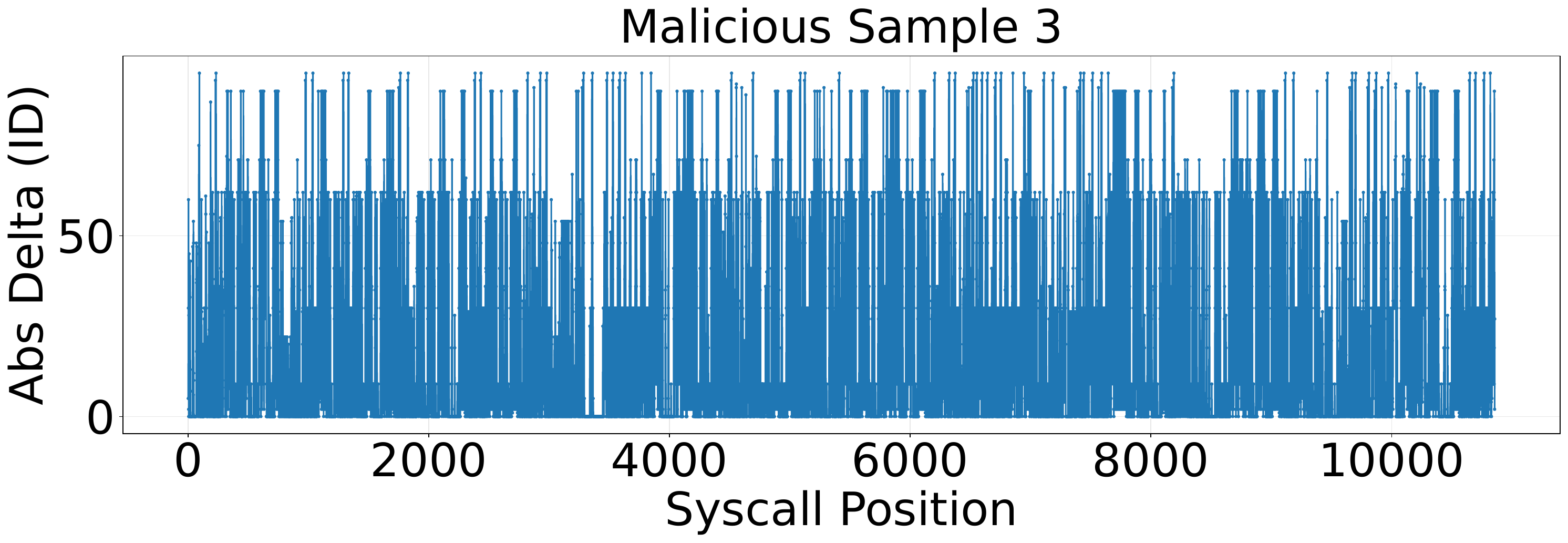}
            \caption{System calls volatility}
        \end{subfigure} &
        \begin{subfigure}{0.235\textwidth}
            \includegraphics[width=\linewidth]{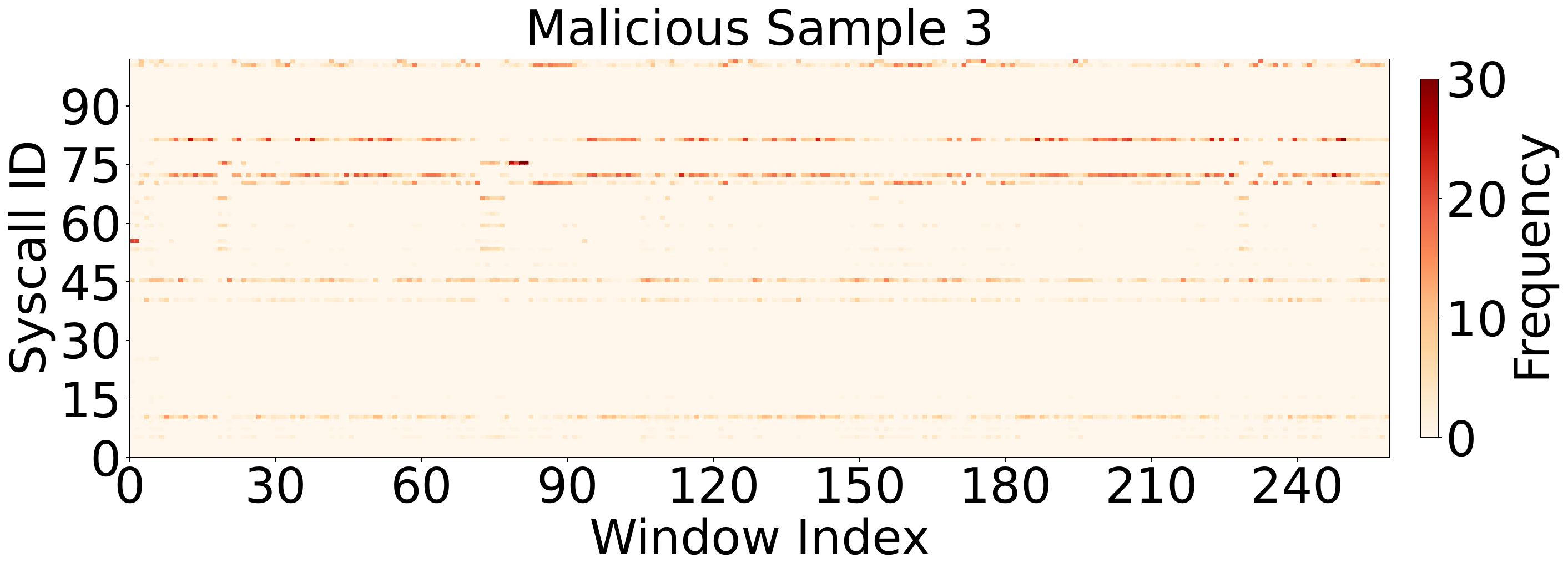}
            \caption{System calls frequency heatmap}
        \end{subfigure} &
        \begin{subfigure}{0.235\textwidth}
            \includegraphics[width=\linewidth]{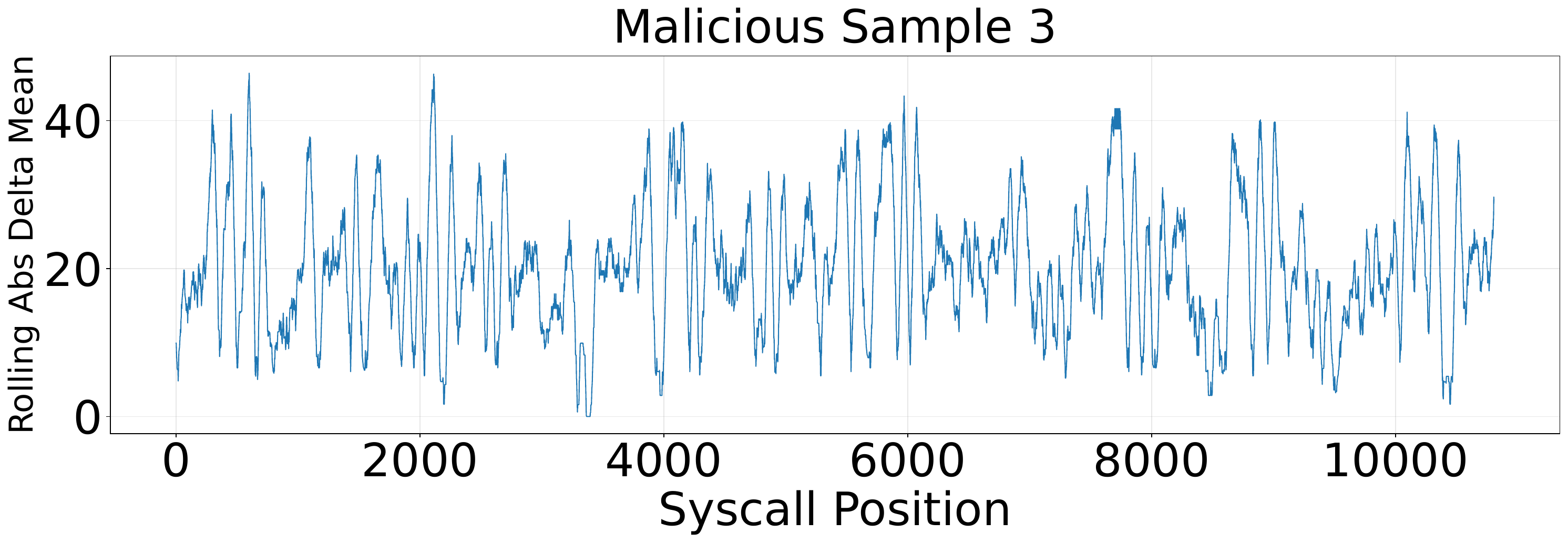}
            \caption{Rolling volatility}
        \end{subfigure} &
        \begin{subfigure}{0.235\textwidth}
            \includegraphics[width=\linewidth]{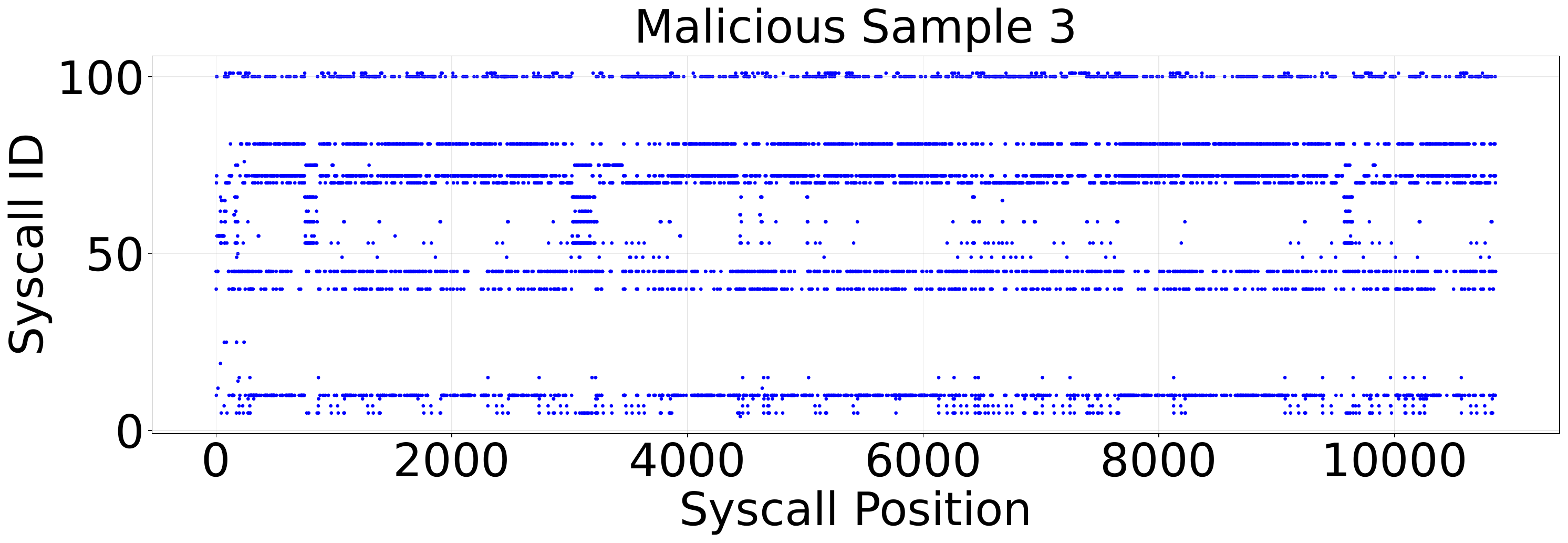}
            \caption{System calls spike pattern}
        \end{subfigure}
    \end{tabular}
    \caption{%
Representative visualization of system calls temporal dynamics for benign (top three rows) and malicious (bottom three rows) Android applications. \textit{Each row corresponds to a distinct application sample, and each column highlights a different analytical view of the same system call trace: 
(a) \textbf{System calls volatility} plots illustrate fluctuations in consecutive system call occurrences, capturing burstiness and irregular behavior patterns. 
(b) \textbf{System calls frequency heatmaps} depict the distribution of system call types over time, revealing structural regularities in benign traces and more chaotic patterns in malicious ones. 
(c) \textbf{Rolling volatility} curves provide a smoothed view of temporal instability using a sliding window, which helps in identifying persistent anomaly zones. 
(d) \textbf{System calls spike patterns} highlight sudden, high-frequency system call bursts that are frequently associated with malicious payload execution or privilege escalation behavior. 
Notably, benign traces exhibit more stable, periodic system call behavior, whereas malicious traces show irregular bursts and high volatility.%
}}
\label{fig:system calls_examples_benign and malicious}
\end{figure*}

%@@@@@@@@@@@@@@@@@@@@@@@@@@@@@@@@@@@
To address \textbf{RQ1} - observable behavioral differences exist between benign and malicious applications, perform a qualitative analysis of the raw system call traces prior to applying any statistical modeling techniques. Representative visualizations of these traces are shown in Figure~\ref{fig:system calls_examples_benign and malicious}, which illustrate consistent distinctions across several behavioral dimensions:
%@@@@@@@@@@@@@2@@@@@@@@@@@@@@@@@@@@@@@@@@@@@
\begin{figure}
    \centering
    \includegraphics[width=\linewidth]{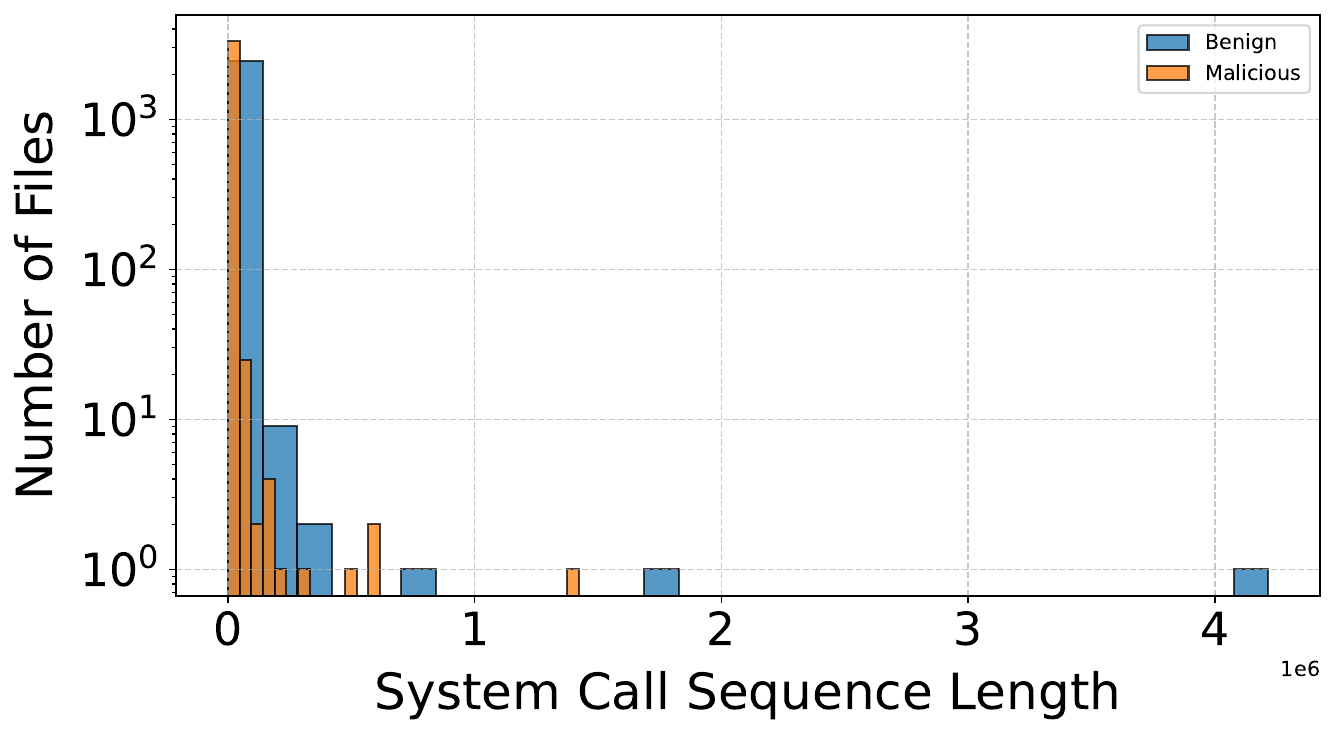}
    \caption{Distribution of system call sequence lengths across benign and malicious applications (log-scaled).}
    \label{fig:system calls_overlap3}
\end{figure}
%@@@@@@@@@@@@@@@@@@@@@@@@@@@@@@@@@@@@@@@@@@
%@@@@@@@@@@@@@@@@@@@@3@@@@@@@@@@@@@@@@@@@@@@@@@@2
%%%%%%%%%%%%%%%%%%%%%%%%%%%%%%%%%%%%%%%%%%%%%%%%%%%%%
%@@@@@@@@@@@@@@@@@@@4@@@@@@@@@@@@@@@@@@@@@@@
%%%%%%%%%%%%%%%%%%%%%%%%%%%%%%%%%%%%%%%%%%%%%%%%%%%%%%%%%
%%%%%%%%%%%%%%%%%%%%%%%%%%%%%%%%%%%%%%%%%%%%%%%%%%%%%%%%%%%%%%%%%%%%%%%%%%%%%%%%%%%%%%%%%%%%%%%

%%%%%%%%%%%%%%%%%
\begin{enumerate}
    \item \textbf{Temporal Clustering and Spike Patterns.}
 Malicious applications often exhibit clustered bursts of specific system calls, reflecting tight loops or scripted routines. These clusters are characterized by sharp spikes in activity within short execution windows. In contrast, benign applications typically show more temporally dispersed system call activity, covering a broader range of operations without abrupt bursts. This suggests a more organic, user-driven approach to execution behavior.
\item \textbf{Delta volatility in system call sequences.}
By computing the discrete difference between consecutive system call IDs, we observe that malicious traces exhibit significantly higher volatility. These sequences contain frequent, abrupt transitions between system call types, reflecting abnormal control flow. Benign traces, however, display smoother transitions and prolonged periods of system call homogeneity, indicating stable application logic.
    \item \textbf{Rolling delta profiles (Window size = 50).}
To reduce noise and capture volatility trends over time, we apply a rolling standard deviation filter to system call deltas. Malicious sequences exhibit high volatility throughout their execution, often without stabilizing. Conversely, benign traces show brief volatility during application startup, followed by convergence to predictable behavioral patterns, suggesting consistent lifecycle behavior in normal applications.
    \item \textbf{System calls frequency heatmaps.}
Frequency distribution heatmaps further highlight behavioral distinctions. Malicious apps concentrate their activity on a narrow subset of system calls, particularly those involving I/O or memory operations. These form localized “hot zones” in the heatmap. In contrast, benign applications exhibit broader system call distribution, suggesting greater behavioral diversity and functional completeness.
\end{enumerate}
These qualitative insights not only confirm the existence of statistically relevant behavioral differences but also provide intuitive interpretability. The observed structural distinctions, visible even before feature engineering, motivate the use of higher-order descriptors such as entropy, burstiness, rare system call presence, and frequency gap metrics. These will be formalized and evaluated in subsequent sections to answer \textbf{RQ2}.

%%%%%%%%%%%%%%%%%%%%%%%%%%%%%%%%%%%%%%%%%%%%%%%%%
\subsection{Suspicious system calls discovery}
\label{sec:5.4}
\begin{figure*}[!t]
  \centering
        \includegraphics[width=12cm, height=6cm]{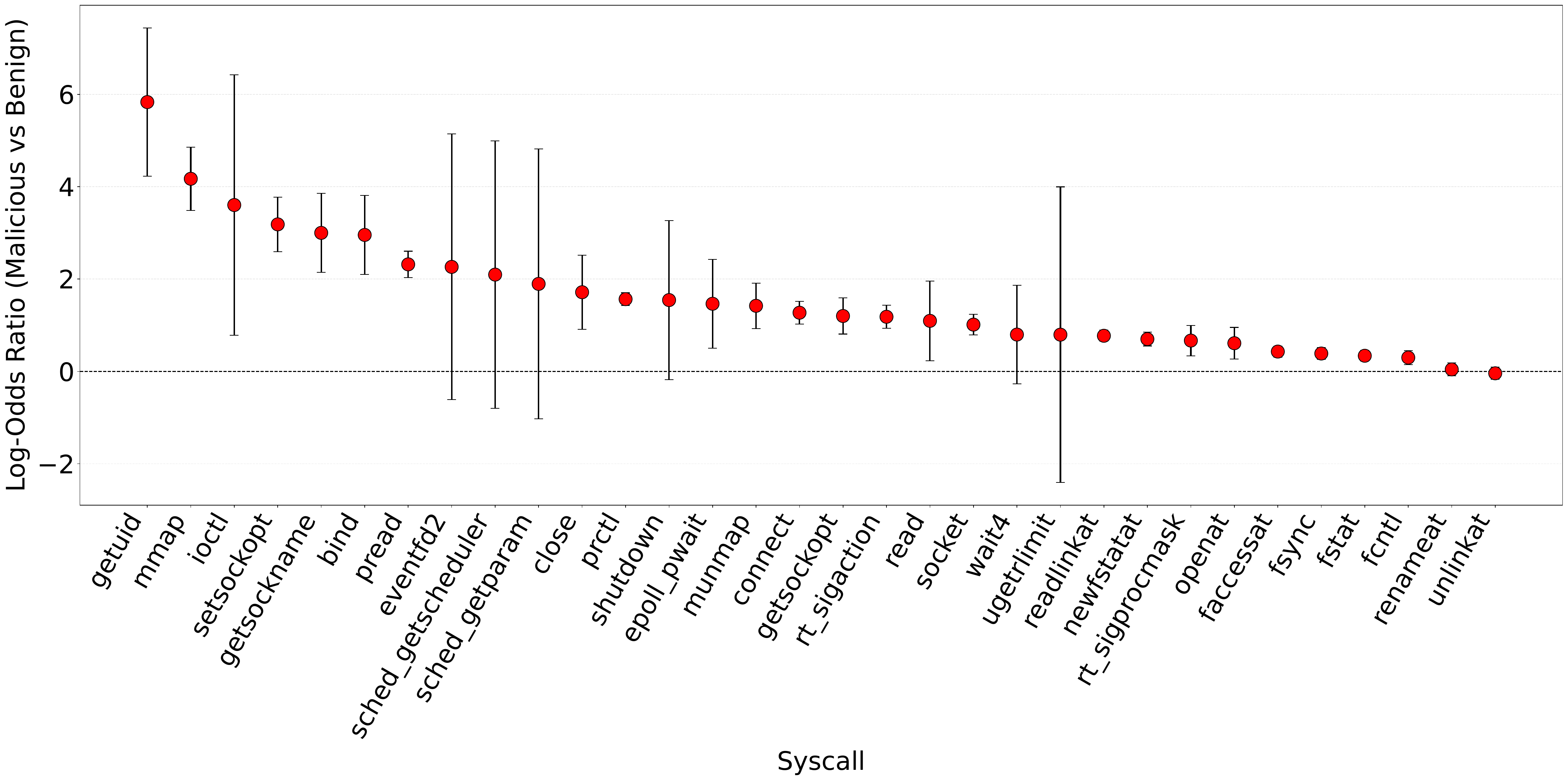}
        \caption{Top suspicious system calls based on log-odds ratio with 95\% confidence intervals.}
        \label{fig:top_lor_system_calls}
    \end{figure*}

\begin{figure}[!t]
    \centering
    \includegraphics[width=8.5cm, height=13cm]{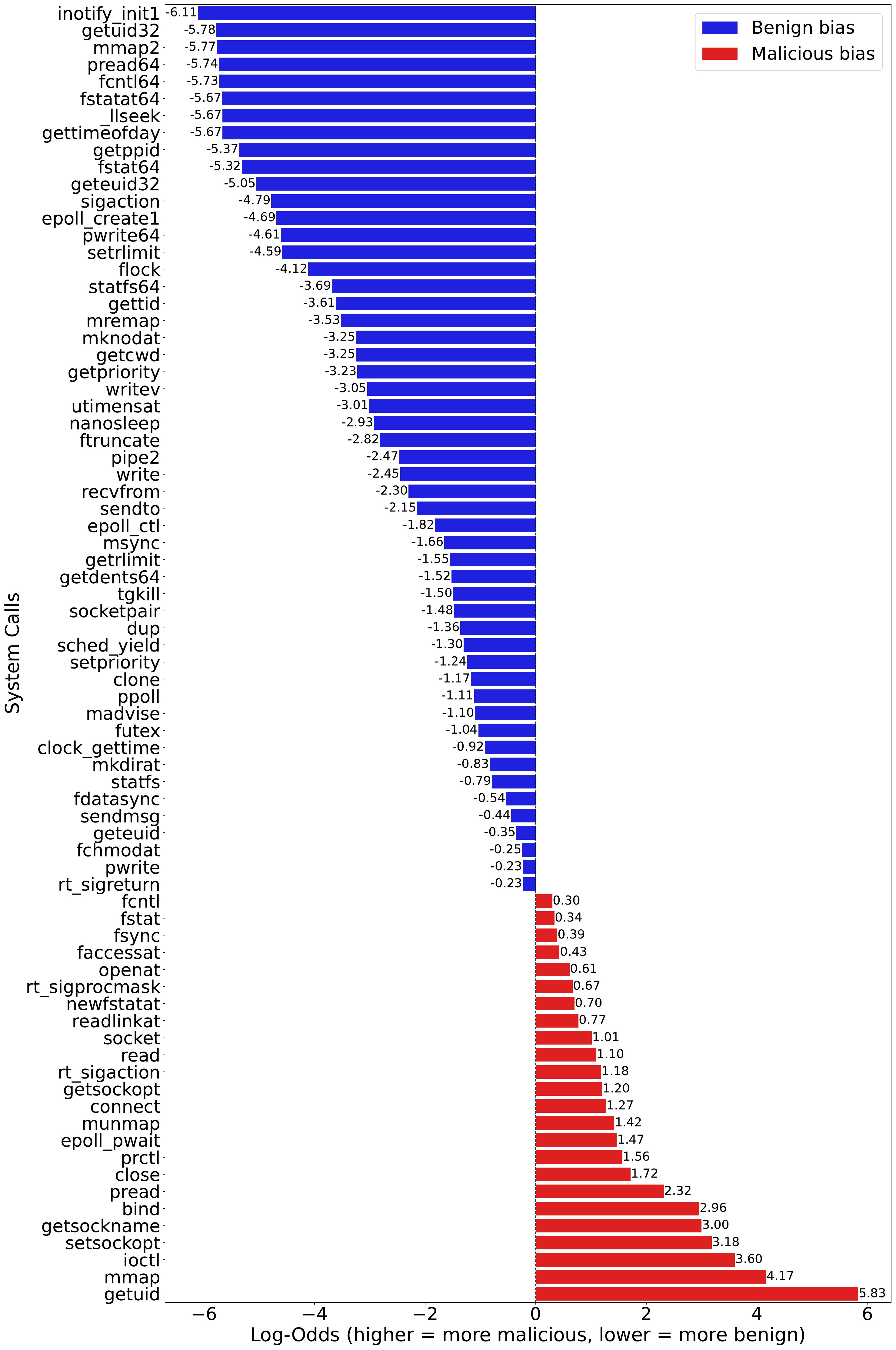}
    \caption{Log-odds ratio distribution across all significant system calls.}
    \label{fig:lor_distributiona}
\end{figure}

\begin{figure*}[!t]
        \centering
        \includegraphics[width=\linewidth]{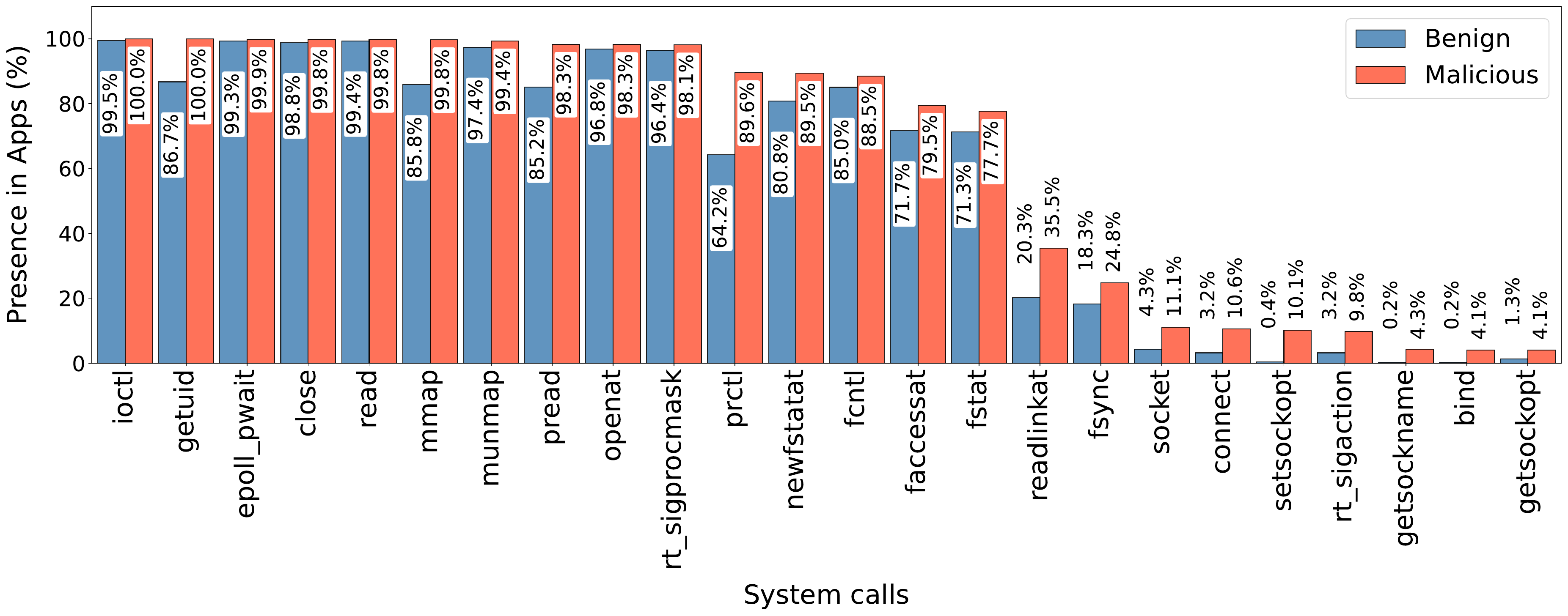}
        \caption{Percentage of benign and malicious applications invoking each suspicious system call, per class.}
        \label{fig:Percentage}
    \end{figure*}

%%%%%%%%%%%%%%%%%%%%%%%%%%%%%%%%%%%%%%%%%%%%%%%%%
To identify system calls that significantly differentiate benign from malicious behavior, we computed the LOR for each system call based on its presence across applications. Probabilities were estimated using Jeffreys-prior smoothing to avoid division by zero and reduce estimation bias in rare system calls. Multiple hypothesis testing was addressed using the Benjamini-Hochberg procedure to control FDR, with a significance threshold of $\alpha = 0.1$. System calls with significantly positive LOR values (FDR-adjusted $p < 0.1$) were labeled as \textit{malicious-enriched}, indicating higher prevalence in malicious applications. Conversely, negative LOR values denoted \textit{benign-enriched} behavior. Figure~\ref{fig:top_lor_system_calls} displays the top malicious-enriched system calls along with their 95\% confidence intervals, highlighting both the magnitude and reliability of these class-specific biases. Malicious-biased system calls, including \texttt{getuid}, \texttt{mmap}, and \texttt{ioctl}, appear among the highest ranked, aligning with their typical association with low-level operations or evasion tactics. The complete LOR distribution is shown in Figure~\ref{fig:lor_distributiona}, revealing a distinct asymmetry in system call usage across classes. A total of 24 malicious-enriched and 52 benign-enriched system calls were identified under the FDR threshold. Together, these comprise the suspicious system call set $\mathcal{V}_m$, which is later used to construct interpretable behavioral features capturing both individual call patterns and broader statistical tendencies across traces. Figure~\ref{fig:Percentage} further illustrates the per-class occurrence percentage of each suspicious system call across the dataset. These usage patterns reinforce that, while system call vocabularies may overlap between benign and malicious apps, their contextual usage and prevalence differ significantly.

%@@@@@@@@@@@@@@@@@@@@@@@@@@@@@@@@@@@@@@@@@@%
%@@@@@@@@@@@@@@@@@@@@@@@@@@@@@@@@@@@@@@@@@@%
%%%%%%%%%%%%%%%%%%%%%%%%%%%%%%%%%%%%%%%%%%%%%%%%%%%
%%%%%%%%%%%%%%%%%%%%%%%
%@###############################################################
%%%%%%%%%%%%%%%%%%%%%Suspicious system calls Discovery%%%%%%%%%%%%%%%%%
%@@@@@@@@@@@@@@@@@@@@@@@@@@@@@@@@@@@@@@@@@@@@@@@@@@@@@@@@@@@@@@@@@@@@@@@@@@@@@@@@@@@@@

\subsection{Feature extraction}
\label{sec:5.5}
%@@@@@@@@@@@@@@@@@@@@@@@@@@@@@@@@@@@@@@@@@@@@@@@@@@@@@@@@@@@@@@@@@@@@@@@@@@@@@@@@@@@@@
Building upon the suspicious system calls set \(\mathcal{V}_m\), we engineered a set of 16 interpretable descriptors designed to capture both statistical and structural anomalies in system call behavior. These features span three conceptual categories, as summarized in Table~\ref{tab:1}.

\begin{itemize}
    \item \textbf{Statistical irregularities:} capturing distributional anomalies in system call usage, including \texttt{entropy}, \texttt{normalized entropy}, \texttt{skewness}, and \texttt{burstiness}.
    
    \item \textbf{Structural properties:} quantifying the shape and diversity of execution traces, such as \texttt{sequence length}, \texttt{depth} (unique system calls), \texttt{top-1 to mean frequency gap}, and \texttt{max burst length}.
 
    \item \textbf{Suspicious indicators:} evaluating the presence and rarity of malicious-enriched system calls via metrics like \texttt{suspicious presence}, \texttt{suspicious count}, \texttt{rare suspicious system calls}, and \texttt{suspicious presence ratio}.
\end{itemize}

These features are designed to capture both global execution characteristics (e.g., entropy, diversity) and localized behavioral signatures (e.g., burst length, rare suspicious system call presence). For instance, benign applications typically demonstrate greater system call diversity (depth $\approx$ 22--35) and higher normalized entropy ($\approx$ 0.65--0.75), reflecting functional richness and execution variability. In contrast, malicious traces often exhibit repetitive behavior patterns, with elevated skewness and burstiness resulting from concentrated usage of a few dominant system calls.

Notably, benign samples often report higher suspicious presence ratios (sometimes exceeding 0.50) due to incidental overlap with \(\mathcal{V}_m\). Malware, by contrast, tends to invoke a narrow subset of malicious system calls, yielding lower ratios and more prolonged system call repetitions. This multi-perspective feature design provides an interpretable and robust basis for behavioral modeling, going well beyond simple frequency counts or raw presence.

\subsection{Feature distribution analysis}
\label{sec:5.6}
\begin{figure*}[!t]
    \centering
    \includegraphics[width=\textwidth]{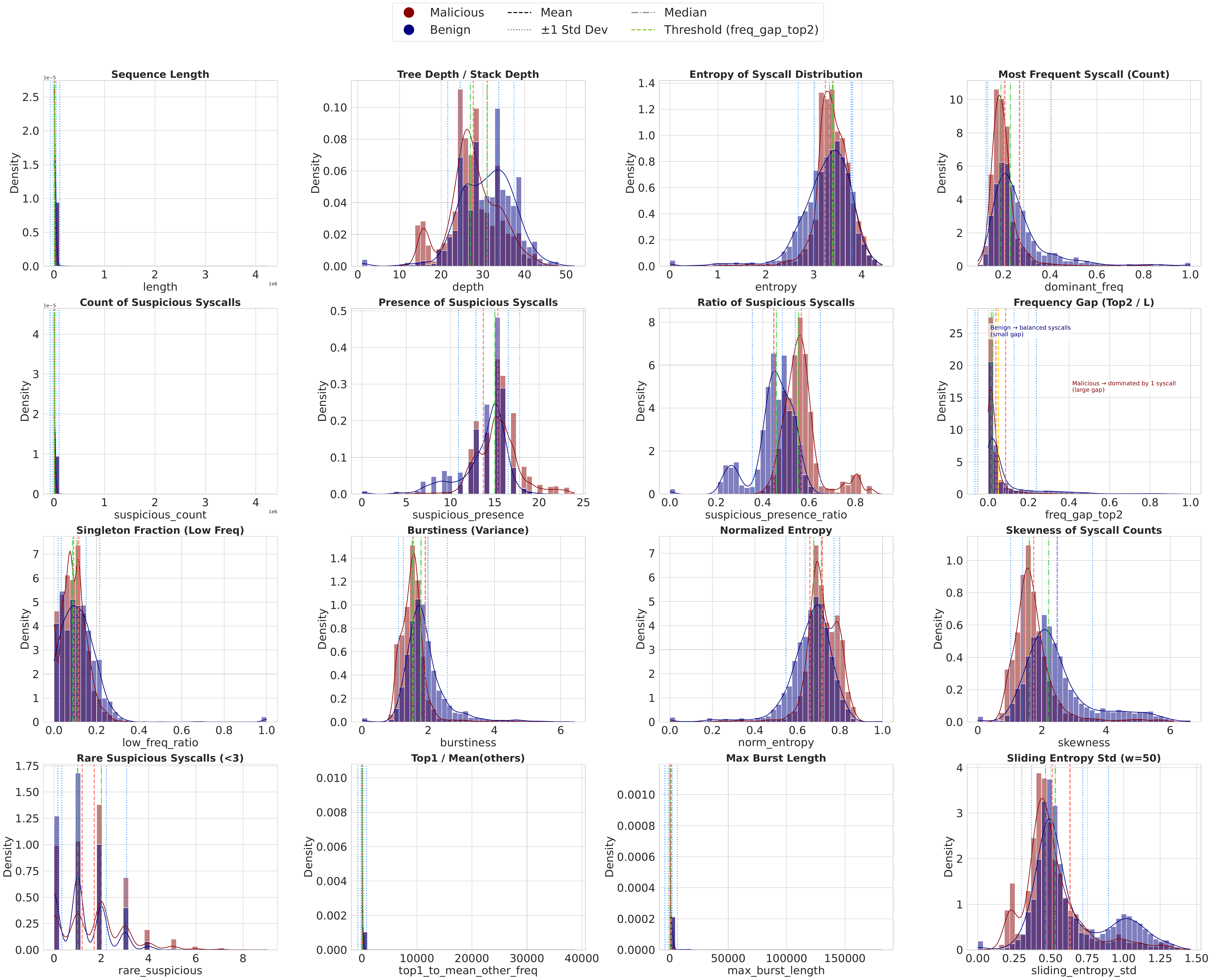}
    \caption{Density distributions of the 16-engineered features for benign (blue) and malicious (red) applications. Each subplot contrasts feature values across classes, with dashed lines marking class-specific means and dotted lines indicating \(\pm 1\) standard deviation. Features such as suspicious presence ratio, frequency gap (Top2/L), and sliding entropy standard deviation exhibit clear separation between classes. In particular, malicious applications cluster towards higher suspicious ratios, larger burst lengths, and more skewed system call distributions, whereas benign traces show balanced system call usage and higher entropy stability. These patterns underscore the discriminative strength of statistical and structural anomalies in system call behavior, even without semantic feature modeling.}
    \label{fig:density_features}
\end{figure*}

To assess the discriminative potential of the engineered descriptors, we analyzed their empirical distributions across benign and malicious samples. Figure~\ref{fig:density_features} presents kernel density estimates for each of the 16 features, enabling direct visual comparison across classes.

\begin{enumerate}
    \item \textbf{Suspicious presence ratio:} Benign samples cluster around 0.40–0.55, whereas malware traces typically fall within 0.10–0.20. This reflects the broader system call usage diversity in benign apps and the narrow, repetitive focus of malware.

    \item \textbf{Skewness:} Malicious samples frequently exceed skewness values of 2.5, suggesting heavy-tailed distributions dominated by a few system call types. Benign traces tend to maintain more balanced distributions (skewness < 2.0).

    \item \textbf{Normalized entropy:} Benign traces average around 0.70, reflecting balanced system call usage. Malware traces often exhibit entropy below 0.50, consistent with repetitive behavior and reduced functional diversity.

    \item \textbf{Top-2 frequency gap:} Malware often shows a large gap between the two most frequent system calls, indicating strong dominance of a single call. Benign traces display smaller, more even gaps.

    \item \textbf{Burstiness and max burst length:} Malicious traces exhibit extended runs of identical system calls, leading to high burstiness and long maximum burst lengths. Benign apps show more variable and fragmented bursts.

    \item \textbf{Structural metrics (Depth, Length):} Benign samples span a broader set of unique system calls (depth), and although both classes vary in sequence length, benign traces typically reflect more diverse logic paths.

    \item \textbf{Suspicious indicators (Count, Rare):} While both classes may invoke \(\mathcal{V}_m\) system calls, benign apps do so in more diffuse, lower-frequency patterns. Malware focuses on a few suspicious calls, leading to fewer rare occurrences and lower overall counts.
\end{enumerate}

These class-wise divergences validate the design of the feature set and directly support \textbf{RQ2}. The integration of macro-level descriptors (e.g., entropy, skewness) with micro-level structural signals (e.g., burst length, rare system call presence) enables robust and interpretable separation of benign and malicious traces, even in the absence of semantic or manual feature engineering. This multi-view representation serves as a stable foundation for subsequent filtering and classification tasks.
%%%%%%%%%%%%%%%%%%%%%%%%%%%%%%5
% \usepackage{graphicx}
\begin{table*}[h!]
\centering
\caption{Sixteen system call-based statistical features that characterize the behavioral differences between benign and malicious applications. Each feature is extracted from raw system call sequences and quantifies how system calls appear, recur, or vary in frequency, not merely which system calls are present. Abbreviations of feature names are given in parentheses.}
\label{tab:1}
\resizebox{2.05\columnwidth}{!}{%
\begin{tabular}{ll}
\hline
\textbf{Feature Name (Abbr.)} & \textbf{Description} \\ \hline
length (\textbf{len}) & Total number of system calls in the sequence. \\ \hline
depth (\textbf{dep}) & Number of unique system calls (i.e., system call vocabulary size). \\ \hline
entropy (\textbf{ent}) & Shannon entropy of system call distribution (measures unpredictability). \\ \hline
norm\_entropy (\textbf{nent}) & Normalized entropy (entropy divided by $\log_2$(depth)). \\ \hline
dominant\_freq (\textbf{df}) & Frequency of the most common system call (as a fraction of total). \\ \hline
suspicious\_count (\textbf{sc}) & Total number of suspicious system calls in the sequence. \\ \hline
suspicious\_presence (\textbf{sp}) & Number of unique suspicious system calls present. \\ \hline
suspicious\_presence\_ratio (\textbf{spr}) & Fraction of unique suspicious system calls (suspicious\_presence / depth). \\ \hline
freq\_gap\_top2 (\textbf{fg2}) & Difference between top-2 system call frequencies divided by sequence length. High values indicate dominance by one system call. \\ \hline
low\_freq\_ratio (\textbf{lfr}) & Fraction of system calls that occur only once (singletons/depth). \\ \hline
burstiness (\textbf{burst}) & Variance-to-mean ratio of system call frequencies (higher if few system calls dominate). \\ \hline
skewness (\textbf{skew}) & Skewness of system call count distribution (positive = right-tailed). \\ \hline
rare\_suspicious (\textbf{rare}) & Number of suspicious system calls that appear fewer than three times. \\ \hline
top1\_to\_mean\_other\_freq (\textbf{t1mo}) & Ratio of the most frequent system call to the mean frequency of others. \\ \hline
max\_burst\_length (\textbf{mbl}) & Longest consecutive streak of the same system call. \\ \hline
sliding\_entropy\_std (\textbf{se\_std}) & Standard deviation of entropy computed over a sliding window (captures local unpredictability). \\ \hline
\end{tabular}%
}
\end{table*}

%%%%%%%%%%%%%%%%%%%%%%%%%%
%%%%%%%%%%%%%%%%%%%%%%%%%%%%%%%%%%%%%
%@@@@@@@@@@@@@@@@@@@@@@@@@@@@@@@@@@@@@@@@@@@@@@@@@@@@@@@@@@@@@@@@@@@@@@@@@@@@@@@@@@@@@@@@@@@@@@@@@@@@
\subsection{Statistical separability}
\label{sec:5.7}
To quantitatively assess the discriminative power of the engineered descriptors, we employed three complementary metrics: (1) Cohen’s \(d\) effect size, (2) KS statistic, and (3) Mann–Whitney \(U\) test. Robustness was evaluated via 200 bootstrap resamples, and the Benjamini–Hochberg procedure was applied to control FDR at \(\alpha = 0.1\). The results, summarized in Table~\ref{tab:effect_sizes}, confirm that a compact subset of features offers strong and statistically significant separation between benign and malicious system call traces.
\paragraph{Strong discriminators:}
The feature \texttt{suspicious\_presence\_ratio} emerged as the most effective discriminator, achieving a large effect size (\(d = 1.35\)) and extremely low FDR-adjusted \(p\)-values in both KS and \(U\) tests (\(p < 10^{-300}\)). This aligns with earlier observations that benign applications invoke a wider variety of system calls, whereas malware concentrates on a narrow and repetitive subset. Other high-performing descriptors include \texttt{skewness} (\(d = -0.80\)) and \texttt{burstiness} (\(d = -0.65\)), reflecting the heavy-tailed and repetitive patterns typical of malicious traces.
\paragraph{Moderate discriminators:}
Several additional features exhibited moderate but consistent class separation, including \texttt{norm\_entropy} (\(d = 0.59\)), \texttt{dominant\_freq} (\(d = -0.56\)), \texttt{depth} (\(d = -0.53\)), and \texttt{sliding\_entropy\_std} (\(d = -0.51\)). These descriptors capture entropy loss, low structural diversity, and local volatility-traits that correlate with scripted or constrained execution paths observed in malware.

\begin{figure}[!t]
    \centering
    \includegraphics[width=1\linewidth]{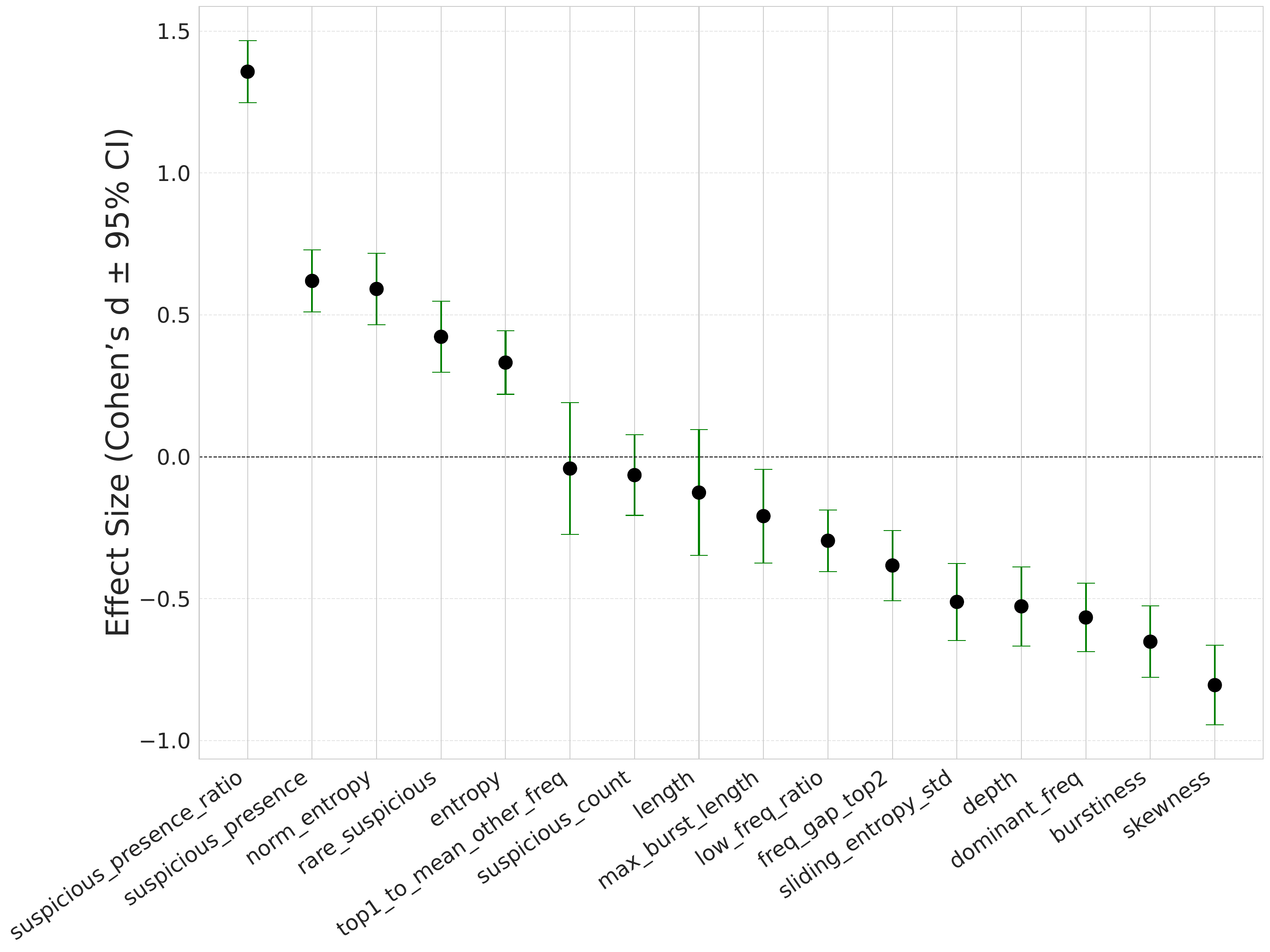}
    \caption{Effect sizes (Cohen’s $d$) with 95\% bootstrap confidence intervals for each engineered feature. Features are ranked by absolute effect size. Green intervals denote statistically significant features under FDR correction. }
    \label{fig:effect_size_plot}
\end{figure}

\paragraph{Complementary indicators:}
Lower-impact but statistically significant features such as \texttt{rare\_suspicious} (\(d = 0.42\)), \texttt{freq\_gap\_top2} (\(d = -0.38\)), and \texttt{entropy} (\(d = 0.33\)) contributed additional behavioral signals. While less discriminative in isolation, these metrics support composite modeling by capturing nuanced variations in system call behavior. Figure~\ref{fig:effect_size_plot} visualizes the top-ranked features with 95\% bootstrap confidence intervals. All highlighted descriptors remained statistically significant under both nonparametric tests after FDR correction, confirming their reliability. This reinforces the robustness and interpretability of the feature set, demonstrating that behavioral distinctions between benign and malicious traces persist across resampling and statistical noise. These findings directly address \textbf{RQ2}, establishing that the engineered descriptors offer stable, explainable, and statistically grounded class separation, forming a strong basis for subsequent filtering and classification.
% \usepackage{graphicx}
\begin{table*}[!t]
\centering
\caption{Feature-wise effect sizes ($d$), adjusted $p$-values from KS and Mann--Whitney $U$ tests, and significance flags after FDR correction.}
\label{tab:effect_sizes}
\resizebox{\textwidth}{!}{%
\begin{tabular}{lrrrrrrrl}
\hline
\multicolumn{1}{c}{\textbf{Feature}} &
  \multicolumn{1}{c}{\textbf{Cohen\_d}} &
  \multicolumn{1}{c}{\textbf{d\_boot\_mean}} &
  \multicolumn{1}{c}{\textbf{d\_boot\_std}} &
  \multicolumn{1}{c}{\textbf{KS\_stat}} &
  \multicolumn{1}{c}{\textbf{KS\_p}} &
  \multicolumn{1}{c}{\textbf{U\_stat}} &
  \multicolumn{1}{c}{\textbf{U\_p}} &
  \multicolumn{1}{c}{\textbf{significant}} \\ \hline
suspicious\_presence\_ratio & 1.35307   & 1.35618   & 0.023136 & 0.55337  & 1.67488e-321 & 7.15128e+06 & 0            & True \\
suspicious\_presence        & 0.617385  & 0.618305  & 0.021936 & 0.221521 & 1.25911e-61  & 5.3795e+06  & 1.1472e-87   & True \\
norm\_entropy               & 0.590858  & 0.588217  & 0.027738 & 0.274107 & 1.55385e-94  & 5.60705e+06 & 8.12444e-119 & True \\
rare\_suspicious            & 0.420672  & 0.420041  & 0.026364 & 0.208638 & 1.1465e-54   & 5.02218e+06 & 4.25179e-47  & True \\
entropy                     & 0.327622  & 0.325452  & 0.022516 & 0.208027 & 2.38995e-54  & 4.77368e+06 & 1.20634e-23  & True \\
top1\_to\_mean\_other\_freq & -0.032516 & -0.051029 & 0.057385 & 0.416272 & 2.60097e-221 & 2.00747e+06 & 5.69931e-248 & True \\
suspicious\_count           & -0.052858 & -0.062591 & 0.023168 & 0.124039 & 1.59355e-19  & 3.68154e+06 & 5.49124e-13  & True \\
length                      & -0.103428 & -0.126415 & 0.042099 & 0.196046 & 2.79532e-48  & 3.06785e+06 & 4.68793e-64  & True \\
max\_burst\_length          & -0.20025  & -0.210048 & 0.034955 & 0.193046 & 8.08709e-47  & 3.82428e+06 & 7.01226e-07  & True \\
low\_freq\_ratio            & -0.296895 & -0.297333 & 0.021362 & 0.158907 & 8.31588e-32  & 3.51653e+06 & 8.8576e-23   & True \\
freq\_gap\_top2             & -0.384652 & -0.385188 & 0.026486 & 0.214792 & 6.14212e-58  & 3.00129e+06 & 4.96924e-72  & True \\
sliding\_entropy\_std       & -0.511659 & -0.512387 & 0.026716 & 0.237558 & 6.82953e-71  & 2.89082e+06 & 2.55582e-86  & True \\
depth                       & -0.527951 & -0.531798 & 0.02759  & 0.257422 & 2.65184e-83  & 2.8646e+06  & 3.82693e-90  & True \\
dominant\_freq              & -0.562785 & -0.562523 & 0.025286 & 0.339031 & 2.15374e-145 & 2.52714e+06 & 1.1494e-142  & True \\
burstiness                  & -0.647928 & -0.648223 & 0.027566 & 0.36623  & 3.6091e-170  & 2.25407e+06 & 2.30431e-194 & True \\
skewness                    & -0.801917 & -0.802991 & 0.027553 & 0.437556 & 2.58117e-245 & 1.96339e+06 & 3.01445e-258 & True \\ \hline
\end{tabular}%
}
\end{table*}
%@@@@@@@@@@@@@@@@@@@@@@@@@@@
%@@@@@@@@@@@@@@@@@@@@@@@@@@@@@@@@@@@@@@@@@@@@
%@@@@@@@@@@@@@@@@@@@@@@@@@@@@@@@@@@@@@@@@@@@@@@@@@@@@@@@@@@@@@@@
\subsection{Final feature selection}
\label{sec:5.7.1}

\begin{figure}[!t]
    \centering
    \includegraphics[width=\linewidth]{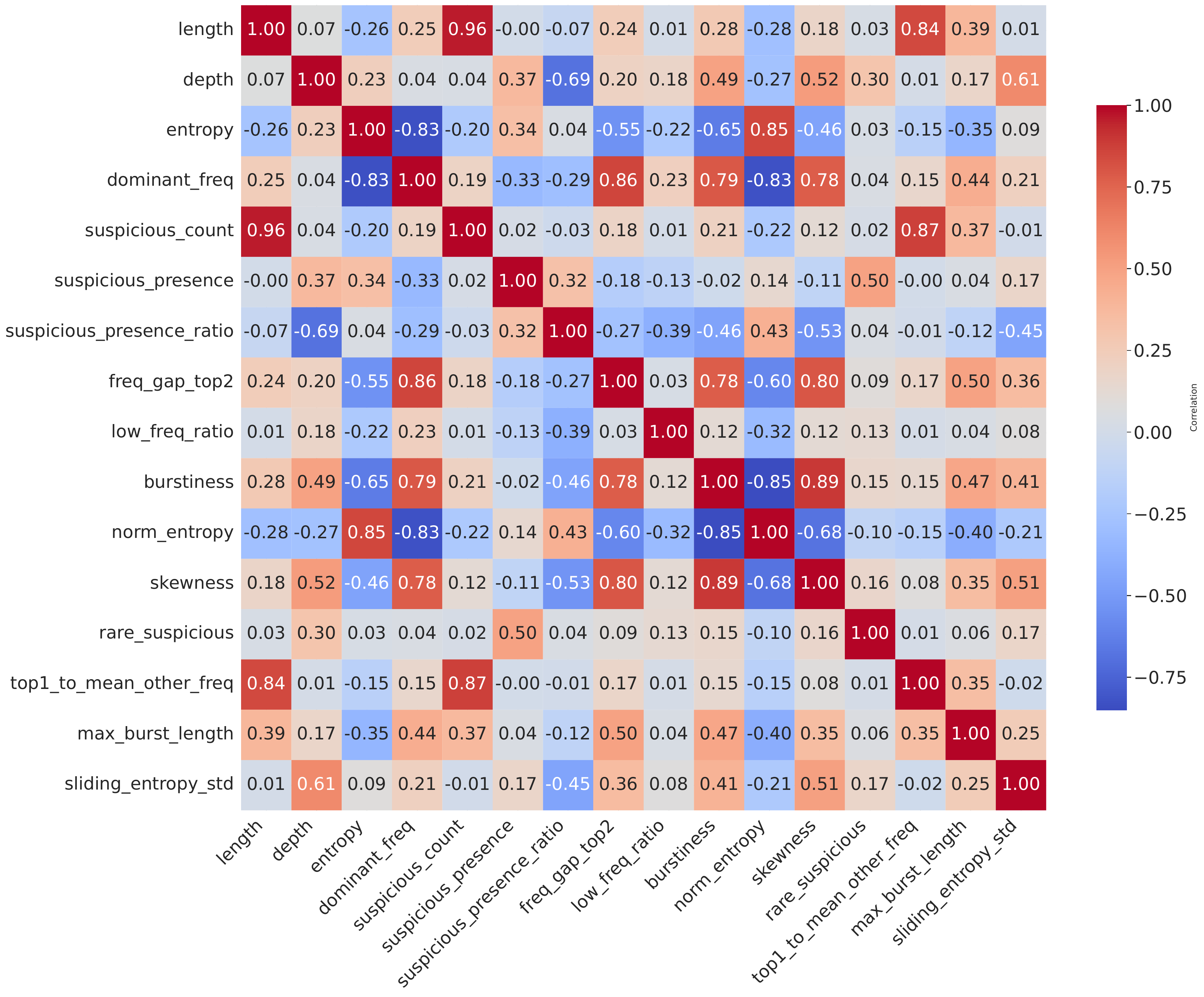}
    \caption{Correlation matrix across the full 16-dimensional descriptor space.}
    \label{fig:correlation_matrix}
\end{figure}

To balance interpretability with discriminative power, we performed feature ranking and redundancy pruning across the 16 engineered descriptors. This process combined statistical significance (FDR-adjusted \(p < 0.1\)), large effect size (Cohen's \(d\)), and pairwise correlation filtering, as illustrated in Fig.~\ref{fig:correlation_matrix}. The result is a compact, stable subset of 10 features that retains over 95\% of the total separability while minimizing collinearity and overfitting risk.

The final selected features are:

{\small
\begin{equation*}
\left\{
\begin{aligned}
&\texttt{suspicious\_presence\_ratio},\\
&\texttt{skewness},\
 \texttt{burstiness},\\
&\texttt{suspicious\_presence},\\
&\texttt{norm\_entropy},\\
&\texttt{dominant\_frequency},\
 \texttt{depth},\\
&\texttt{sliding\_entropy\_std},\\
&\texttt{rare\_suspicious},\
 \texttt{freq\_gap\_top2}
\end{aligned}
\right\}
\end{equation*}
}

This subset maintains balanced representation across the three conceptual categories, which are Suspicious Indicators (\texttt{suspicious\_presence}, \texttt{rare\_suspicious}, \texttt{suspicious\_presence\_ ratio}), Statistical Irregularities(\texttt{norm\_entropy},\texttt{skewness},\newline \texttt{burstiness}), and  Structural Properties(\texttt{sliding\_entropy\_std}, \texttt{dominant\_frequency}, \texttt{depth},     \texttt{freq\_gap\_top2}). Among these, \texttt{suspicious\_presence\_ratio} consistently emerged as the most discriminative, exhibiting the highest effect size and statistical significance under resampling. Entropy-related descriptors (\texttt{sliding\_entropy\_std} and \texttt{norm\_entropy}) were also retained for their ability to quantify behavioral diversity and temporal volatility. Features such as \texttt{sequence\_length}, \texttt{max\_burst\_length}, and \texttt{low\_freq\_ratio} were excluded due to weak separation or high correlation with stronger signals. This refined set supports interpretable and efficient modeling, making it well-suited for deployment in resource-constrained environments such as Android or IoT malware detection pipelines.

%@@@@@@@@@@@@@@@@@@@@@@@@@@@@@@@@@@@@@@@@@@@@@@@@@@@@@@ 

%@@@@@@@@@@@@@@@@@@@@@@@@@@@@@@@@@@@@@@@@@@@@@@@@@@@@@@  
\subsection{Threshold-based dataset sanitization}
\label{sec:5.8}
%@@@@@@@@@@@@@@@@@@@@@@@@@@@@@@@@@@@@@@@@@@@@@@@@@@@@@@@@@@@@@@  
This section addresses \textbf{RQ3} by evaluating whether threshold-based pruning can improve class separability by removing noisy benign samples that mimic malware behavior. The pruning strategy is guided by benign percentile thresholds and feature-level consensus. To connect the quantitative results with practical implications, we relate key performance metrics such as discriminative gap $\Delta$, AUC, and benign removal rate to their effects on dataset integrity.

\subsubsection{Effect of varying \texorpdfstring{$k$}{k}}
We conducted a comprehensive sweep over \(k = 1\) to \(k = 10\), using the 10 selected behavioral descriptors (Section~\ref{sec:5.7.1}). Each setting defines how many features must exceed their respective direction-aware thresholds (based on percentiles of the malware distribution) for an application to be flagged. Full numeric results are provided in Appendix~A, while visual trade-off plots appear in Appendix~B.

\textbf{Key findings are summarized below:}

\begin{itemize}
    \item \textbf{Single-feature filtering ($k=1$):} At $P_{92}$, it flagged $85.3\%$ of malware and removed $39.1\%$ of benign traces ($\Delta = +46.2\%$, AUC $= 0.792$). This yields aggressive coverage but incurs substantial benign pruning, reducing dataset size.

    \item \textbf{Dual-feature voting ($k=2$):}  
    At $P_{85}$, two-feature voting improves discrimination, with $\Delta = +51.4\%$. Malware coverage remains strong at $83.9\%$, while benign removal drops to $32.6\%$, confirming improved selectivity over $k=1$.

    \item \textbf{Optimal configuration ($k=3$):}  
    Thresholding on any 3 of 10 features at $P_{80}$ provides the best trade-off: $\Delta = +52.8\%$, malware coverage $=79.95\%$, and benign removal $=27.1\%$. This configuration maximizes class separation while preserving dataset integrity.

    \item \textbf{Diminishing returns ($k=4$--$6$):}  
    As $k$ increases, sanitization becomes over-constrained. For $k=4$ ($P_{75}$), the gap narrows to $+50.5\%$ and malware coverage drops to $75.9\%$. By $k=5$, benign pruning rises again ($31.5\%$), weakening the balance.

    \item \textbf{Over constraint zone ($k=7$):}  
    At $P_{50}$, $k=7$ flagged $92.6\%$ of malware but removed $56.5\%$ of benign. While recall was very high, this halved the benign dataset, introducing bias and reducing representativeness. Thus, $k=7$ is unsuitable for balanced sanitization.

    \item \textbf{Degenerate filtering ($k=8$--$10$):}  
    Sanitizers with $k \geq 8$ collapsed. AUC fell sharply ($0.708$ at $k=8$; $0.293$ at $k=10$). Maximum discriminative gaps narrowed ($41.5\%$ at $k=8$, $27.4\%$ at $k=10$). At $k=10$, benign was flagged disproportionately, yielding nearly degenerate performance.
\end{itemize}

\begin{figure*}[!t]
    \centering
    \setlength{\tabcolsep}{2pt}
    \begin{tabular}{@{}cccc@{}}
    % Row 1
    \begin{subfigure}{0.23\textwidth}
      \includegraphics[width=\linewidth]{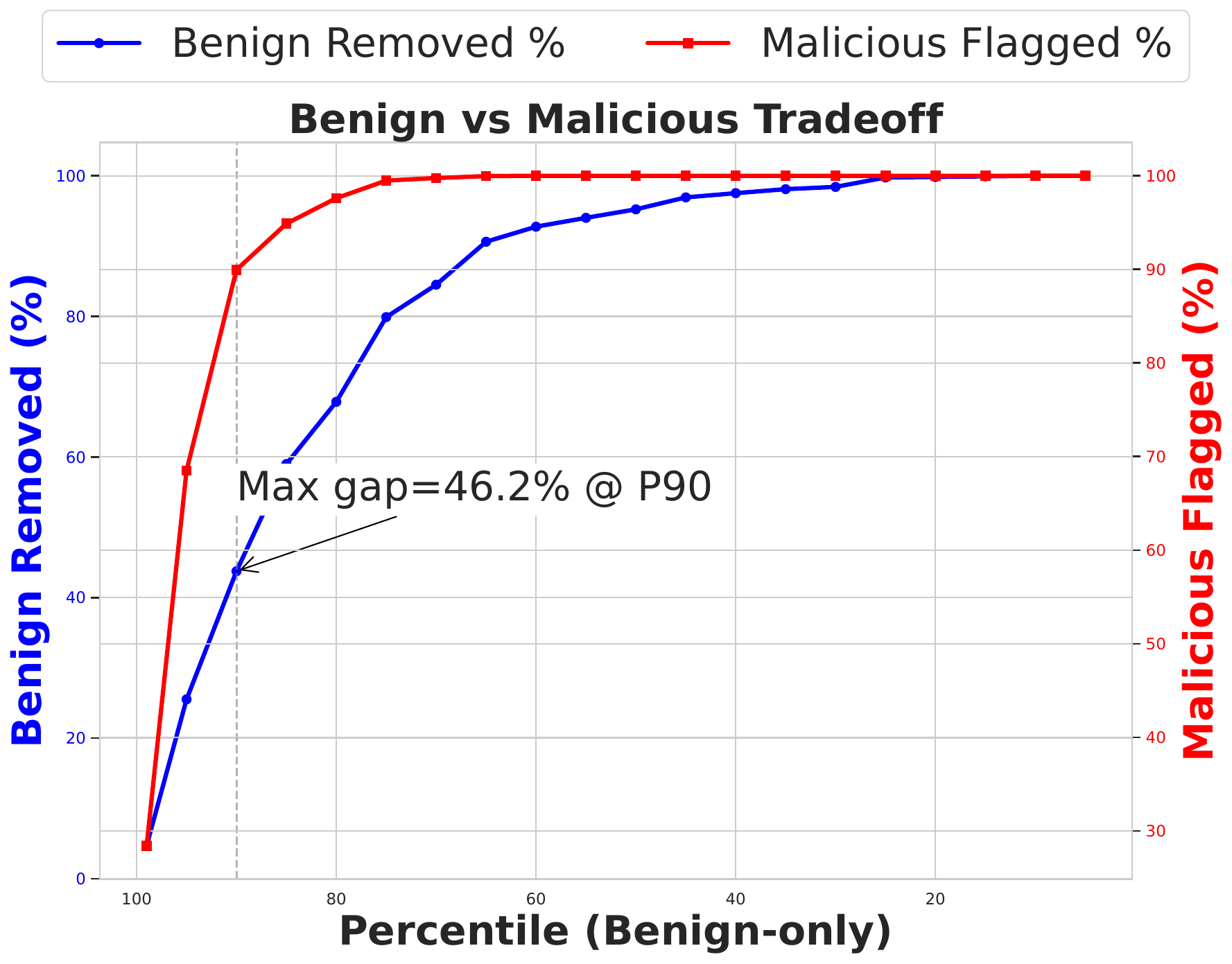}
      \caption{K=1}
    \end{subfigure} &
    \begin{subfigure}{0.23\textwidth}
      \includegraphics[width=\linewidth]{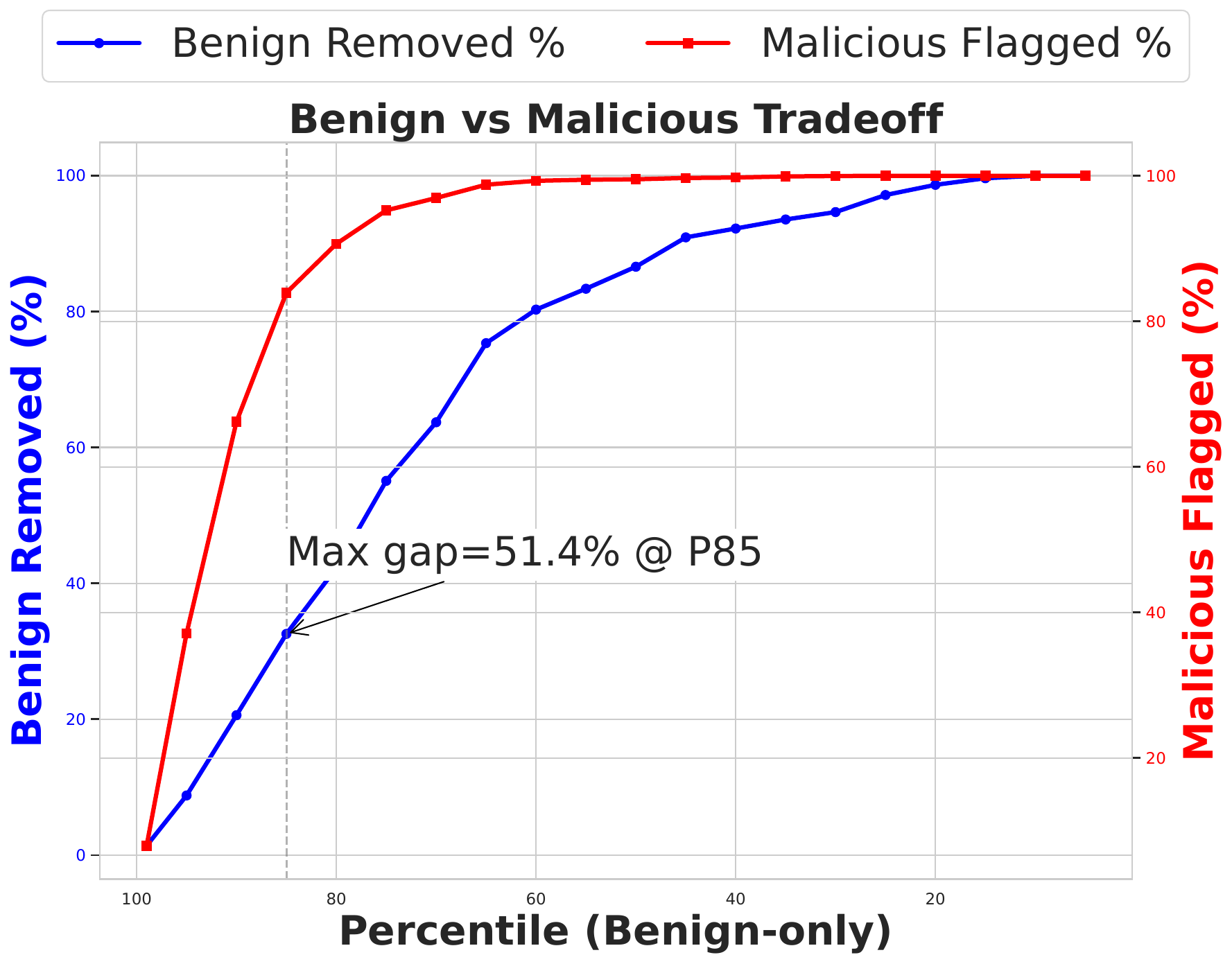}
      \caption{K=2}
    \end{subfigure} &
    \begin{subfigure}{0.23\textwidth}
      \includegraphics[width=\linewidth]{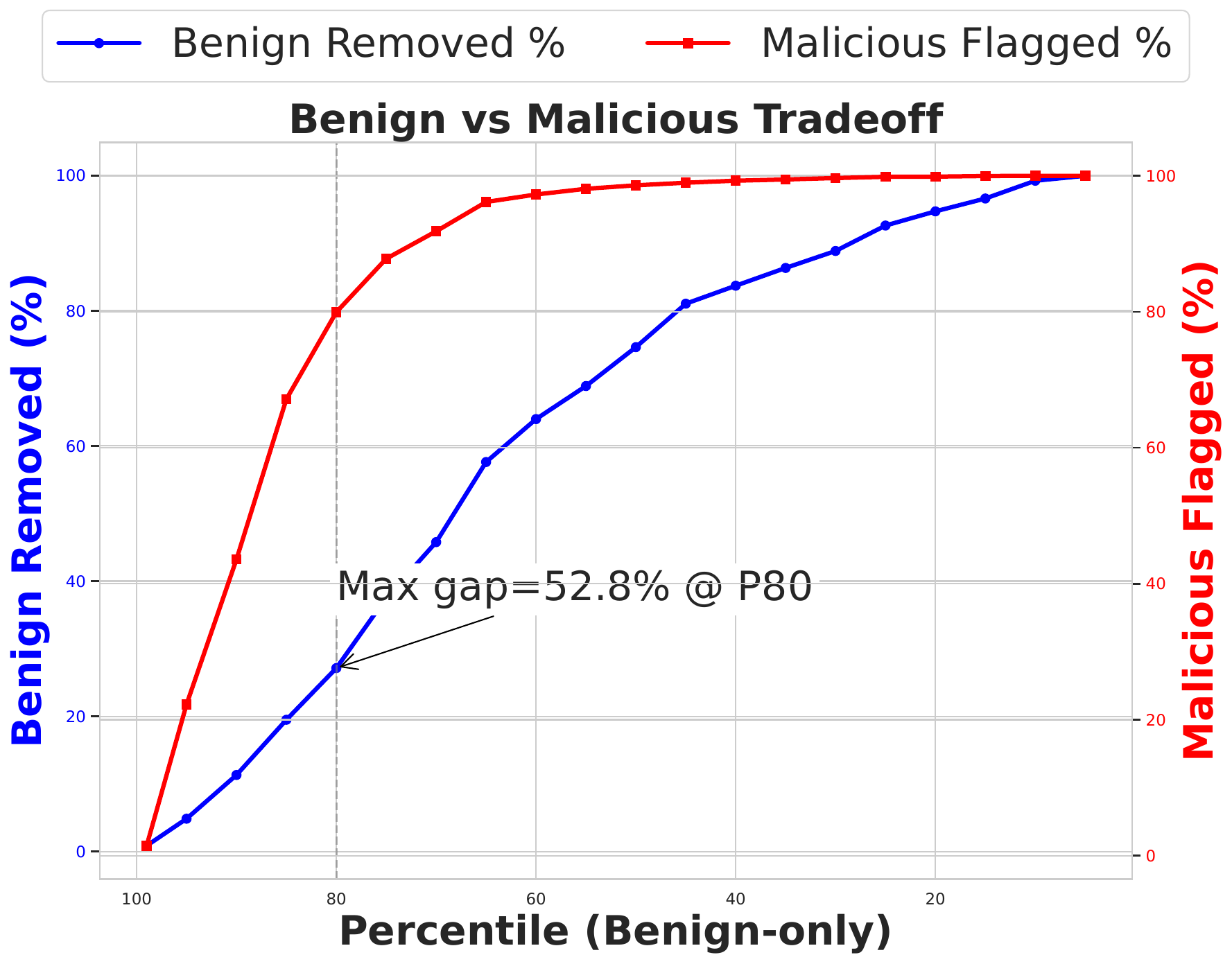}
      \caption{K=3}
    \end{subfigure} &
    \begin{subfigure}{0.23\textwidth}
      \includegraphics[width=\linewidth]{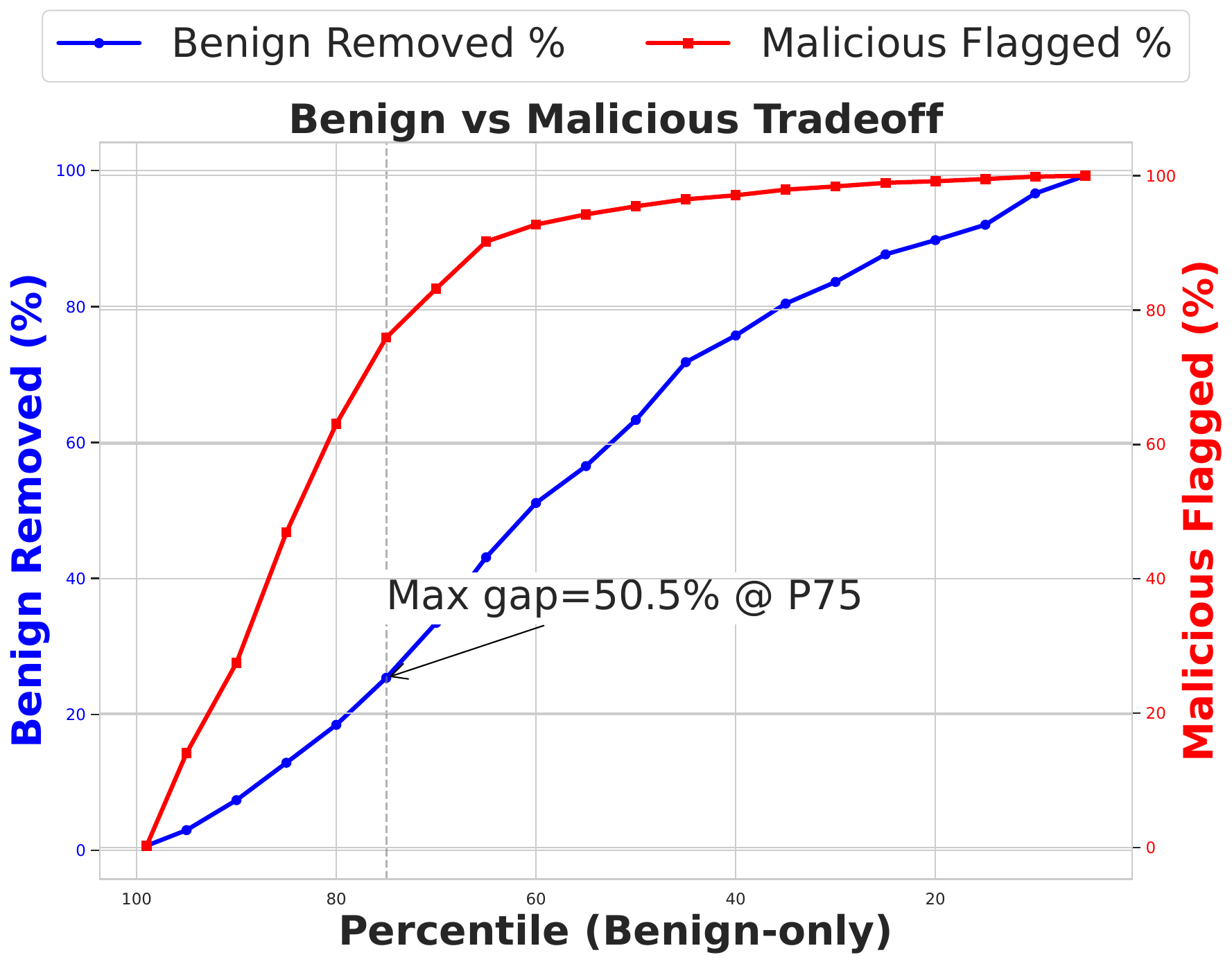}
      \caption{K=4}
    \end{subfigure} \\[1ex]

    % Row 2
    \begin{subfigure}{0.23\textwidth}
      \includegraphics[width=\linewidth]{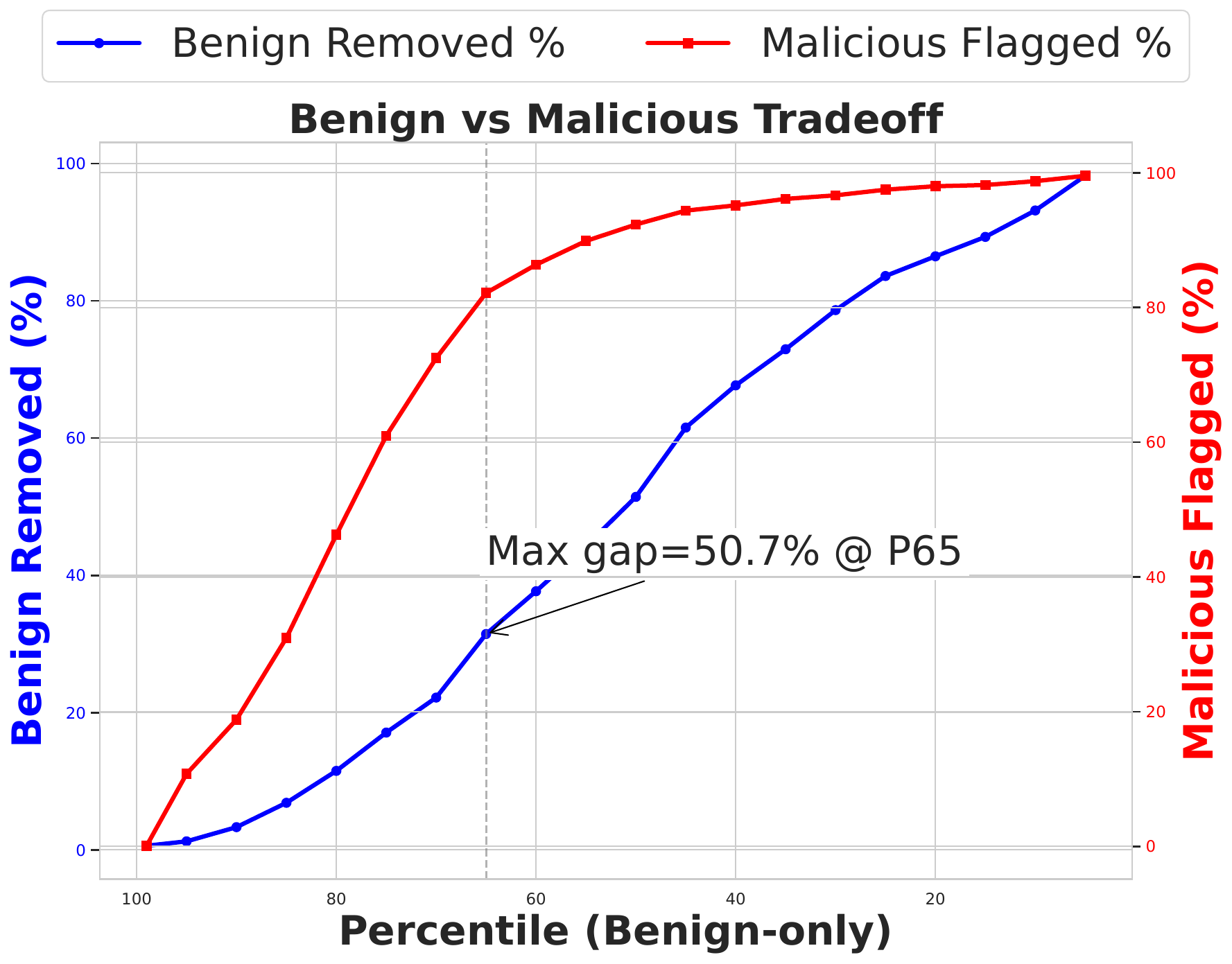}
      \caption{K=5}
    \end{subfigure} &
    \begin{subfigure}{0.23\textwidth}
      \includegraphics[width=\linewidth]{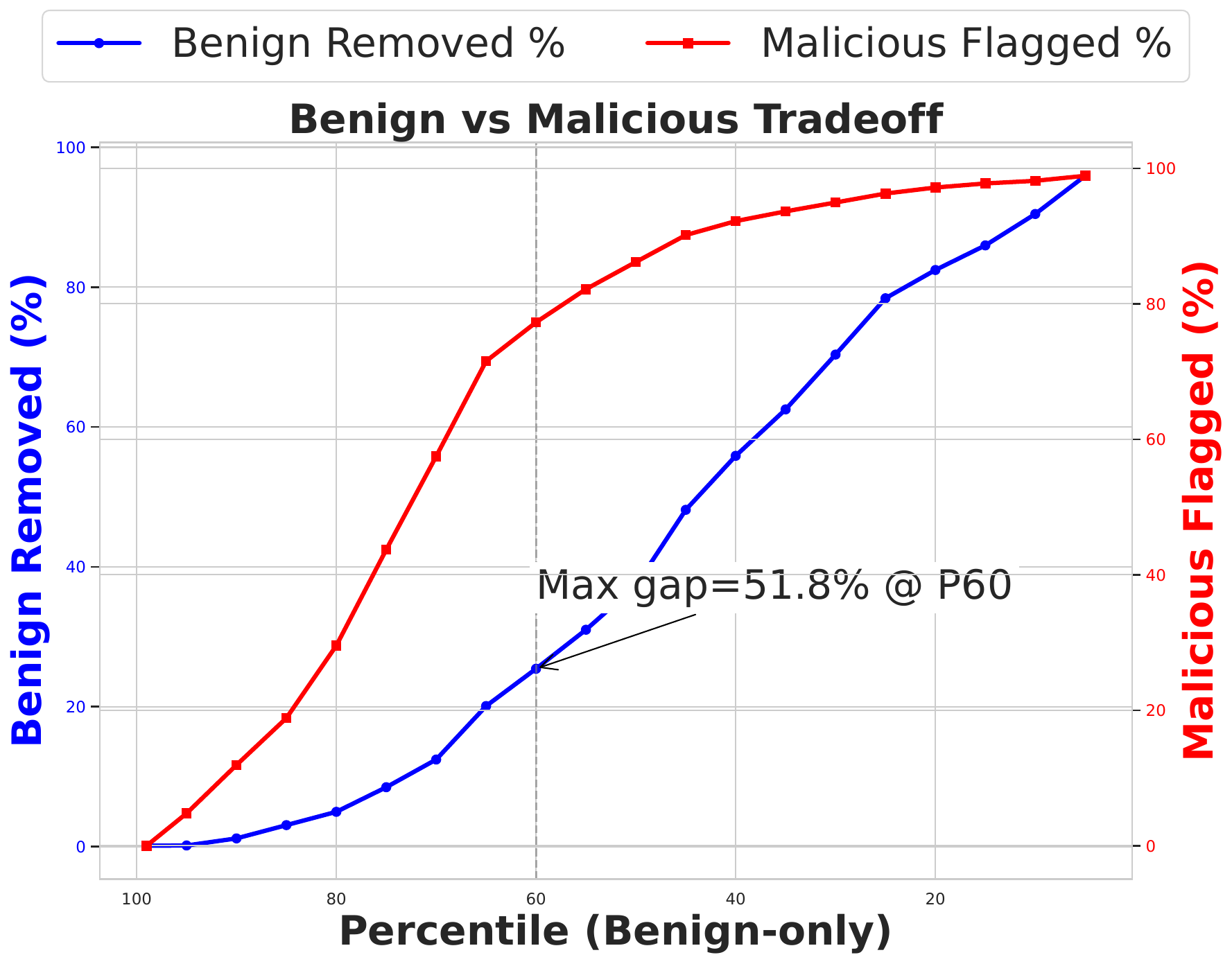}
      \caption{K=6}
    \end{subfigure} &
    \begin{subfigure}{0.23\textwidth}
      \includegraphics[width=\linewidth]{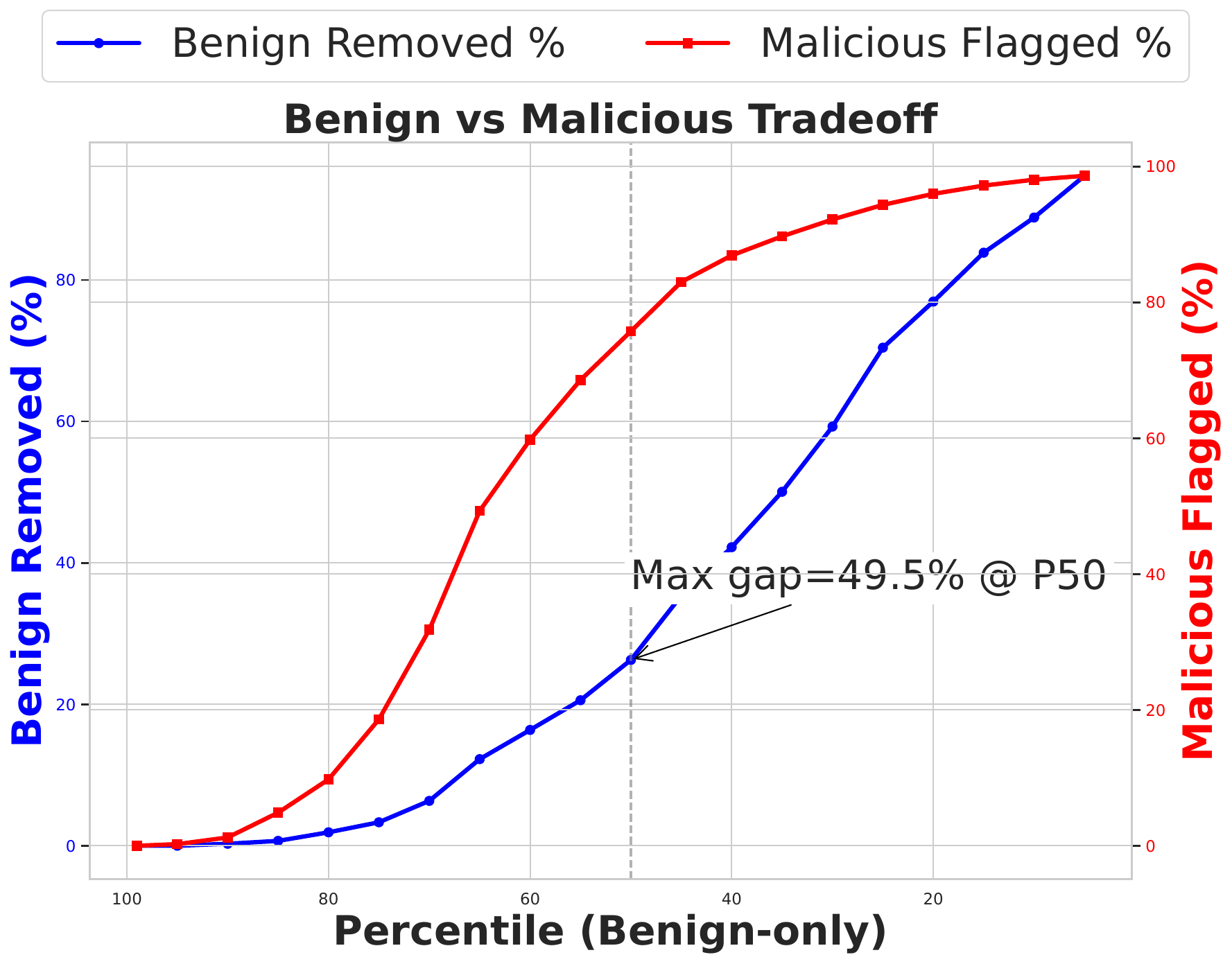}
      \caption{K=7}
    \end{subfigure} &
    \begin{subfigure}{0.23\textwidth}
      \includegraphics[width=\linewidth]{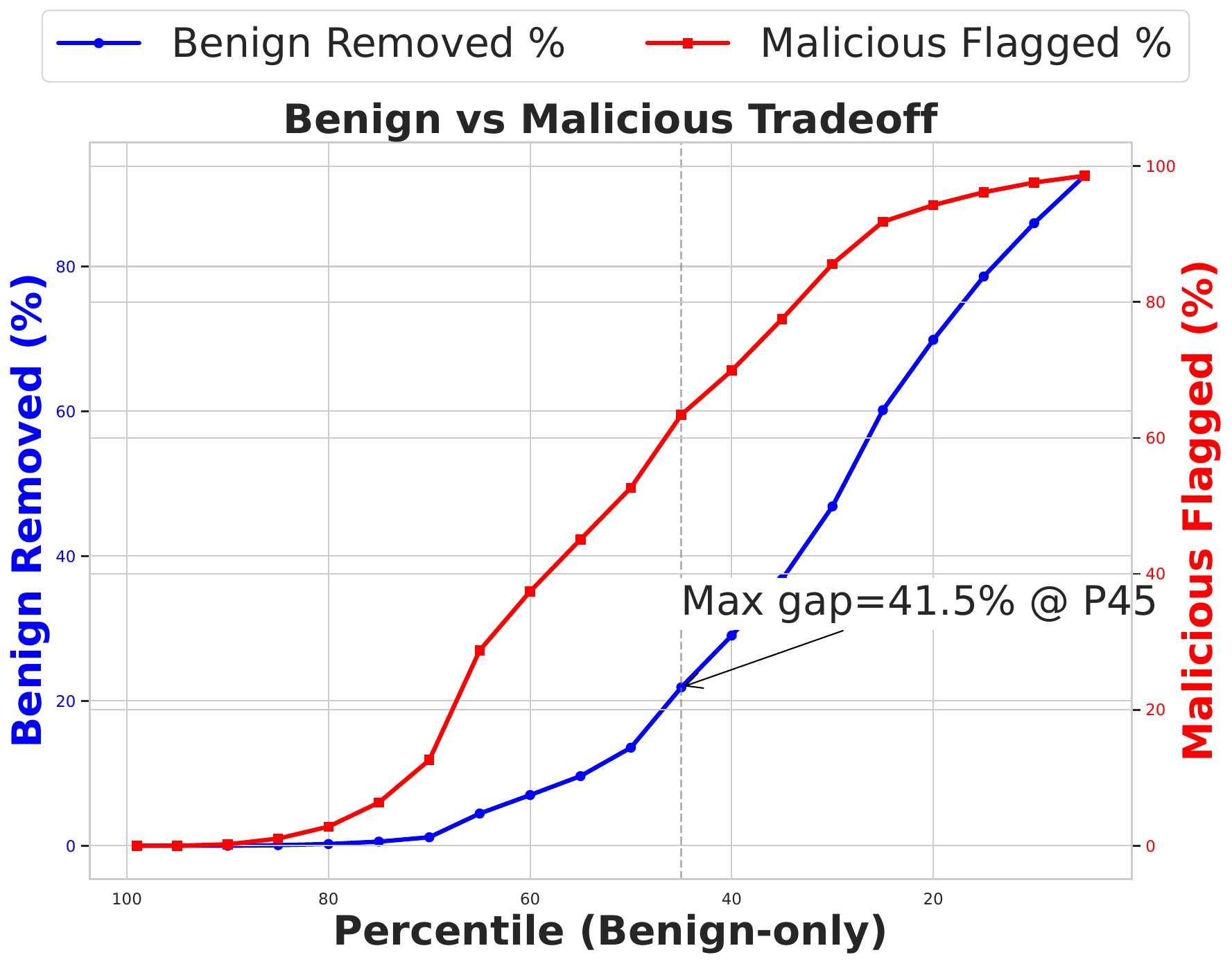}
      \caption{K=8}
    \end{subfigure} \\[1ex]

    % Row 3 (only 2 figures)
    \begin{subfigure}{0.23\textwidth}
      \includegraphics[width=\linewidth]{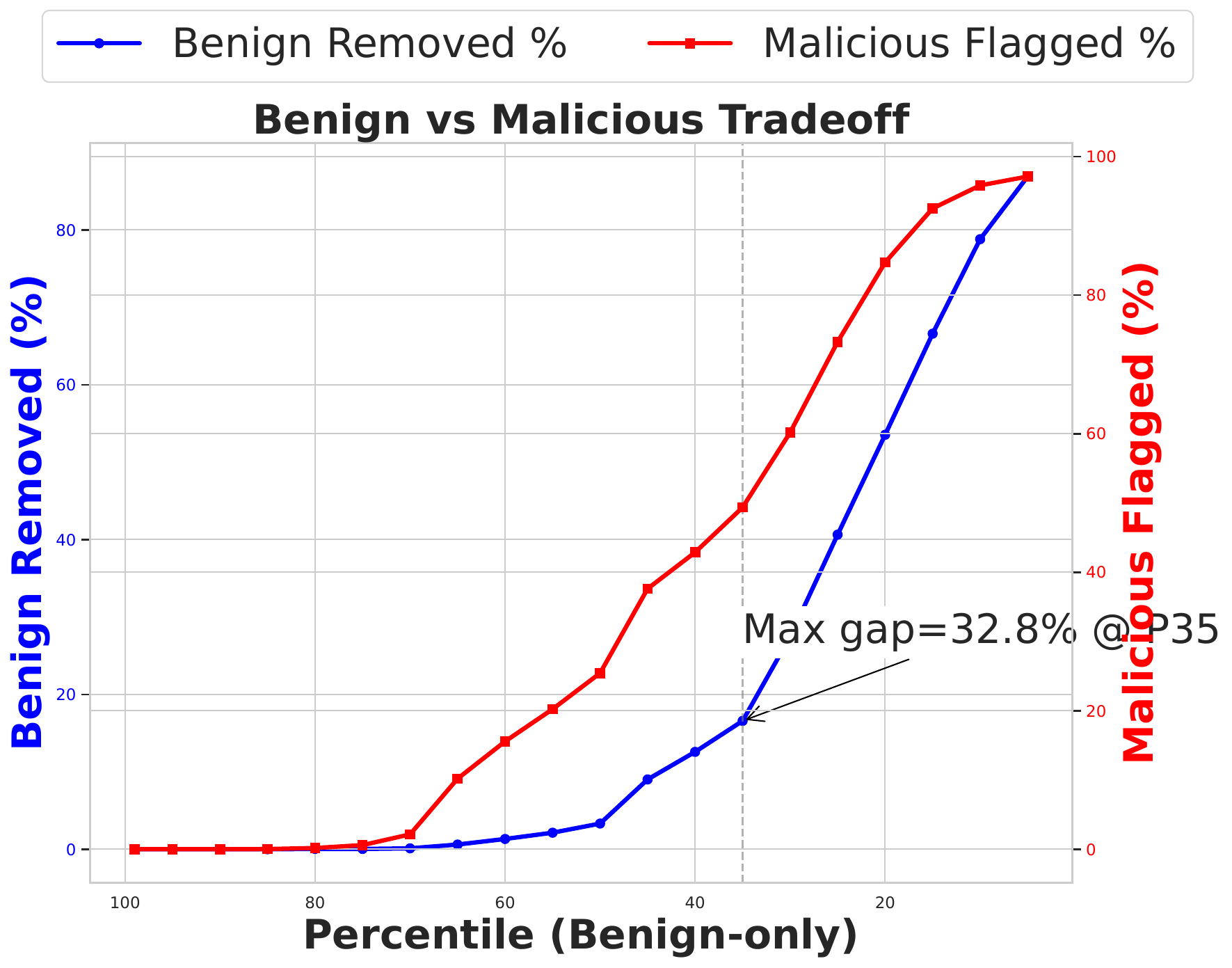}
      \caption{K=9}
    \end{subfigure} &
    \begin{subfigure}{0.23\textwidth}
      \includegraphics[width=\linewidth]{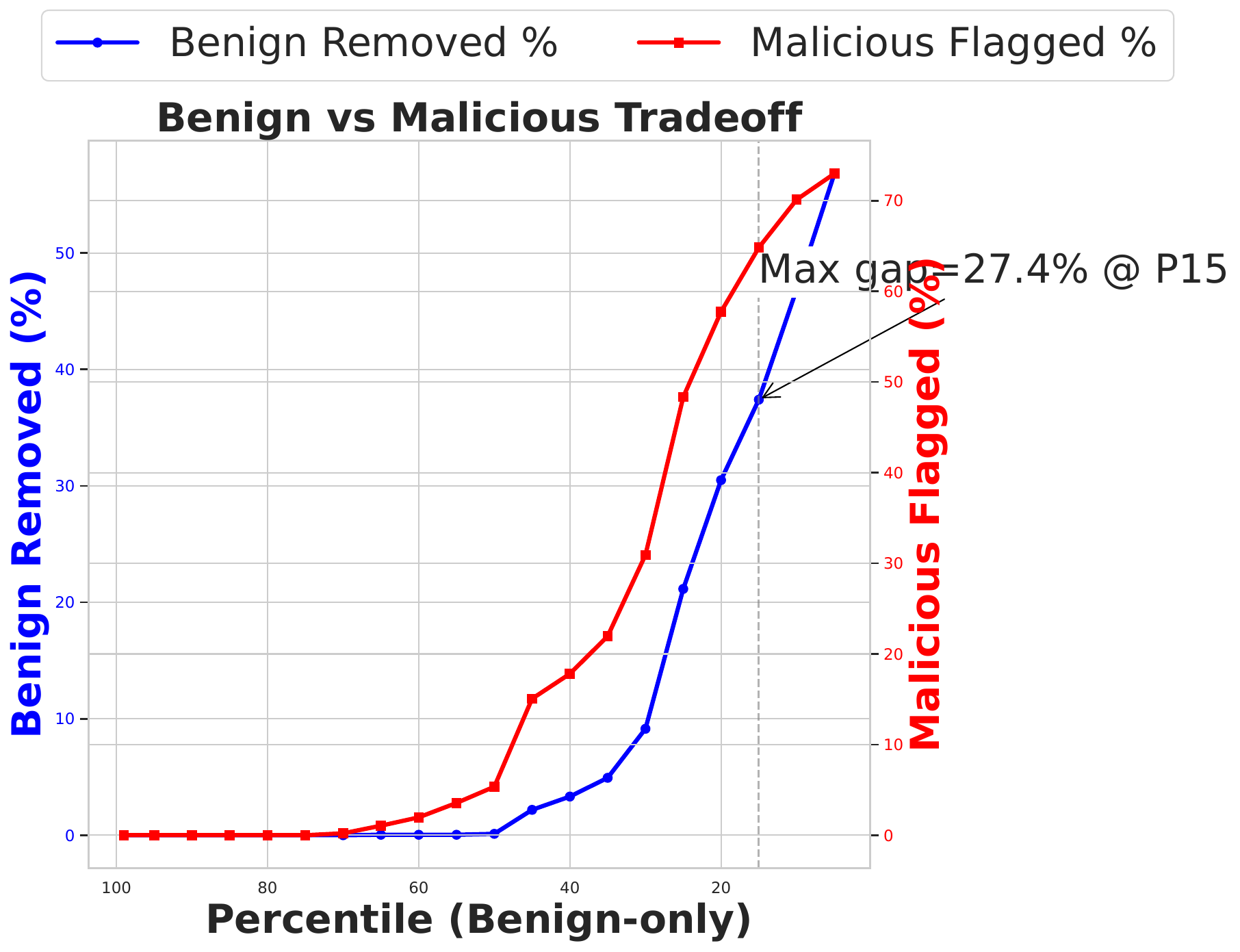}
      \caption{K=10}
    \end{subfigure} &
    & % empty column
    % leave 4th column blank
  \end{tabular}

  \caption{Gap analysis of threshold based sanitization across $k = 1$--$10$ features. 
  \textit{Each subplot shows, as a function of the benign-only percentile threshold, the percentage of benign applications removed (blue, left $y$-axis) and malicious applications flagged (red, right $y$-axis). The dashed vertical line and annotation in each subplot indicate the percentile at which the discriminative gap $(\text{MR} - \text{BR})$ is maximized. 
The largest gap (52.8\% at $P_{80}$) occurs for $k=3$, which we adopt as the operating point for DAFEX.}
}
  \label{fig:GAPANALYSIS}
\end{figure*}

\begin{figure*}[!t]
    \begin{center}
    \includegraphics[width=1\linewidth]{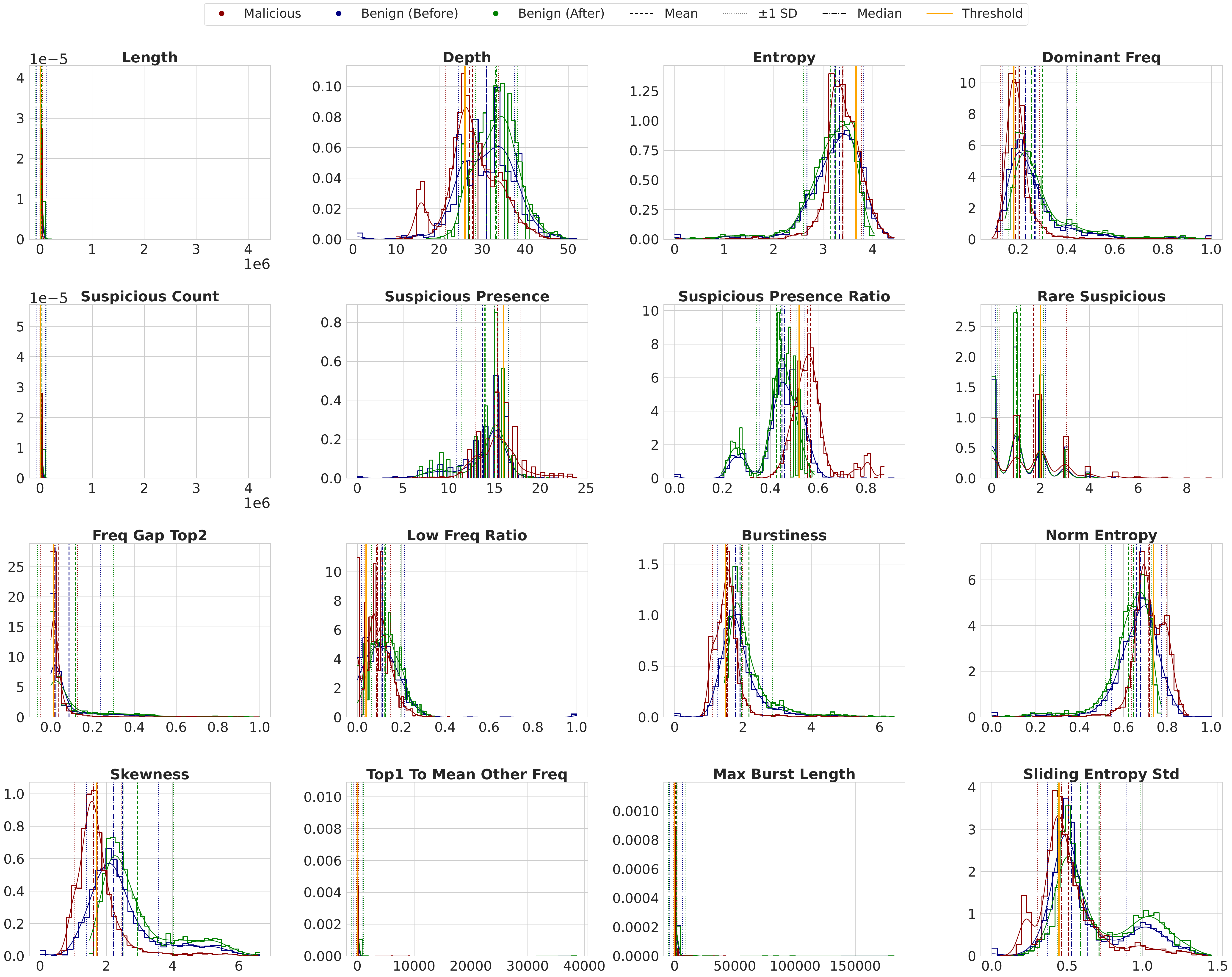}
    \caption{Feature distributions of benign and malicious system calls before and after filtering (P80, k=3). \textit{Distributions are shown for each engineered feature, with benign applications plotted both before (skyblue) and after filtering (navy), compared against malicious traces (red). The filtering procedure removes benign samples exhibiting malicious-like feature values, yielding a cleaner separation between classes. The entropy threshold (orange line) illustrates one example of the percentile-based cut-offs applied during sanitization.}}
    \label{fig:filtering_effect}
    \end{center}
\end{figure*}

\paragraph{Optimal configuration and interpretation}
\label{sec:5.10}
Our experiments identify $k=3$ at the 80th percentile(\(P_{80}\)) as the optimal configuration, providing the strongest balance between class separation and benign retention, with 79.95\% of malware correctly flagged (TPR), 27.1\% of benign traces removed (FPR), a discriminative gap of +52.8\%, and a ROC AUC of 0.818.
This setting effectively removes benign anomalies that overlap with malware in feature space while preserving representative benign diversity. Table \ref{tab:table3} further demonstrates that this strategy preserves benign diversity while effectively isolating behaviorally contaminated samples, resulting in improved discriminative performance. These result addresses \textbf{RQ3} by demonstrating that DAFEX improves class separability using a statistically grounded pruning mechanism while maintaining strong malware coverage. Figure~\ref{fig:GAPANALYSIS} plots the discriminative gap ($\Delta = \text{MR} - \text{BR}$) for each $k$ across percentile thresholds. Figure~\ref{fig:filtering_effect} illustrates the post-sanitization shift in feature distributions, confirming that clean benign samples now occupy low-risk regions across key descriptors such as entropy, burstiness, and suspicious ratios.
%@@@@@@@@@@@@@@@@@@@@@@@@@@@@@@@@@@@@@@@@@@@@@@
\begin{table*}
\centering
\caption{Threshold-based benign sanitization results for $k{=}3$ across varying percentiles ($P$). }
\label{tab:table3}
\resizebox{\textwidth}{!}{%
\begin{tabular}{cccccccccccccccccc}
\toprule
\textbf{Perc.} & \textbf{Benign} & \textbf{BR} & \textbf{BR (\%)} & \textbf{Kept} & \textbf{MR} & \textbf{MR (\%)} & \textbf{spr} & \textbf{skew} & \textbf{burst} & \textbf{sp} & \textbf{nent} & \textbf{df} & \textbf{depth} & \textbf{se\_std} & \textbf{rare} & \textbf{fg2} \\
\midrule
99 & 2473 & 21  & 0.85  & 2452 & 49   & 1.46  & 0.600 & 0.843 & 0.964 & 18 & 0.838 & 0.124 & 12 & 0.201 & 4 & 0.00034 \\
95 & 2473 & 120 & 4.85  & 2353 & 745  & 22.26 & 0.564 & 1.243 & 1.215 & 17 & 0.796 & 0.149 & 22 & 0.347 & 3 & 0.00305 \\
92 & 2473 & 207 & 8.37  & 2266 & 1143 & 34.15 & 0.552 & 1.368 & 1.291 & 16 & 0.780 & 0.157 & 23 & 0.377 & 3 & 0.00531 \\
90 & 2473 & 280 & 11.32 & 2193 & 1459 & 43.59 & 0.542 & 1.451 & 1.330 & 16 & 0.769 & 0.162 & 23.2 & 0.395 & 3 & 0.00641 \\
85 & 2473 & 482 & 19.49 & 1991 & 2248 & 67.16 & 0.536 & 1.586 & 1.416 & 16 & 0.752 & 0.172 & 25 & 0.423 & 2 & 0.00946 \\
\rowcolor{gray!15}
\textbf{80} & \textbf{2473} & \textbf{671} & \textbf{27.13} & \textbf{1802} & \textbf{2676} & \textbf{79.95} & \textbf{0.520} & \textbf{1.703} & \textbf{1.490} & \textbf{16} & \textbf{0.737} & \textbf{0.181} & \textbf{26} & \textbf{0.445} & \textbf{2} & \textbf{0.01201} \\
75 & 2473 & 928  & 37.53 & 1545 & 2939 & 87.81 & 0.516 & 1.797 & 1.550 & 15 & 0.726 & 0.190 & 26 & 0.460 & 2 & 0.01397 \\
70 & 2473 & 1132 & 45.77 & 1341 & 3074 & 91.84 & 0.500 & 1.891 & 1.598 & 15 & 0.715 & 0.197 & 28 & 0.474 & 2 & 0.01595 \\
65 & 2473 & 1425 & 57.62 & 1048 & 3218 & 96.15 & 0.485 & 1.983 & 1.648 & 15 & 0.705 & 0.205 & 29 & 0.488 & 1 & 0.01799 \\
60 & 2473 & 1582 & 63.97 & 891  & 3255 & 97.25 & 0.481 & 2.059 & 1.694 & 15 & 0.696 & 0.212 & 30 & 0.501 & 1 & 0.01999 \\
55 & 2473 & 1703 & 68.86 & 770  & 3283 & 98.09 & 0.469 & 2.138 & 1.743 & 15 & 0.686 & 0.221 & 30 & 0.514 & 1 & 0.02205 \\
50 & 2473 & 1845 & 74.61 & 628  & 3300 & 98.60 & 0.459 & 2.211 & 1.782 & 15 & 0.677 & 0.230 & 31 & 0.531 & 1 & 0.02436 \\
45 & 2473 & 2004 & 81.04 & 469  & 3313 & 98.98 & 0.455 & 2.298 & 1.826 & 14 & 0.665 & 0.239 & 32 & 0.547 & 1 & 0.02709 \\
40 & 2473 & 2070 & 83.70 & 403  & 3323 & 99.28 & 0.444 & 2.393 & 1.879 & 14 & 0.655 & 0.251 & 33 & 0.570 & 1 & 0.03061 \\
35 & 2473 & 2135 & 86.33 & 338  & 3329 & 99.46 & 0.438 & 2.500 & 1.940 & 14 & 0.642 & 0.264 & 34 & 0.609 & 1 & 0.03720 \\
30 & 2473 & 2197 & 88.84 & 276  & 3336 & 99.67 & 0.429 & 2.624 & 2.007 & 13 & 0.629 & 0.277 & 35 & 0.670 & 1 & 0.04941 \\
25 & 2473 & 2290 & 92.60 & 183  & 3342 & 99.85 & 0.417 & 2.795 & 2.087 & 13 & 0.614 & 0.292 & 35 & 0.790 & 0 & 0.07501 \\
20 & 2473 & 2342 & 94.70 & 131  & 3343 & 99.88 & 0.405 & 3.049 & 2.187 & 12 & 0.597 & 0.315 & 36 & 0.922 & 0 & 0.10683 \\
15 & 2473 & 2389 & 96.60 & 84   & 3346 & 99.97 & 0.381 & 3.497 & 2.349 & 11 & 0.579 & 0.353 & 37 & 0.999 & 0 & 0.17775 \\
10 & 2473 & 2454 & 99.23 & 19   & 3347 & 100.00 & 0.286 & 4.243 & 2.586 & 9  & 0.547 & 0.421 & 39 & 1.068 & 0 & 0.28746 \\
5  & 2473 & 2472 & 99.96 & 1    & 3347 & 100.00 & 0.255 & 4.996 & 3.124 & 8  & 0.492 & 0.534 & 41 & 1.154 & 0 & 0.41187 \\
\bottomrule
\end{tabular}
}
\end{table*}

%@@@@@@@@@@@@@@@@@@@@@@@@@@@
%@@@@@@@@@@@@@@
%@@@@@@@@@@@@@@@@@@@@@@@@@@@
%@@@@@@@@@@@@@@@@@@@@@@@@@@@@@@@@@@@@@@@@@@@@@@@@@@@@@@@@@@@@@@%@@@@@@@@@@@@@@@@@@@@@@@@@@@

\subsubsection{Comparative evaluation with statistical baselines}
We benchmark our direction-aware filtering against four common statistical sanitization methods. The evaluation focused on two critical metrics: the Benign Removal Rate (BR), which quantifies the proportion of benign samples removed, and the Malicious Flagging Rate (MR), which measures the proportion of malware samples exceeding the feature thresholds. These metrics provide insight into each method's ability to preserve clean, benign behavior while effectively isolating malicious patterns, especially valuable for pre-training data hygiene in deep learning-based malware detection systems.

\paragraph{Baselines evaluated:}
\begin{enumerate}
    \item \textbf{Z-score filtering:} Feature thresholds are computed under Gaussian distribution assumptions using the standard form $\mu \pm z\sigma$. The strictness of filtering is adjusted via the $z$ parameter, which controls the number of benign traces considered outliers.
    
    \item \textbf{Median Absolute Deviation (MAD):} A robust alternative to standard deviation that is less sensitive to outliers. Thresholds are derived using a multiplier, and both one-sided and two-sided variants are evaluated across a sweep of $k$ values.

    \item \textbf{Percentile filtering (Feature-wise):} A traditional baseline where thresholds are computed independently for each feature using a fixed quantile of the benign distribution. An application is flagged as suspicious if at least $k$ out of $n$ features exceed their respective thresholds. This approach lacks awareness of feature directionality and inter-feature consensus.

    \item \textbf{DAFEX:} Our improved method integrates directional thresholds derived from statistical deviations between benign and malicious distributions. For each feature, the threshold is set according to whether the malicious class skews high or low, and apps are flagged using a $k$-of-$n$ voting rule. 

    \item \textbf{Random filtering:} Acts as a control baseline, where an equivalent percentage of benign data is removed uniformly at random, without any statistical or behavioral basis.
\end{enumerate}

\paragraph{Results summary:}
Table~\ref{tab:z_score}, Table~\ref{tab:MEDIAN}, and Table~\ref{tab:percentile} present the comparative results across multiple values of $k$ ($1 \leq k \leq 10$). Our proposed direction-aware consensus method ($k=3$, $P_{80}$) consistently outperforms the alternatives by achieving high malicious coverage ($\approx 80\%$) while retaining over 70\% of the benign class. The discriminative gap (MR -- BR) reaches +52.8\%, indicating strong class separability.
In comparison:
\begin{itemize}
    \item \textbf{Z-score filtering}  achieves its best trade-off at $z=0.5$, $k=6$, with a TPR of 75.6\% and an FPR of 44.8\%. While the resulting F1 score is relatively high, the method’s reliance on Gaussian assumptions and its sensitivity to feature scaling reduce robustness across diverse behavioral patterns. Table~\ref{tab:z_score} displays the detailed performance metrics and the variation of detection accuracy across different $z$ thresholds.
    \item \textbf{MAD-based filtering} performs optimally in the mid-$k$ range ($k=2$–3), achieving F1 scores between 0.63 and 0.71. However, it becomes overly aggressive at lower $k$ values, removing up to 85\% of benign traces. This aggressive pruning undermines its utility in realistic deployment scenarios where preserving benign diversity is essential. Table~\ref{tab:MEDIAN} summarises the observed trade-offs and corresponding detection statistics across varying parameter settings.
    
    \item \textbf{Percentile filtering (feature-wise)}  uses fixed quantile thresholds per feature but lacks coordinated directionality or inter-feature consensus. This leads to volatile pruning behavior and unstable benign/malicious separability, especially in the absence of contextual alignment. Table~\ref{tab:percentile} provides a detailed breakdown of performance across percentile levels, revealing inconsistent trade-offs between true and false positive rates under different $k$ configurations.
      \item \textbf{Random filtering} serves as a control baseline, removing benign traces uniformly at random. As expected, it fails to achieve meaningful separation and establishes a lower bound for performance. Its inclusion highlights the necessity for statistically grounded sanitization approaches.
\end{itemize}
Table~\ref{tab:comparative} summarizes the comparative results and shows that filtering decisions grounded in both feature directionality and consensus (via our $k$-of-$n$ scheme) achieve a superior balance between precision and generalization. By eliminating only those benign traces that exhibit multi-dimensional behavioral anomalies aligned with malicious patterns, the direction-aware method ensures that retained benign samples are genuinely clean. This leads to more trustworthy models, particularly in adversarial environments.
%@@@@@@@@@@@@@@@@@@@@@@@@@@@@@@@@@@@@@@@@@@@@@@@@@@@@@@@@@@@@@@
\section{Discussion}
\label{sec:6}
%@@@@@@@@@@@@@@@@@@@@@@@@@@@
Recent advances in deep learning, particularly RNNs and Transformers, have shown strong performance on raw system call sequences for malware detection. However, their opacity remains a critical limitation in high-stakes, security-sensitive environments. These models operate as black boxes, making it difficult for analysts to validate decisions or understand model reasoning. This lack of transparency undermines forensic traceability, regulatory compliance, and operational trust elements essential for secure and auditable detection systems. To address these concerns, our work emphasizes interpretability through handcrafted statistical and structural descriptors. Each engineered feature, such as suspicious presence ratio, burstiness, normalized entropy, or skewness, captures a specific, intuitive behavioral trait within system call dynamics. These interpretable signals allow analysts to trace detection outcomes back to tangible patterns in execution behavior, enabling explainable, auditable insights. While this may trade off some representational capacity compared to neural embeddings, the resulting transparency is often preferable in mission-critical settings.

\subsection{\textit{Discriminative stability and utility of sanitization}}
The proposed percentile-based $k$-of-$n$ filtering framework further reinforces this interpretability by introducing a transparent and systematic sanitization step.  The filter operates by identifying and pruning benign labeled traces that exhibit behaviorally anomalous features aligned with malware patterns. Empirical results indicate that the configuration $k = 3$ and $P = 80$ achieves the best trade-off, flagging 79.95\% of malware while removing only 27.13\% of benign traces. This configuration further yields a maximal discriminative gap of +52.8\% and an ROC AUC of 0.818, demonstrating strong class separation and high detection reliability. A common concern is that data sanitization decreases the robustness of the classification model by reducing the amount of training data. In DAFEX, however, the reduction is not arbitrary: only benign traces whose behavioral signatures drift toward the malware distribution, such as high entropy, elevated suspicious-call ratios, and pronounced burstiness, are removed. These samples are statistically ambiguous and are often responsible for increased label noise and class overlap. By eliminating these borderline benign traces, DAFEX improves class separability, increases dataset purity, and reduces the risk of overfitting. In practice, the selected configuration preserves more than 72\% of benign data while substantially cleaning the decision boundary, thereby enhancing, rather than harming, the robustness and dependability of downstream models.

\subsection{\textit{False positives as dataset contamination}}
Our analysis also reframes many so-called false positives not as classifier errors, but as symptoms of dataset contamination. Benign-labeled traces with high entropy, burstiness, or suspicious system call ratios may reflect mislabeling, borderline grayware, or embedded third-party code with malicious behavior. By treating these as noisy, benign samples rather than outright misclassifications, our framework improves training data integrity. In deployment, such borderline cases can be flagged as \textit{suspicious} for analyst triage, supporting human-in-the-loop review and risk-aware decisions rather than full automation. This improves dependability by blending statistical filtering with operational oversight.
%%%%%%%%%%%%%%%%%%%%%%%%%%%%%%%%%%%%%%%
   % Required packages in preamble:
% \usepackage{graphicx}
% \usepackage{booktabs}
% \usepackage{colortbl} % <-- for row highlighting
\begin{table*}[ht]
\centering
\caption{
Comparative evaluation of benign pruning and malicious coverage for different Z-score thresholds ($z \in \{0.5, 1.0\}$) 
and feature-exceedance parameters ($k = 1 \ldots 10$).
}
\label{tab:z_score}
\resizebox{\textwidth}{!}{%
\begin{tabular}{ccccccccccccccccc}
\toprule
\textbf{$z$} &
\textbf{$k$} &
\textbf{BR} &
\textbf{BR (\%)} &
\textbf{Benign Kept} &
\textbf{MaR} &
\textbf{MR (\%)} &
\textbf{TP} &
\textbf{FP} &
\textbf{TN} &
\textbf{FN} &
\textbf{TPR} &
\textbf{FPR} &
\textbf{Accuracy} &
\textbf{Precision} &
\textbf{Recall} &
\textbf{F1} \\
\midrule
1   & 1  & 1890 & 76.43 & 583  & 3086 & 92.20 & 3086 & 1890 & 583  & 261  & 0.9220 & 0.7643 & 0.6304 & 0.6202 & 0.9220 & 0.7416 \\
1   & 2  & 1254 & 50.71 & 1219 & 2276 & 68.00 & 2276 & 1254 & 1219 & 1071 & 0.6800 & 0.5071 & 0.6005 & 0.6448 & 0.6800 & 0.6619 \\
1   & 3  & 810  & 32.75 & 1663 & 1583 & 47.30 & 1583 & 810  & 1663 & 1764 & 0.4730 & 0.3275 & 0.5577 & 0.6615 & 0.4730 & 0.5516 \\
0.5 & 4  & 1832 & 74.08 & 641  & 3186 & 95.19 & 3186 & 1832 & 641  & 161  & 0.9519 & 0.7408 & 0.6576 & 0.6349 & 0.9519 & 0.7617 \\
0.5 & 5  & 1507 & 60.94 & 966  & 2927 & 87.45 & 2927 & 1507 & 966  & 420  & 0.8745 & 0.6094 & 0.6689 & 0.6601 & 0.8745 & 0.7523 \\
\rowcolor{gray!15}
\textbf{0.5} & \textbf{6} & \textbf{1107} & \textbf{44.76} & \textbf{1366} & \textbf{2531} & \textbf{75.62} &
\textbf{2531} & \textbf{1107} & \textbf{1366} & \textbf{816} &
\textbf{0.7562} & \textbf{0.4476} & \textbf{0.6696} & \textbf{0.6957} & \textbf{0.7562} & \textbf{0.7247} \\
0.5 & 7  & 768  & 31.06 & 1705 & 1870 & 55.87 & 1870 & 768  & 1705 & 1477 & 0.5587 & 0.3106 & 0.6143 & 0.7089 & 0.5587 & 0.6249 \\
0.5 & 8  & 468  & 18.92 & 2005 & 1054 & 31.49 & 1054 & 468  & 2005 & 2293 & 0.3149 & 0.1892 & 0.5256 & 0.6925 & 0.3149 & 0.4329 \\
0.5 & 9  & 220  & 8.90  & 2253 & 363  & 10.85 & 363  & 220  & 2253 & 2984 & 0.1085 & 0.0890 & 0.4495 & 0.6226 & 0.1085 & 0.1847 \\
0.5 & 10 & 70   & 2.83  & 2403 & 44   & 1.31  & 44   & 70   & 2403 & 3303 & 0.0131 & 0.0283 & 0.4204 & 0.3860 & 0.0131 & 0.0254 \\
\bottomrule
\end{tabular}%
}
\end{table*}

   % Required packages in preamble:
% \usepackage{graphicx}
% \usepackage{booktabs}
% \usepackage{colortbl} % optional (for row highlighting)

\begin{table*}[ht]
\centering
\caption{
Structured evaluation of the Median-MAD (multiplier = 1.5) two-sided filtering method for $k=1\ldots10$.}
\label{tab:MEDIAN}
\resizebox{1.3\columnwidth}{!}{%
\begin{tabular}{ccccccccc}
\toprule
\textbf{$k$} &
\textbf{BR (\%)} &
\textbf{MR (\%)} &
\textbf{Accuracy} &
\textbf{Precision} &
\textbf{Recall} &
\textbf{F1} &
\textbf{TPR} &
\textbf{FPR} \\
\midrule
1  & 85.52 & 95.64 & 0.6115 & 0.6021 & 0.9564 & 0.7390 & 0.9564 & 0.8552 \\
\rowcolor{gray!15}
\textbf{2}  & \textbf{64.54} & \textbf{80.79} & \textbf{0.6153} & \textbf{0.6288} & \textbf{0.8079} & \textbf{0.7072} & \textbf{0.8079} & \textbf{0.6454} \\

3  & 50.14 & 63.07 & 0.5746 & 0.6300 & 0.6307 & 0.6303 & 0.6307 & 0.5014 \\
4  & 38.50 & 46.04 & 0.5261 & 0.6181 & 0.4604 & 0.5277 & 0.4604 & 0.3850 \\
5  & 28.67 & 33.37 & 0.4950 & 0.6117 & 0.3337 & 0.4319 & 0.3337 & 0.2867 \\
6  & 20.06 & 22.08 & 0.4667 & 0.5984 & 0.2208 & 0.3226 & 0.2208 & 0.2006 \\
7  & 13.75 & 14.88 & 0.4521 & 0.5943 & 0.1488 & 0.2380 & 0.1488 & 0.1375 \\
8  & 7.68  & 4.15  & 0.4162 & 0.4225 & 0.0415 & 0.0756 & 0.0415 & 0.0768 \\
9  & 2.55  & 0.69  & 0.4180 & 0.2674 & 0.0069 & 0.0134 & 0.0069 & 0.0255 \\
10 & 0.20  & 0.06  & 0.4244 & 0.2857 & 0.0006 & 0.0012 & 0.0006 & 0.0020 \\
\bottomrule
\end{tabular}%
}
\end{table*}

%%%%%%%%%%%%%%%%%%%%%%%%%%%%%%%%%%%%%%%%
\subsection{\textit{Deployment considerations: lightweight and robust}}
The DAFEX pipeline is designed for computational efficiency and operational feasibility. It employs only lightweight statistical computations and threshold-based logic, incurring minimal runtime and memory costs. This makes it ideal for integration in resource-constrained settings, such as mobile devices, embedded security agents, or IoT gateways. In addition to its efficiency, DAFEX improves dataset quality before model training, which helps reduce overfitting and enhances generalization across both classical and neural malware detectors. As a front-end sanitization layer, it strengthens malware detection pipelines at scale with negligible infrastructure demands, making it a practical component for real-world behavioral security systems.

\subsection{\textit{Synergy with deep learning pipelines}}
Our interpretable features are not meant to replace deep learning, but to complement it. They can serve as auxiliary signals in Transformer-based or hybrid models, guiding attention mechanisms toward behaviorally relevant regions of input. DAFEX can act as a pre-classification filter, removing clearly benign samples and allowing heavy models to focus on high-risk cases. Furthermore, its descriptors integrate well with explainability tools like SHAP or LIME, grounding explanations in well-defined behavioral attributes. This bridges the gap between statistical interpretability and model explainability.

\subsection{\textit{Limitations and future work}}
Despite strong empirical performance, several limitations remain. First, our evaluation focuses on Android system call data; extending the framework to Linux servers, cloud workloads, or embedded control systems would improve generalizability. Second, the current approach relies on static percentile thresholds. Future work could explore adaptive or online thresholding to handle evolving threats. Third, although Random Forests offer interpretability, future studies could investigate gradient-boosted ensembles or neural–symbolic hybrids to further improve expressiveness while preserving explainability. Fourth, feature selection currently uses Pearson correlation for redundancy pruning; richer dependency measures such as mutual information or distance correlation could better capture nonlinear relationships between descriptors. Finally, adversaries may adapt by mimicking benign profiles in the engineered feature space, underscoring the need for adversarially robust, attacker-aware sanitization mechanisms and periodic revalidation of thresholds.

Unlike label-error correction techniques, which attempt to relabel ambiguous samples based on classifier confidence, DAFEX does not assume that a downstream model can reliably identify mislabeled or grayware samples in early training stages. Instead, it adopts a model-independent, interpretable filtering strategy that removes behaviorally inconsistent benign traces \emph{before} classification training. This avoids cascading label errors, improves dataset integrity without making uncertain relabeling decisions, and provides transparent, threshold-based explanations for each filtering action, addressing auditability and trust concerns often raised against automated relabeling approaches. In this sense, DAFEX complements, rather than replaces, model-based label-correction methods by serving as a reliable, statistically grounded preprocessing layer.
% \usepackage{graphicx}
% \usepackage{booktabs}
% \usepackage{colortbl} % optional, if you wish to highlight the optimal row

\begin{table*}[ht]
\centering

\caption{
Percentile-based threshold sweep results at $k=1$. 
The analysis reveals the trade-off between benign removal rate (BR) and malicious flagging rate (MR) across varying percentile thresholds. The maximum performance gap of \textbf{37.43\%} occurs at the \textbf{92nd percentile}, 
where \textbf{38.13\%} of benign applications are removed while \textbf{75.56\%} of malicious applications are correctly flagged.
}

\label{tab:percentile}
\resizebox{\textwidth}{!}{%
\begin{tabular}{ccccccccccccccccc}
\toprule
\textbf{Pct} &
\textbf{Benign Total} &
\textbf{BR} &
\textbf{BR (\%)} &
\textbf{B. Kept} &
\textbf{MR} &
\textbf{MR (\%)} &
\textbf{SP Ratio} &
\textbf{Skew} &
\textbf{Burst} &
\textbf{SP Thr} &
\textbf{Norm Ent} &
\textbf{Dom Freq} &
\textbf{Depth} &
\textbf{SE Std} &
\textbf{Rare Susp} &
\textbf{Top2 Gap} \\
\midrule
99 & 2473 & 143  & 5.78   & 2330 & 905  & 27.04  & 0.6000 & 5.7805 & 4.6801 & 18 & 0.8384 & 0.8770 & 45.0 & 1.3036 & 4 & 0.7872 \\
95 & 2473 & 598  & 24.18  & 1875 & 1995 & 59.61  & 0.5636 & 4.9959 & 3.1237 & 17 & 0.7961 & 0.5344 & 41.0 & 1.1537 & 3 & 0.4119 \\
\rowcolor{gray!15}
\textbf{92} & \textbf{2473} & \textbf{943} & \textbf{38.13} & \textbf{1530} & \textbf{2529} & \textbf{75.56} & 
\textbf{0.5517} & \textbf{4.5194} & \textbf{2.7625} & \textbf{16} & \textbf{0.7802} & \textbf{0.4492} & \textbf{39.0} & \textbf{1.0989} & \textbf{3} & \textbf{0.3282} \\
90 & 2473 & 1087 & 43.95  & 1386 & 2675 & 79.92  & 0.5417 & 4.2425 & 2.5862 & 16 & 0.7693 & 0.4205 & 39.0 & 1.0681 & 3 & 0.2875 \\
85 & 2473 & 1567 & 63.36  & 906  & 2895 & 86.50  & 0.5357 & 3.4973 & 2.3495 & 16 & 0.7518 & 0.3526 & 37.0 & 0.9987 & 2 & 0.1778 \\
80 & 2473 & 1824 & 73.76  & 649  & 3091 & 92.35  & 0.5200 & 3.0490 & 2.1867 & 16 & 0.7372 & 0.3153 & 36.0 & 0.9225 & 2 & 0.1068 \\
75 & 2473 & 2132 & 86.21  & 341  & 3273 & 97.79  & 0.5161 & 2.7955 & 2.0869 & 15 & 0.7255 & 0.2915 & 35.0 & 0.7898 & 2 & 0.0750 \\
70 & 2473 & 2232 & 90.25  & 241  & 3287 & 98.21  & 0.5000 & 2.6236 & 2.0067 & 15 & 0.7153 & 0.2767 & 35.0 & 0.6698 & 2 & 0.0494 \\
65 & 2473 & 2388 & 96.56  & 85   & 3330 & 99.49  & 0.4848 & 2.4997 & 1.9402 & 15 & 0.7048 & 0.2638 & 34.0 & 0.6087 & 1 & 0.0372 \\
60 & 2473 & 2426 & 98.10  & 47   & 3343 & 99.88  & 0.4815 & 2.3925 & 1.8788 & 15 & 0.6955 & 0.2508 & 33.0 & 0.5698 & 1 & 0.0306 \\
55 & 2473 & 2456 & 99.31  & 17   & 3346 & 99.97  & 0.4688 & 2.2984 & 1.8261 & 15 & 0.6861 & 0.2395 & 32.0 & 0.5467 & 1 & 0.0271 \\
50 & 2473 & 2471 & 99.92  & 2    & 3347 & 100.00 & 0.4595 & 2.2107 & 1.7823 & 15 & 0.6766 & 0.2301 & 31.0 & 0.5306 & 1 & 0.0244 \\
45 & 2473 & 2473 & 100.00 & 0    & 3347 & 100.00 & 0.4545 & 2.1381 & 1.7425 & 14 & 0.6651 & 0.2209 & 30.0 & 0.5143 & 1 & 0.0220 \\
40 & 2473 & 2473 & 100.00 & 0    & 3347 & 100.00 & 0.4444 & 2.0589 & 1.6936 & 14 & 0.6552 & 0.2125 & 30.0 & 0.5008 & 1 & 0.0200 \\
35 & 2473 & 2473 & 100.00 & 0    & 3347 & 100.00 & 0.4375 & 1.9831 & 1.6482 & 14 & 0.6424 & 0.2051 & 29.0 & 0.4879 & 1 & 0.0180 \\
30 & 2473 & 2473 & 100.00 & 0    & 3347 & 100.00 & 0.4286 & 1.8915 & 1.5976 & 13 & 0.6290 & 0.1969 & 28.0 & 0.4741 & 1 & 0.0160 \\
25 & 2473 & 2473 & 100.00 & 0    & 3347 & 100.00 & 0.4167 & 1.7975 & 1.5501 & 13 & 0.6137 & 0.1900 & 26.0 & 0.4598 & 0 & 0.0140 \\
20 & 2473 & 2473 & 100.00 & 0    & 3347 & 100.00 & 0.4054 & 1.7027 & 1.4897 & 12 & 0.5971 & 0.1811 & 26.0 & 0.4447 & 0 & 0.0120 \\
15 & 2473 & 2473 & 100.00 & 0    & 3347 & 100.00 & 0.3810 & 1.5864 & 1.4156 & 11 & 0.5788 & 0.1719 & 25.0 & 0.4231 & 0 & 0.0095 \\
10 & 2473 & 2473 & 100.00 & 0    & 3347 & 100.00 & 0.2863 & 1.4506 & 1.3305 & 9  & 0.5475 & 0.1623 & 23.2 & 0.3954 & 0 & 0.0064 \\
5  & 2473 & 2473 & 100.00 & 0    & 3347 & 100.00 & 0.2553 & 1.2428 & 1.2147 & 8  & 0.4918 & 0.1493 & 22.0 & 0.3474 & 0 & 0.0031 \\
\bottomrule
\end{tabular}%
}
\end{table*}

% \usepackage{graphicx}
\begin{table*}

\caption{Comparative Evaluation of Statistical Sanitization Methods.}
\label{tab:comparative}
\resizebox{1.4\columnwidth}{!}{%

\begin{tabular}{lllllllll}
\toprule
\textbf{Method} &
  \textbf{BR (\%)} &
  \textbf{MR (\%)} &
  \textbf{Acc.} &
  \textbf{Prec.} &
  \textbf{Rec.} &
  \textbf{F1} &
  \textbf{TPR} &
  \textbf{FPR} 
  \\
\midrule
Z-Score ($z=0.5$, $k=6$)      & 44.76 & 75.62 & 0.66 & 0.69 & 0.75 & 0.72 & 0.75 & 0.44 \\
Percentile ($P_{92}$) ($k=1$) & 38.13 & 75.59 & 0.69 & 0.86 & 0.72 & 0.75 & 0.72 & 0.38 \\
Median $\pm$ MAD ($k=2$)      & 64.54 & 80.79 & 0.61 & 0.62 & 0.80 & 0.70 & 0.80 & 0.64 \\

Random (20\%)                 & 20.02 & 0.00  & 0.42 & 0.00 & 0.00 & 0.00 & 0.00 & 0.00 \\
\textbf{\begin{tabular}[c]{@{}l@{}}Our Method -\\ ($P_{80}$) ($k=3$)\end{tabular}} &
  \textbf{27.13} &
  \textbf{79.95} &
  \textbf{0.77} &
  \textbf{0.80} &
  \textbf{0.80} &
  \textbf{0.80} &
  \textbf{0.80} &
  \textbf{0.27}
  \\
\bottomrule
\end{tabular}%
}

\end{table*}

%%%%%%%%%%%%%%%%%%%%%%%%%%%%%%%%%
\subsection{\textit{Dependability, assurance, and security impact}}
DAFEX strengthens the dependability of malware detection pipelines by combining statistical rigor, transparent logic, and reproducible sanitization. It eliminates noisy benign samples via interpretable features and direction-aware thresholds, thereby reducing uncertainty, improving dataset integrity, and enabling audit-ready pipelines. Unlike post-hoc explainability methods, DAFEX builds interpretability into the design itself. This hybrid approach addresses an underexplored space between opaque deep learning and interpretable security analytics. It aligns with emerging priorities that emphasize lightweight, trustworthy, and operationally robust defenses. Future work will explore attacker simulation, adaptive thresholds, and human-in-the-loop triage to further advance security assurance in dynamic, adversarial environments.

%@@@@@@@@@@@@@@@@@@@@@@@@@@@@@@@@@@@@@@@@@@@@@@@@@@@@@@@@@@@@@@@@@@@@@@@@@@@@@@@@@@@@Conclusion@@@@@@@@@@@@@@@@@@@@@@@@@@@@@@@@@@@@@@@@@@@@@@@@@@@@@@@@@@@@@@@@@@@@@@@@@@@@@@@@@@@@@@@@
\section{Conclusion}
\label{sec:7}
This work introduced \textbf{DAFEX (Direction-Aware Feature EXceedance)}, an interpretable and computationally lightweight framework for enhancing Android malware detection through statistically grounded modeling of system call behavior. Unlike opaque neural models, DAFEX employs a suite of handcrafted descriptors, capturing entropy, burstiness, skewness, and suspicious presence ratios, to produce transparent, quantifiable indicators of malicious activity. These interpretable features enable analysts to trace detections back to observable behaviors, reinforcing forensic traceability and operational trust. To address label noise and improve data quality, we proposed a percentile-based $k$-of-$n$ consensus sanitization strategy. By filtering benign-labeled traces that mimic malware-like behavior, DAFEX enhances dataset integrity and improves downstream classifier performance. Empirical evaluation showed that the configuration $k=3$, $P=80$ yields a discriminative gap of +52.8\% while preserving over more than 72\% of benign samples, achieving a robust AUC of 0.818. This simple yet effective method improves class separability and reduces the risk of overfitting in real-world datasets. Beyond its standalone utility, DAFEX supports modular integration into modern malware detection pipelines. The interpretable descriptors can guide attention mechanisms, act as early-exit filters, or serve as auxiliary features in deep learning models. Due to its low computational overhead, the framework is suitable for deployment in resource-constrained environments, including mobile and IoT devices. Our findings demonstrate that interpretable statistical descriptors, when combined with principled dataset sanitization, offer a viable and transparent alternative to black-box detection systems. By improving dataset quality, reducing behavioral ambiguity, and providing human-readable insights, DAFEX contributes to the design of more explainable, dependable, and deployable malware detection frameworks. Future work will extend DAFEX to broader operating environments, including Linux servers and heterogeneous IoT platforms, where behavioral simulation is key to anomaly detection. We also plan to investigate adaptive thresholding strategies to improve resilience against adversarial drift. Integration with post-hoc explainability methods such as SHAP or LIME and hybrid approaches combining DAFEX with lightweight learning models will further enhance both robustness and interpretability in dynamic, real-world threat landscapes.
%==========================================================
% AUTHOR CONTRIBUTIONS AND DECLARATIONS
%==========================================================

\section*{CRediT authorship contribution statement}

\textbf{Faseela M H:} Writing -- original draft, Visualization, Validation, Software, Methodology, Investigation, Formal analysis, Conceptualization; \textbf{Manjith B C:} Writing -- review \& editing, Validation, Supervision, Project administration, Funding acquisition.

\section*{Data availability}

The study uses a publicly available Android system call dataset; repository details and access links are cited within the manuscript. Derived feature matrices and analysis scripts are available from the corresponding author on reasonable request.

\section*{Declaration of generative AI and AI-assisted
technologies in the writing process}

During the preparation of this work, the authors used generative AI assistant in order to improve readability and grammar, and to help format front-matter sections according to the journal's Guide for Authors. After using this tool, the authors reviewed and edited the content as needed and take full responsibility for the content of the publication.

\section*{Declaration of competing interest}

The authors declare the following financial interests/personal relationships which may be considered as potential competing interests: Manjith B C reports that financial support was provided by the Cybersecurity Technology Innovation Hub (C3iHub) at the Indian Institute of Technology Kanpur under the National Mission on Interdisciplinary Cyber-Physical Systems (NM-ICPS), funded by the Department of Science and Technology (DST), Government of India. The authors declare that they have no known competing financial interests or personal relationships that could have appeared to influence the work reported in this paper.

%==========================================================
% APPENDIX A
%==========================================================

\appendix

\section{Threshold sweep summaries}
\label{app:threshold_sweep}

Table 1 -- Table 10 report the complete sweep of
percentile-based thresholds for $k=1$ through $k=10$.
The main paper highlights the optimal configuration
($k=3$, $P_{80}$), while the full sweep is shown here
for reproducibility.
%@@@@@@@@@@@@@@@@@@@@@@@@@@@@@@@@@@@
%@@@@@@@@@@@@@@@@@@@@@@@@@@@@@@@@@@@@@@
\begin{table*}[htbp]
\centering
\label{tab:2}
\begin{subtable}{\linewidth}
  \centering
  \resizebox{0.95\linewidth}{!}{% Please add the following required packages to your document preamble:

\begin{tabular}{ccccccccccccccccc}
\hline
\textbf{Perc.} &
  \textbf{Benign} &
  \textbf{Removed} &
  \textbf{BR (\%)} &
  \textbf{Kept} &
  \textbf{Mal. Flagged} &
  \textbf{MR (\%)} &
  \textbf{spr} &
  \textbf{skew} &
  \textbf{burst} &
  \textbf{sp} &
  \textbf{nent} &
  \textbf{df} &
  \textbf{depth} &
  \textbf{se\_std} &
  \textbf{rare} &
  \textbf{fg2} \\ \hline
99 & 2473 & 116  & 4.69   & 2357 & 951  & 28.41  & 0.600 & 0.843 & 0.964 & 18 & 0.838 & 0.124 & 12 & 0.201 & 4 & 0.00034 \\
95 & 2473 & 631  & 25.52  & 1842 & 2293 & 68.51  & 0.564 & 1.243 & 1.215 & 17 & 0.796 & 0.149 & 22 & 0.347 & 3 & 0.00305 \\
92 & 2473 & 966  & 39.06  & 1507 & 2855 & 85.30  & 0.552 & 1.368 & 1.291 & 16 & 0.780 & 0.157 & 23 & 0.377 & 3 & 0.00531 \\
\textbf{90} &
  \textbf{2473} &
  \textbf{1082} &
  \textbf{43.75} &
  \textbf{1391} &
  \textbf{3011} &
  \textbf{89.96} &
  \textbf{0.542} &
  \textbf{1.451} &
  \textbf{1.330} &
  \textbf{16} &
  \textbf{0.769} &
  \textbf{0.162} &
  \textbf{23.2} &
  \textbf{0.395} &
  \textbf{3} &
  \textbf{0.00641} \\
85 & 2473 & 1459 & 59.00  & 1014 & 3176 & 94.89  & 0.536 & 1.586 & 1.416 & 16 & 0.752 & 0.172 & 25 & 0.423 & 2 & 0.00946 \\
80 & 2473 & 1678 & 67.85  & 795  & 3267 & 97.61  & 0.520 & 1.703 & 1.490 & 16 & 0.737 & 0.181 & 26 & 0.445 & 2 & 0.01201 \\
75 & 2473 & 1976 & 79.90  & 497  & 3330 & 99.49  & 0.516 & 1.797 & 1.550 & 15 & 0.726 & 0.190 & 26 & 0.460 & 2 & 0.01397 \\
70 & 2473 & 2090 & 84.51  & 383  & 3339 & 99.76  & 0.500 & 1.891 & 1.598 & 15 & 0.715 & 0.197 & 28 & 0.474 & 2 & 0.01595 \\
65 & 2473 & 2241 & 90.62  & 232  & 3346 & 99.97  & 0.485 & 1.983 & 1.648 & 15 & 0.705 & 0.205 & 29 & 0.488 & 1 & 0.01799 \\
60 & 2473 & 2294 & 92.76  & 179  & 3347 & 100.00 & 0.481 & 2.059 & 1.694 & 15 & 0.696 & 0.212 & 30 & 0.501 & 1 & 0.01999 \\
55 & 2473 & 2325 & 94.02  & 148  & 3347 & 100.00 & 0.469 & 2.138 & 1.743 & 15 & 0.686 & 0.221 & 30 & 0.514 & 1 & 0.02205 \\
50 & 2473 & 2355 & 95.23  & 118  & 3347 & 100.00 & 0.459 & 2.211 & 1.782 & 15 & 0.677 & 0.230 & 31 & 0.531 & 1 & 0.02436 \\
45 & 2473 & 2397 & 96.93  & 76   & 3347 & 100.00 & 0.455 & 2.298 & 1.826 & 14 & 0.665 & 0.239 & 32 & 0.547 & 1 & 0.02709 \\
40 & 2473 & 2412 & 97.53  & 61   & 3347 & 100.00 & 0.444 & 2.393 & 1.879 & 14 & 0.655 & 0.251 & 33 & 0.570 & 1 & 0.03061 \\
35 & 2473 & 2426 & 98.10  & 47   & 3347 & 100.00 & 0.438 & 2.500 & 1.940 & 14 & 0.642 & 0.264 & 34 & 0.609 & 1 & 0.03720 \\
30 & 2473 & 2434 & 98.42  & 39   & 3347 & 100.00 & 0.429 & 2.624 & 2.007 & 13 & 0.629 & 0.277 & 35 & 0.670 & 1 & 0.04941 \\
25 & 2473 & 2467 & 99.76  & 6    & 3347 & 100.00 & 0.417 & 2.795 & 2.087 & 13 & 0.614 & 0.292 & 35 & 0.790 & 0 & 0.07501 \\
20 & 2473 & 2469 & 99.84  & 4    & 3347 & 100.00 & 0.405 & 3.049 & 2.187 & 12 & 0.597 & 0.315 & 36 & 0.922 & 0 & 0.10683 \\
15 & 2473 & 2471 & 99.92  & 2    & 3347 & 100.00 & 0.381 & 3.497 & 2.349 & 11 & 0.579 & 0.353 & 37 & 0.999 & 0 & 0.17775 \\
10 & 2473 & 2473 & 100.00 & 0    & 3347 & 100.00 & 0.286 & 4.243 & 2.586 & 9  & 0.547 & 0.421 & 39 & 1.068 & 0 & 0.28746 \\
5  & 2473 & 2473 & 100.00 & 0    & 3347 & 100.00 & 0.255 & 4.996 & 3.124 & 8  & 0.492 & 0.534 & 41 & 1.154 & 0 & 0.41187 \\ \hline
\end{tabular}%
}
  \caption{Threshold sweeping results for $k=1$. Bolded row at $P=90$ highlights the best trade-off between benign pruning and malicious coverage, with the highest discrimination gap $\Delta = \text{MR} - \text{BR} = \mathbf{46.2\%}$.}
\end{subtable}

\begin{subtable}{\linewidth}
  \centering
  \resizebox{\linewidth}{!}{
\begin{tabular}{cccccccccccccccccc}
\toprule
\textbf{Perc.} & \textbf{Benign} & \textbf{Removed} & \textbf{BR (\%)} & \textbf{Kept} & \textbf{Mal. Flagged} & \textbf{MR (\%)} & \textbf{spr} & \textbf{skew} & \textbf{burst} & \textbf{sp} & \textbf{nent} & \textbf{df} & \textbf{depth} & \textbf{se\_std} & \textbf{rare} & \textbf{fg2} \\
\midrule
99 & 2473 & 34  & 1.37  & 2439 & 265  & 7.92  & 0.600 & 0.843 & 0.964 & 18 & 0.838 & 0.124 & 12 & 0.201 & 4 & 0.00034 \\
95 & 2473 & 217 & 8.77  & 2256 & 1242 & 37.11 & 0.564 & 1.243 & 1.215 & 17 & 0.796 & 0.149 & 22 & 0.347 & 3 & 0.00305 \\
92 & 2473 & 373 & 15.08 & 2100 & 1886 & 56.35 & 0.552 & 1.368 & 1.291 & 16 & 0.780 & 0.157 & 23 & 0.377 & 3 & 0.00531 \\
90 & 2473 & 509 & 20.58 & 1964 & 2216 & 66.21 & 0.542 & 1.451 & 1.330 & 16 & 0.769 & 0.162 & 23.2 & 0.395 & 3 & 0.00641 \\
\textbf{85} & \textbf{2473} & \textbf{805} & \textbf{32.55} & \textbf{1668} & \textbf{2809} & \textbf{83.93} & \textbf{0.536} & \textbf{1.586} & \textbf{1.416} & \textbf{16} & \textbf{0.752} & \textbf{0.172} & \textbf{25} & \textbf{0.423} & \textbf{2} & \textbf{0.00946} \\
80 & 2473 & 1045 & 42.26 & 1428 & 3034 & 90.65 & 0.520 & 1.703 & 1.490 & 16 & 0.737 & 0.181 & 26 & 0.445 & 2 & 0.01201 \\
75 & 2473 & 1362 & 55.07 & 1111 & 3188 & 95.25 & 0.516 & 1.797 & 1.550 & 15 & 0.726 & 0.190 & 26 & 0.460 & 2 & 0.01397 \\
70 & 2473 & 1575 & 63.69 & 898  & 3245 & 96.95 & 0.500 & 1.891 & 1.598 & 15 & 0.715 & 0.197 & 28 & 0.474 & 2 & 0.01595 \\
65 & 2473 & 1863 & 75.33 & 610  & 3306 & 98.78 & 0.485 & 1.983 & 1.648 & 15 & 0.705 & 0.205 & 29 & 0.488 & 1 & 0.01799 \\
60 & 2473 & 1985 & 80.27 & 488  & 3324 & 99.31 & 0.481 & 2.059 & 1.694 & 15 & 0.696 & 0.212 & 30 & 0.501 & 1 & 0.01999 \\
55 & 2473 & 2061 & 83.34 & 412  & 3329 & 99.46 & 0.469 & 2.138 & 1.743 & 15 & 0.686 & 0.221 & 30 & 0.514 & 1 & 0.02205 \\
50 & 2473 & 2141 & 86.58 & 332  & 3331 & 99.52 & 0.459 & 2.211 & 1.782 & 15 & 0.677 & 0.230 & 31 & 0.531 & 1 & 0.02436 \\
45 & 2473 & 2248 & 90.90 & 225  & 3337 & 99.70 & 0.455 & 2.298 & 1.826 & 14 & 0.665 & 0.239 & 32 & 0.547 & 1 & 0.02709 \\
40 & 2473 & 2280 & 92.20 & 193  & 3339 & 99.76 & 0.444 & 2.393 & 1.879 & 14 & 0.655 & 0.251 & 33 & 0.570 & 1 & 0.03061 \\
35 & 2473 & 2313 & 93.53 & 160  & 3344 & 99.91 & 0.438 & 2.500 & 1.940 & 14 & 0.642 & 0.264 & 34 & 0.609 & 1 & 0.03720 \\
30 & 2473 & 2340 & 94.62 & 133  & 3346 & 99.97 & 0.429 & 2.624 & 2.007 & 13 & 0.629 & 0.277 & 35 & 0.670 & 1 & 0.04941 \\
25 & 2473 & 2402 & 97.13 & 71   & 3347 & 100.00 & 0.417 & 2.795 & 2.087 & 13 & 0.614 & 0.292 & 35 & 0.790 & 0 & 0.07501 \\
20 & 2473 & 2439 & 98.63 & 34   & 3347 & 100.00 & 0.405 & 3.049 & 2.187 & 12 & 0.597 & 0.315 & 36 & 0.922 & 0 & 0.10683 \\
15 & 2473 & 2463 & 99.60 & 10   & 3347 & 100.00 & 0.381 & 3.497 & 2.349 & 11 & 0.579 & 0.353 & 37 & 0.999 & 0 & 0.17775 \\
10 & 2473 & 2472 & 99.96 & 1    & 3347 & 100.00 & 0.286 & 4.243 & 2.586 & 9  & 0.547 & 0.421 & 39 & 1.068 & 0 & 0.28746 \\
5  & 2473 & 2472 & 99.96 & 1    & 3347 & 100.00 & 0.255 & 4.996 & 3.124 & 8  & 0.492 & 0.534 & 41 & 1.154 & 0 & 0.41187 \\
\bottomrule
\end{tabular}

}
  \caption{Threshold sweeping results for $k=2$. Bolded row at $P=85$ highlights the best trade-off between benign pruning and malicious coverage, with the highest discrimination gap $\Delta = \text{MR} - \text{BR} = \mathbf{51.4\%}$.}
\end{subtable}

\begin{subtable}{\linewidth}
  \centering
  \resizebox{\linewidth}{!}{
\begin{tabular}{cccccccccccccccccc}
\toprule
\textbf{Perc.} & \textbf{Benign} & \textbf{Removed} & \textbf{BR (\%)} & \textbf{Kept} & \textbf{Mal. Flagged} & \textbf{MR (\%)} & \textbf{spr} & \textbf{skew} & \textbf{burst} & \textbf{sp} & \textbf{nent} & \textbf{df} & \textbf{depth} & \textbf{se\_std} & \textbf{rare} & \textbf{fg2} \\
\midrule
99 & 2473 & 17 & 0.69 & 2456 & 9 & 0.27 & 0.600 & 0.843 & 0.964 & 18 & 0.838 & 0.124 & 12 & 0.201 & 4 & 0.00034 \\
95 & 2473 & 74 & 2.99 & 2399 & 471 & 14.07 & 0.564 & 1.243 & 1.215 & 17 & 0.796 & 0.149 & 22 & 0.347 & 3 & 0.00305 \\
92 & 2473 & 134 & 5.42 & 2339 & 728 & 21.75 & 0.552 & 1.368 & 1.291 & 16 & 0.780 & 0.157 & 23 & 0.377 & 3 & 0.00531 \\
90 & 2473 & 183 & 7.40 & 2290 & 920 & 27.49 & 0.542 & 1.451 & 1.330 & 16 & 0.769 & 0.162 & 23.2 & 0.395 & 3 & 0.00641 \\
85 & 2473 & 319 & 12.90 & 2154 & 1570 & 46.91 & 0.536 & 1.586 & 1.416 & 16 & 0.752 & 0.172 & 25 & 0.423 & 2 & 0.00946 \\
80 & 2473 & 457 & 18.48 & 2016 & 2111 & 63.07 & 0.520 & 1.703 & 1.490 & 16 & 0.737 & 0.181 & 26 & 0.445 & 2 & 0.01201 \\
\textbf{75} & \textbf{2473} & \textbf{628} & \textbf{25.39} & \textbf{1845} & \textbf{2540} & \textbf{75.89} & \textbf{0.516} & \textbf{1.797} & \textbf{1.550} & \textbf{15} & \textbf{0.726} & \textbf{0.190} & \textbf{26} & \textbf{0.460} & \textbf{2} & \textbf{0.01397} \\
70 & 2473 & 828 & 33.48 & 1645 & 2784 & 83.18 & 0.500 & 1.891 & 1.598 & 15 & 0.715 & 0.197 & 28 & 0.474 & 2 & 0.01595 \\
65 & 2473 & 1066 & 43.11 & 1407 & 3018 & 90.17 & 0.485 & 1.983 & 1.648 & 15 & 0.705 & 0.205 & 29 & 0.488 & 1 & 0.01799 \\
60 & 2473 & 1264 & 51.11 & 1209 & 3103 & 92.71 & 0.481 & 2.059 & 1.694 & 15 & 0.696 & 0.212 & 30 & 0.501 & 1 & 0.01999 \\
55 & 2473 & 1398 & 56.53 & 1075 & 3154 & 94.23 & 0.469 & 2.138 & 1.743 & 15 & 0.686 & 0.221 & 30 & 0.514 & 1 & 0.02205 \\
50 & 2473 & 1566 & 63.32 & 907 & 3194 & 95.43 & 0.459 & 2.211 & 1.782 & 15 & 0.677 & 0.230 & 31 & 0.531 & 1 & 0.02436 \\
45 & 2473 & 1776 & 71.82 & 697 & 3229 & 96.47 & 0.455 & 2.298 & 1.826 & 14 & 0.665 & 0.239 & 32 & 0.547 & 1 & 0.02709 \\
40 & 2473 & 1873 & 75.74 & 600 & 3249 & 97.07 & 0.444 & 2.393 & 1.879 & 14 & 0.655 & 0.251 & 33 & 0.570 & 1 & 0.03061 \\
35 & 2473 & 1989 & 80.43 & 484 & 3277 & 97.91 & 0.438 & 2.500 & 1.940 & 14 & 0.642 & 0.264 & 34 & 0.609 & 1 & 0.03720 \\
30 & 2473 & 2068 & 83.62 & 405 & 3293 & 98.39 & 0.429 & 2.624 & 2.007 & 13 & 0.629 & 0.277 & 35 & 0.670 & 1 & 0.04941 \\
25 & 2473 & 2168 & 87.67 & 305 & 3311 & 98.92 & 0.417 & 2.795 & 2.087 & 13 & 0.614 & 0.292 & 35 & 0.790 & 0 & 0.07501 \\
20 & 2473 & 2220 & 89.77 & 253 & 3319 & 99.16 & 0.405 & 3.049 & 2.187 & 12 & 0.597 & 0.315 & 36 & 0.922 & 0 & 0.10683 \\
15 & 2473 & 2276 & 92.03 & 197 & 3330 & 99.49 & 0.381 & 3.497 & 2.349 & 11 & 0.579 & 0.353 & 37 & 0.999 & 0 & 0.17775 \\
10 & 2473 & 2390 & 96.64 & 83 & 3342 & 99.85 & 0.286 & 4.243 & 2.586 & 9 & 0.547 & 0.421 & 39 & 1.068 & 0 & 0.28746 \\
5  & 2473 & 2454 & 99.23 & 19 & 3346 & 99.97 & 0.255 & 4.996 & 3.124 & 8 & 0.492 & 0.534 & 41 & 1.154 & 0 & 0.41187 \\
\bottomrule
\end{tabular}

}
  \caption{Threshold sweeping results for $k=4$. Bolded row at $P=75$ highlights the best trade-off between benign pruning and malicious coverage, with the highest discrimination gap $\Delta = \text{MR} - \text{BR} = \mathbf{50.5\%}$.}
\end{subtable}

\end{table*}

%@@@@@@@@@@@@@@@@@@@@@@@@@@@@@@@@@@@

%@@@@@@@@@@@@@@@@@@@@@@@@@@@@@@@@@@@@@@
\begin{table*}[!htbp]
\centering

\begin{subtable}{\linewidth}
  \centering
  \resizebox{\linewidth}{!}{
\begin{tabular}{cccccccccccccccccc}
\toprule
\textbf{Perc.} & \textbf{Benign} & \textbf{Removed} & \textbf{BR (\%)} & \textbf{Kept} & \textbf{Mal. Flagged} & \textbf{MR (\%)} & \textbf{spr} & \textbf{skew} & \textbf{burst} & \textbf{sp} & \textbf{nent} & \textbf{df} & \textbf{depth} & \textbf{se\_std} & \textbf{rare} & \textbf{fg2} \\
\midrule
99 & 2473 & 15   & 0.61  & 2458 & 3    & 0.09  & 0.60 & 0.84 & 0.96 & 18 & 0.84 & 0.12 & 12 & 0.20 & 4 & 0.00034 \\
95 & 2473 & 31   & 1.25  & 2442 & 360  & 10.76 & 0.56 & 1.24 & 1.21 & 17 & 0.80 & 0.15 & 22 & 0.35 & 3 & 0.00305 \\
92 & 2473 & 59   & 2.39  & 2414 & 496  & 14.82 & 0.55 & 1.37 & 1.29 & 16 & 0.78 & 0.16 & 23 & 0.38 & 3 & 0.00531 \\
90 & 2473 & 82   & 3.32  & 2391 & 630  & 18.82 & 0.54 & 1.45 & 1.33 & 16 & 0.77 & 0.16 & 23.2 & 0.40 & 3 & 0.00641 \\
85 & 2473 & 170  & 6.87  & 2303 & 1036 & 30.95 & 0.54 & 1.59 & 1.42 & 16 & 0.75 & 0.17 & 25 & 0.42 & 2 & 0.00946 \\
80 & 2473 & 285  & 11.52 & 2188 & 1548 & 46.25 & 0.52 & 1.70 & 1.49 & 16 & 0.74 & 0.18 & 26 & 0.44 & 2 & 0.01201 \\
75 & 2473 & 423  & 17.10 & 2050 & 2040 & 60.95 & 0.52 & 1.80 & 1.55 & 15 & 0.73 & 0.19 & 26 & 0.46 & 2 & 0.01397 \\
70 & 2473 & 549  & 22.20 & 1924 & 2426 & 72.48 & 0.50 & 1.89 & 1.60 & 15 & 0.72 & 0.20 & 28 & 0.47 & 2 & 0.01595 \\
\textbf{65} & \textbf{2473} & \textbf{778} & \textbf{31.46} & \textbf{1695} & \textbf{2750} & \textbf{82.16} & 
\textbf{0.48} & \textbf{1.98} & \textbf{1.65} & \textbf{15} & \textbf{0.70} & \textbf{0.21} & 
\textbf{29} & \textbf{0.49} & \textbf{1} & \textbf{0.01799} \\
 \\
60 & 2473 & 932  & 37.69 & 1541 & 2890 & 86.35 & 0.48 & 2.06 & 1.69 & 15 & 0.70 & 0.21 & 30 & 0.50 & 1 & 0.01999 \\
55 & 2473 & 1095 & 44.28 & 1378 & 3008 & 89.87 & 0.47 & 2.14 & 1.74 & 15 & 0.69 & 0.22 & 30 & 0.51 & 1 & 0.02205 \\
50 & 2473 & 1272 & 51.44 & 1201 & 3090 & 92.32 & 0.46 & 2.21 & 1.78 & 15 & 0.68 & 0.23 & 31 & 0.53 & 1 & 0.02436 \\
45 & 2473 & 1522 & 61.54 & 951  & 3159 & 94.38 & 0.45 & 2.30 & 1.83 & 14 & 0.67 & 0.24 & 32 & 0.55 & 1 & 0.02709 \\
40 & 2473 & 1674 & 67.69 & 799  & 3185 & 95.16 & 0.44 & 2.39 & 1.88 & 14 & 0.66 & 0.25 & 33 & 0.57 & 1 & 0.03061 \\
35 & 2473 & 1804 & 72.95 & 669  & 3217 & 96.12 & 0.44 & 2.50 & 1.94 & 14 & 0.64 & 0.26 & 34 & 0.61 & 1 & 0.03720 \\
30 & 2473 & 1945 & 78.65 & 528  & 3235 & 96.65 & 0.43 & 2.62 & 2.01 & 13 & 0.63 & 0.28 & 35 & 0.67 & 1 & 0.04941 \\
25 & 2473 & 2068 & 83.62 & 405  & 3263 & 97.49 & 0.42 & 2.80 & 2.09 & 13 & 0.61 & 0.29 & 35 & 0.79 & 0 & 0.07501 \\
20 & 2473 & 2139 & 86.49 & 334  & 3280 & 98.00 & 0.41 & 3.05 & 2.19 & 12 & 0.60 & 0.32 & 36 & 0.92 & 0 & 0.10683 \\
15 & 2473 & 2209 & 89.32 & 264  & 3286 & 98.18 & 0.38 & 3.50 & 2.35 & 11 & 0.58 & 0.35 & 37 & 1.00 & 0 & 0.17775 \\
10 & 2473 & 2304 & 93.17 & 169  & 3305 & 98.75 & 0.29 & 4.24 & 2.59 & 9  & 0.55 & 0.42 & 39 & 1.07 & 0 & 0.28746 \\
5  & 2473 & 2429 & 98.22 & 44   & 3332 & 99.55 & 0.26 & 5.00 & 3.12 & 8  & 0.49 & 0.53 & 41 & 1.15 & 0 & 0.41187 \\
\hline
\end{tabular}
}
  \caption{Threshold sweeping results for $k=2$. Bolded row at $P=85$ highlights the best trade-off between benign pruning and malicious coverage, with the highest discrimination gap $\Delta = \text{MR} - \text{BR} = \mathbf{51.4\%}$.}
\end{subtable}

\begin{subtable}{\linewidth}
  \centering
  \resizebox{\linewidth}{!}{
\begin{tabular}{cccccccccccccccccc}
\toprule
\textbf{Perc.} & \textbf{Benign} & \textbf{Removed} & \textbf{BR (\%)} & \textbf{Kept} & \textbf{Mal. Flagged} & \textbf{MR (\%)} & \textbf{spr} & \textbf{skew} & \textbf{burst} & \textbf{sp} & \textbf{nent} & \textbf{df} & \textbf{depth} & \textbf{se\_std} & \textbf{rare} & \textbf{fg2} \\
\midrule
99 & 2473 & 3 & 0.12 & 2470 & 0 & 0.00 & 0.60 & 0.843 & 0.964 & 18 & 0.838 & 0.124 & 12 & 0.201 & 4 & 0.00034 \\
95 & 2473 & 4 & 0.16 & 2469 & 160 & 4.78 & 0.564 & 1.243 & 1.215 & 17 & 0.796 & 0.149 & 22 & 0.347 & 3 & 0.00305 \\
92 & 2473 & 15 & 0.61 & 2458 & 299 & 8.93 & 0.552 & 1.368 & 1.291 & 16 & 0.780 & 0.157 & 23 & 0.377 & 3 & 0.00531 \\
90 & 2473 & 29 & 1.17 & 2444 & 399 & 11.92 & 0.542 & 1.451 & 1.330 & 16 & 0.769 & 0.162 & 23.2 & 0.395 & 3 & 0.00641 \\
85 & 2473 & 76 & 3.07 & 2397 & 631 & 18.85 & 0.536 & 1.586 & 1.416 & 16 & 0.752 & 0.172 & 25 & 0.423 & 2 & 0.00946 \\
80 & 2473 & 123 & 4.97 & 2350 & 989 & 29.55 & 0.520 & 1.703 & 1.490 & 16 & 0.737 & 0.181 & 26 & 0.445 & 2 & 0.01201 \\
75 & 2473 & 210 & 8.49 & 2263 & 1463 & 43.71 & 0.516 & 1.797 & 1.550 & 15 & 0.726 & 0.190 & 26 & 0.460 & 2 & 0.01397 \\
70 & 2473 & 308 & 12.45 & 2165 & 1924 & 57.48 & 0.500 & 1.891 & 1.598 & 15 & 0.715 & 0.197 & 28 & 0.474 & 2 & 0.01595 \\
\textbf{60} & \textbf{2473} & \textbf{629} & \textbf{25.43} & \textbf{1844} & \textbf{2586} & \textbf{77.26} & \textbf{0.481} & \textbf{2.059} & \textbf{1.694} & \textbf{15} & \textbf{0.696} & \textbf{0.212} & \textbf{30} & \textbf{0.501} & \textbf{1} & \textbf{0.01999} \\
55 & 2473 & 767 & 31.01 & 1706 & 2750 & 82.16 & 0.469 & 2.138 & 1.743 & 15 & 0.686 & 0.221 & 30 & 0.514 & 1 & 0.02205 \\
50 & 2473 & 923 & 37.32 & 1550 & 2884 & 86.17 & 0.459 & 2.211 & 1.782 & 15 & 0.677 & 0.230 & 31 & 0.531 & 1 & 0.02436 \\
45 & 2473 & 1191 & 48.16 & 1282 & 3017 & 90.14 & 0.455 & 2.298 & 1.826 & 14 & 0.665 & 0.239 & 32 & 0.547 & 1 & 0.02709 \\
40 & 2473 & 1382 & 55.88 & 1091 & 3086 & 92.20 & 0.444 & 2.393 & 1.879 & 14 & 0.655 & 0.251 & 33 & 0.570 & 1 & 0.03061 \\
35 & 2473 & 1546 & 62.52 & 927 & 3134 & 93.64 & 0.438 & 2.500 & 1.940 & 14 & 0.642 & 0.264 & 34 & 0.609 & 1 & 0.03720 \\
30 & 2473 & 1740 & 70.36 & 733 & 3178 & 94.95 & 0.429 & 2.624 & 2.007 & 13 & 0.629 & 0.277 & 35 & 0.670 & 1 & 0.04941 \\
25 & 2473 & 1939 & 78.41 & 534 & 3222 & 96.27 & 0.417 & 2.795 & 2.087 & 13 & 0.614 & 0.292 & 35 & 0.790 & 0 & 0.07501 \\
20 & 2473 & 2039 & 82.45 & 434 & 3252 & 97.16 & 0.405 & 3.049 & 2.187 & 12 & 0.597 & 0.315 & 36 & 0.922 & 0 & 0.10683 \\
15 & 2473 & 2126 & 85.97 & 347 & 3272 & 97.76 & 0.381 & 3.497 & 2.349 & 11 & 0.579 & 0.353 & 37 & 0.999 & 0 & 0.17775 \\
10 & 2473 & 2237 & 90.46 & 236 & 3285 & 98.15 & 0.286 & 4.243 & 2.586 & 9 & 0.547 & 0.421 & 39 & 1.068 & 0 & 0.28746 \\
5 & 2473 & 2372 & 95.92 & 101 & 3310 & 98.89 & 0.255 & 4.996 & 3.124 & 8 & 0.492 & 0.534 & 41 & 1.154 & 0 & 0.41187 \\
\bottomrule
\end{tabular}
}
  \caption{Threshold sweeping results for $k=5$. Bolded row at $P=65$ highlights the best trade-off between benign pruning and malicious coverage, with the highest discrimination gap $\Delta = \text{MR} - \text{BR} = \mathbf{50.7\%}$.}
\end{subtable}
\begin{subtable}{\linewidth}
  \centering
  \resizebox{\linewidth}{!}{
\begin{tabular}{cccccccccccccccccc}
\toprule
\textbf{Perc.} & \textbf{Benign} & \textbf{Removed} & \textbf{BR (\%)} & \textbf{Kept} & \textbf{Mal. Flagged} & \textbf{MR (\%)} & \textbf{spr} & \textbf{skew} & \textbf{burst} & \textbf{sp} & \textbf{nent} & \textbf{df} & \textbf{depth} & \textbf{se\_std} & \textbf{rare} & \textbf{fg2} \\
\midrule
99 & 2473 & 0 & 0.00 & 2473 & 0 & 0.00 & 0.600 & 0.843 & 0.964 & 18 & 0.838 & 0.124 & 12 & 0.201 & 4 & 0.00034 \\
95 & 2473 & 0 & 0.00 & 2473 & 8 & 0.24 & 0.564 & 1.243 & 1.215 & 17 & 0.796 & 0.149 & 22 & 0.347 & 3 & 0.00305 \\
92 & 2473 & 0 & 0.00 & 2473 & 23 & 0.69 & 0.552 & 1.368 & 1.291 & 16 & 0.780 & 0.157 & 23 & 0.377 & 3 & 0.00531 \\
90 & 2473 & 7 & 0.28 & 2466 & 41 & 1.22 & 0.542 & 1.451 & 1.330 & 16 & 0.769 & 0.162 & 23.2 & 0.395 & 3 & 0.00641 \\
85 & 2473 & 17 & 0.69 & 2456 & 163 & 4.87 & 0.536 & 1.586 & 1.416 & 16 & 0.752 & 0.172 & 25 & 0.423 & 2 & 0.00946 \\
80 & 2473 & 47 & 1.90 & 2426 & 327 & 9.77 & 0.520 & 1.703 & 1.490 & 16 & 0.737 & 0.181 & 26 & 0.445 & 2 & 0.01201 \\
75 & 2473 & 82 & 3.32 & 2391 & 623 & 18.61 & 0.516 & 1.797 & 1.550 & 15 & 0.726 & 0.190 & 26 & 0.460 & 2 & 0.01397 \\
70 & 2473 & 157 & 6.35 & 2316 & 1064 & 31.79 & 0.500 & 1.891 & 1.598 & 15 & 0.715 & 0.197 & 28 & 0.474 & 2 & 0.01595 \\
65 & 2473 & 303 & 12.25 & 2170 & 1650 & 49.30 & 0.485 & 1.983 & 1.648 & 15 & 0.705 & 0.205 & 29 & 0.488 & 1 & 0.01799 \\
60 & 2473 & 405 & 16.38 & 2068 & 2001 & 59.78 & 0.481 & 2.059 & 1.694 & 15 & 0.696 & 0.212 & 30 & 0.501 & 1 & 0.01999 \\
55 & 2473 & 509 & 20.58 & 1964 & 2295 & 68.57 & 0.469 & 2.138 & 1.743 & 15 & 0.686 & 0.221 & 30 & 0.514 & 1 & 0.02205 \\
\textbf{50} & \textbf{2473} & \textbf{650} & \textbf{26.28} & \textbf{1823} & \textbf{2535} & \textbf{75.74} & \textbf{0.459} & \textbf{2.211} & \textbf{1.782} & \textbf{15} & \textbf{0.677} & \textbf{0.230} & \textbf{31} & \textbf{0.531} & \textbf{1} & \textbf{0.02436} \\
45 & 2473 & 875 & 35.38 & 1598 & 2778 & 83.00 & 0.455 & 2.298 & 1.826 & 14 & 0.665 & 0.239 & 32 & 0.547 & 1 & 0.02709 \\
40 & 2473 & 1044 & 42.22 & 1429 & 2909 & 86.91 & 0.444 & 2.393 & 1.879 & 14 & 0.655 & 0.251 & 33 & 0.570 & 1 & 0.03061 \\
35 & 2473 & 1238 & 50.06 & 1235 & 3003 & 89.72 & 0.438 & 2.500 & 1.940 & 14 & 0.642 & 0.264 & 34 & 0.609 & 1 & 0.03720 \\
30 & 2473 & 1466 & 59.28 & 1007 & 3086 & 92.20 & 0.429 & 2.624 & 2.007 & 13 & 0.629 & 0.277 & 35 & 0.670 & 1 & 0.04941 \\
25 & 2473 & 1742 & 70.44 & 731 & 3158 & 94.35 & 0.417 & 2.795 & 2.087 & 13 & 0.614 & 0.292 & 35 & 0.790 & 0 & 0.07501 \\
20 & 2473 & 1903 & 76.95 & 570 & 3212 & 95.97 & 0.405 & 3.049 & 2.187 & 12 & 0.597 & 0.315 & 36 & 0.922 & 0 & 0.10683 \\
15 & 2473 & 2074 & 83.87 & 399 & 3253 & 97.19 & 0.381 & 3.497 & 2.349 & 11 & 0.579 & 0.353 & 37 & 0.999 & 0 & 0.17775 \\
10 & 2473 & 2197 & 88.84 & 276 & 3282 & 98.06 & 0.286 & 4.243 & 2.586 & 9 & 0.547 & 0.421 & 39 & 1.068 & 0 & 0.28746 \\
5  & 2473 & 2343 & 94.74 & 130 & 3301 & 98.63 & 0.255 & 4.996 & 3.124 & 8 & 0.492 & 0.534 & 41 & 1.154 & 0 & 0.41187 \\
\bottomrule
\end{tabular}

}
  \caption{Threshold sweeping results for $k=7$. Bolded row at $P=50$ highlights the best trade-off between benign pruning and malicious coverage, with the highest discrimination gap $\Delta = \text{MR} - \text{BR} = \mathbf{49.5\%}$.}
\end{subtable}

\end{table*}
%@@@@@@@@@@@@@@@@@@@@@@@@@@@@@@@
%@@@@@@@@@@@@@@@@@@@@@@@@@@@@@@@@@@@@@

%@@@@@@@@@@@@@@@@@@@@@@@@@@@@@@@@@@@
%@@@@@@@@@@@@@@@@@@@@@@@@@@@@@@@@@@@@@@
\begin{table*}[!htbp]
\centering

\begin{subtable}{\linewidth}
  \centering
  \resizebox{\linewidth}{!}{
\begin{tabular}{cccccccccccccccccc}
\toprule
\textbf{Perc.} & \textbf{Benign} & \textbf{Removed} & \textbf{BR (\%)} & \textbf{Kept} & \textbf{Mal. Flagged} & \textbf{MR (\%)} & \textbf{spr} & \textbf{skew} & \textbf{burst} & \textbf{sp} & \textbf{nent} & \textbf{df} & \textbf{depth} & \textbf{se\_std} & \textbf{rare} & \textbf{fg2} \\
\midrule
99 & 2473 & 0 & 0.00 & 2473 & 0 & 0.00 & 0.600 & 0.843 & 0.964 & 18 & 0.838 & 0.124 & 12 & 0.201 & 4 & 0.00034 \\
95 & 2473 & 0 & 0.00 & 2473 & 0 & 0.00 & 0.564 & 1.243 & 1.215 & 17 & 0.796 & 0.149 & 22 & 0.347 & 3 & 0.00305 \\
92 & 2473 & 0 & 0.00 & 2473 & 4 & 0.12 & 0.552 & 1.368 & 1.291 & 16 & 0.780 & 0.157 & 23 & 0.377 & 3 & 0.00531 \\
90 & 2473 & 0 & 0.00 & 2473 & 7 & 0.21 & 0.542 & 1.451 & 1.330 & 16 & 0.769 & 0.162 & 23.2 & 0.395 & 3 & 0.00641 \\
85 & 2473 & 2 & 0.08 & 2471 & 35 & 1.05 & 0.536 & 1.586 & 1.416 & 16 & 0.752 & 0.172 & 25 & 0.423 & 2 & 0.00946 \\
80 & 2473 & 6 & 0.24 & 2467 & 94 & 2.81 & 0.520 & 1.703 & 1.490 & 16 & 0.737 & 0.181 & 26 & 0.445 & 2 & 0.01201 \\
75 & 2473 & 14 & 0.57 & 2459 & 213 & 6.36 & 0.516 & 1.797 & 1.550 & 15 & 0.726 & 0.190 & 26 & 0.460 & 2 & 0.01397 \\
70 & 2473 & 29 & 1.17 & 2444 & 422 & 12.61 & 0.500 & 1.891 & 1.598 & 15 & 0.715 & 0.197 & 28 & 0.474 & 2 & 0.01595 \\
65 & 2473 & 110 & 4.45 & 2363 & 962 & 28.74 & 0.485 & 1.983 & 1.648 & 15 & 0.705 & 0.205 & 29 & 0.488 & 1 & 0.01799 \\
60 & 2473 & 173 & 7.00 & 2300 & 1252 & 37.41 & 0.481 & 2.059 & 1.694 & 15 & 0.696 & 0.212 & 30 & 0.501 & 1 & 0.01999 \\
55 & 2473 & 238 & 9.62 & 2235 & 1508 & 45.06 & 0.469 & 2.138 & 1.743 & 15 & 0.686 & 0.221 & 30 & 0.514 & 1 & 0.02205 \\
50 & 2473 & 335 & 13.55 & 2138 & 1763 & 52.67 & 0.459 & 2.211 & 1.782 & 15 & 0.677 & 0.230 & 31 & 0.531 & 1 & 0.02436 \\
\textbf{45} & \textbf{2473} & \textbf{541} & \textbf{21.88} & \textbf{1932} & \textbf{2122} & \textbf{63.40} & \textbf{0.455} & \textbf{2.298} & \textbf{1.826} & \textbf{14} & \textbf{0.665} & \textbf{0.239} & \textbf{32} & \textbf{0.547} & \textbf{1} & \textbf{0.02709} \\
40 & 2473 & 718 & 29.03 & 1755 & 2340 & 69.91 & 0.444 & 2.393 & 1.879 & 14 & 0.655 & 0.251 & 33 & 0.570 & 1 & 0.03061 \\
35 & 2473 & 910 & 36.80 & 1563 & 2594 & 77.50 & 0.438 & 2.500 & 1.940 & 14 & 0.642 & 0.264 & 34 & 0.609 & 1 & 0.03720 \\
30 & 2473 & 1159 & 46.87 & 1314 & 2865 & 85.60 & 0.429 & 2.624 & 2.007 & 13 & 0.629 & 0.277 & 35 & 0.670 & 1 & 0.04941 \\
25 & 2473 & 1488 & 60.17 & 985 & 3073 & 91.81 & 0.417 & 2.795 & 2.087 & 13 & 0.614 & 0.292 & 35 & 0.790 & 0 & 0.07501 \\
20 & 2473 & 1728 & 69.87 & 745 & 3155 & 94.26 & 0.405 & 3.049 & 2.187 & 12 & 0.597 & 0.315 & 36 & 0.922 & 0 & 0.10683 \\
15 & 2473 & 1944 & 78.61 & 529 & 3218 & 96.15 & 0.381 & 3.497 & 2.349 & 11 & 0.579 & 0.353 & 37 & 0.999 & 0 & 0.17775 \\
10 & 2473 & 2126 & 85.97 & 347 & 3266 & 97.58 & 0.286 & 4.243 & 2.586 & 9 & 0.547 & 0.421 & 39 & 1.068 & 0 & 0.28746 \\
5  & 2473 & 2288 & 92.52 & 185 & 3299 & 98.57 & 0.255 & 4.996 & 3.124 & 8 & 0.492 & 0.534 & 41 & 1.154 & 0 & 0.41187 \\
\bottomrule
\end{tabular}

}
  \caption{Threshold sweeping results for $k=8$. Bolded row at $P=45$ highlights the best trade-off between benign pruning and malicious coverage, with the highest discrimination gap $\Delta = \text{MR} - \text{BR} = \mathbf{41.5\%}$.}
\end{subtable}

\begin{subtable}{\linewidth}
  \centering
  \resizebox{\linewidth}{!}{
\begin{tabular}{cccccccccccccccccc}
\toprule
\textbf{Perc.} & \textbf{Benign} & \textbf{Removed} & \textbf{BR (\%)} & \textbf{Kept} & \textbf{Mal. Flagged} & \textbf{MR (\%)} & \textbf{spr} & \textbf{skew} & \textbf{burst} & \textbf{sp} & \textbf{nent} & \textbf{df} & \textbf{depth} & \textbf{se\_std} & \textbf{rare} & \textbf{fg2} \\
\midrule
99 & 2473 & 0 & 0.00 & 2473 & 0 & 0.00 & 0.600 & 0.843 & 0.964 & 18 & 0.838 & 0.124 & 12 & 0.201 & 4 & 0.00034 \\
95 & 2473 & 0 & 0.00 & 2473 & 0 & 0.00 & 0.564 & 1.243 & 1.215 & 17 & 0.796 & 0.149 & 22 & 0.347 & 3 & 0.00305 \\
92 & 2473 & 0 & 0.00 & 2473 & 0 & 0.00 & 0.552 & 1.368 & 1.291 & 16 & 0.780 & 0.157 & 23 & 0.377 & 3 & 0.00531 \\
90 & 2473 & 0 & 0.00 & 2473 & 0 & 0.00 & 0.542 & 1.451 & 1.330 & 16 & 0.769 & 0.162 & 23.2 & 0.395 & 3 & 0.00641 \\
85 & 2473 & 0 & 0.00 & 2473 & 1 & 0.03 & 0.536 & 1.586 & 1.416 & 16 & 0.752 & 0.172 & 25 & 0.423 & 2 & 0.00946 \\
80 & 2473 & 1 & 0.04 & 2472 & 6 & 0.18 & 0.520 & 1.703 & 1.490 & 16 & 0.737 & 0.181 & 26 & 0.445 & 2 & 0.01201 \\
75 & 2473 & 1 & 0.04 & 2472 & 20 & 0.60 & 0.516 & 1.797 & 1.550 & 15 & 0.726 & 0.190 & 26 & 0.460 & 2 & 0.01397 \\
70 & 2473 & 3 & 0.12 & 2470 & 72 & 2.15 & 0.500 & 1.891 & 1.598 & 15 & 0.715 & 0.197 & 28 & 0.474 & 2 & 0.01595 \\
65 & 2473 & 15 & 0.61 & 2458 & 341 & 10.19 & 0.485 & 1.983 & 1.648 & 15 & 0.705 & 0.205 & 29 & 0.488 & 1 & 0.01799 \\
60 & 2473 & 33 & 1.33 & 2440 & 521 & 15.57 & 0.481 & 2.059 & 1.694 & 15 & 0.696 & 0.212 & 30 & 0.501 & 1 & 0.01999 \\
55 & 2473 & 53 & 2.14 & 2420 & 677 & 20.23 & 0.469 & 2.138 & 1.743 & 15 & 0.686 & 0.221 & 30 & 0.514 & 1 & 0.02205 \\
50 & 2473 & 82 & 3.32 & 2391 & 851 & 25.43 & 0.459 & 2.211 & 1.782 & 15 & 0.677 & 0.230 & 31 & 0.531 & 1 & 0.02436 \\
45 & 2473 & 223 & 9.02 & 2250 & 1259 & 37.62 & 0.455 & 2.298 & 1.826 & 14 & 0.665 & 0.239 & 32 & 0.547 & 1 & 0.02709 \\
\textbf{35} & \textbf{2473} & \textbf{410} & \textbf{16.58} & \textbf{2063} & \textbf{1652} & \textbf{49.36} & \textbf{0.438} & \textbf{2.500} & \textbf{1.940} & \textbf{14} & \textbf{0.642} & \textbf{0.264} & \textbf{34} & \textbf{0.609} & \textbf{1} & \textbf{0.03720} \\
30 & 2473 & 679 & 27.46 & 1794 & 2014 & 60.17 & 0.429 & 2.624 & 2.007 & 13 & 0.629 & 0.277 & 35 & 0.670 & 1 & 0.04941 \\
25 & 2473 & 1005 & 40.64 & 1468 & 2452 & 73.26 & 0.417 & 2.795 & 2.087 & 13 & 0.614 & 0.292 & 35 & 0.790 & 0 & 0.07501 \\
20 & 2473 & 1324 & 53.54 & 1149 & 2836 & 84.73 & 0.405 & 3.049 & 2.187 & 12 & 0.597 & 0.315 & 36 & 0.922 & 0 & 0.10683 \\
15 & 2473 & 1647 & 66.60 & 826 & 3097 & 92.53 & 0.381 & 3.497 & 2.349 & 11 & 0.579 & 0.353 & 37 & 0.999 & 0 & 0.17775 \\
10 & 2473 & 1949 & 78.81 & 524 & 3208 & 95.85 & 0.286 & 4.243 & 2.586 & 9 & 0.547 & 0.421 & 39 & 1.068 & 0 & 0.28746 \\
5  & 2473 & 2149 & 86.90 & 324 & 3251 & 97.13 & 0.255 & 4.996 & 3.124 & 8 & 0.492 & 0.534 & 41 & 1.154 & 0 & 0.41187 \\
\bottomrule
\end{tabular}

}
  \caption{Threshold sweeping results for $k=9$. Bolded row at $P=35$ highlights the best trade-off between benign pruning and malicious coverage, with the highest discrimination gap $\Delta = \text{MR} - \text{BR} = \mathbf{32.8\%}$.}
\end{subtable}

\begin{subtable}{\linewidth}
  \centering
  \resizebox{\linewidth}{!}{
\begin{tabular}{cccccccccccccccccc}
\toprule
\textbf{Perc.} & \textbf{Benign} & \textbf{Removed} & \textbf{BR (\%)} & \textbf{Kept} & \textbf{Mal. Flagged} & \textbf{MR (\%)} & \textbf{spr} & \textbf{skew} & \textbf{burst} & \textbf{sp} & \textbf{nent} & \textbf{df} & \textbf{depth} & \textbf{se\_std} & \textbf{rare} & \textbf{fg2} \\
\midrule
99 & 2473 & 0 & 0.00 & 2473 & 0 & 0.00 & 0.600 & 0.843 & 0.964 & 18 & 0.838 & 0.124 & 12 & 0.201 & 4 & 0.00034 \\
95 & 2473 & 0 & 0.00 & 2473 & 0 & 0.00 & 0.564 & 1.243 & 1.215 & 17 & 0.796 & 0.149 & 22 & 0.347 & 3 & 0.00305 \\
92 & 2473 & 0 & 0.00 & 2473 & 0 & 0.00 & 0.552 & 1.368 & 1.291 & 16 & 0.780 & 0.157 & 23 & 0.377 & 3 & 0.00531 \\
90 & 2473 & 0 & 0.00 & 2473 & 0 & 0.00 & 0.542 & 1.451 & 1.330 & 16 & 0.769 & 0.162 & 23.2 & 0.395 & 3 & 0.00641 \\
85 & 2473 & 0 & 0.00 & 2473 & 0 & 0.00 & 0.536 & 1.586 & 1.416 & 16 & 0.752 & 0.172 & 25 & 0.423 & 2 & 0.00946 \\
80 & 2473 & 0 & 0.00 & 2473 & 0 & 0.00 & 0.520 & 1.703 & 1.490 & 16 & 0.737 & 0.181 & 26 & 0.445 & 2 & 0.01201 \\
75 & 2473 & 0 & 0.00 & 2473 & 0 & 0.00 & 0.516 & 1.797 & 1.550 & 15 & 0.726 & 0.190 & 26 & 0.460 & 2 & 0.01397 \\
70 & 2473 & 0 & 0.00 & 2473 & 7 & 0.21 & 0.500 & 1.891 & 1.598 & 15 & 0.715 & 0.197 & 28 & 0.474 & 2 & 0.01595 \\
65 & 2473 & 1 & 0.04 & 2472 & 35 & 1.05 & 0.485 & 1.983 & 1.648 & 15 & 0.705 & 0.205 & 29 & 0.488 & 1 & 0.01799 \\
60 & 2473 & 1 & 0.04 & 2472 & 66 & 1.97 & 0.481 & 2.059 & 1.694 & 15 & 0.696 & 0.212 & 30 & 0.501 & 1 & 0.01999 \\
55 & 2473 & 1 & 0.04 & 2472 & 119 & 3.56 & 0.469 & 2.138 & 1.743 & 15 & 0.686 & 0.221 & 30 & 0.514 & 1 & 0.02205 \\
50 & 2473 & 3 & 0.12 & 2470 & 179 & 5.35 & 0.459 & 2.211 & 1.782 & 15 & 0.677 & 0.230 & 31 & 0.531 & 1 & 0.02436 \\
45 & 2473 & 54 & 2.18 & 2419 & 504 & 15.06 & 0.455 & 2.298 & 1.826 & 14 & 0.665 & 0.239 & 32 & 0.547 & 1 & 0.02709 \\
40 & 2473 & 82 & 3.32 & 2391 & 596 & 17.81 & 0.444 & 2.393 & 1.879 & 14 & 0.655 & 0.251 & 33 & 0.570 & 1 & 0.03061 \\
\textbf{35} & \textbf{2473} & \textbf{122} & \textbf{4.93} & \textbf{2351} & \textbf{735} & \textbf{21.96} & \textbf{0.438} & \textbf{2.500} & \textbf{1.940} & \textbf{14} & \textbf{0.642} & \textbf{0.264} & \textbf{34} & \textbf{0.609} & \textbf{1} & \textbf{0.03720} \\
30 & 2473 & 226 & 9.14 & 2247 & 1035 & 30.92 & 0.429 & 2.624 & 2.007 & 13 & 0.629 & 0.277 & 35 & 0.670 & 1 & 0.04941 \\
25 & 2473 & 523 & 21.15 & 1950 & 1618 & 48.34 & 0.417 & 2.795 & 2.087 & 13 & 0.614 & 0.292 & 35 & 0.790 & 0 & 0.07501 \\
20 & 2473 & 754 & 30.49 & 1719 & 1933 & 57.75 & 0.405 & 3.049 & 2.187 & 12 & 0.597 & 0.315 & 36 & 0.922 & 0 & 0.10683 \\
\textbf{15} & \textbf{2473} & \textbf{925} & \textbf{37.40} & \textbf{1548} & \textbf{2170} & \textbf{64.83} & \textbf{0.381} & \textbf{3.497} & \textbf{2.349} & \textbf{11} & \textbf{0.579} & \textbf{0.353} & \textbf{37} & \textbf{0.999} & \textbf{0} & \textbf{0.17775} \\
10 & 2473 & 1159 & 46.87 & 1314 & 2347 & 70.12 & 0.286 & 4.243 & 2.586 & 9 & 0.547 & 0.421 & 39 & 1.068 & 0 & 0.28746 \\
5  & 2473 & 1405 & 56.81 & 1068 & 2443 & 72.99 & 0.255 & 4.996 & 3.124 & 8 & 0.492 & 0.534 & 41 & 1.154 & 0 & 0.41187 \\
\bottomrule
\end{tabular}

}
  \caption{Threshold sweeping results for $k=10$. Bolded row at $P=15$ highlights the best trade-off between benign pruning and malicious coverage, with the highest discrimination gap $\Delta = \text{MR} - \text{BR} = \mathbf{27.4\%}$.}
\end{subtable}
\end{table*}
%@@@@@@@@@@@@@@@@@@@@@@@@@@@@@@@

%@@@@@@@@@@@@@@@@@@@@@@@@@@@@@@@@@@@@@
\clearpage
\onecolumn

\section{Additional feature filtering visualizations}
\label{app:feature_filtering}

\begin{figure}[H]
\centering

% -------- Row 1 (K=1,2,3 or in your case 1,2,4 ) --------
\subcaptionbox{K=1}[0.32\textwidth]{%
    \includegraphics[width=\linewidth]{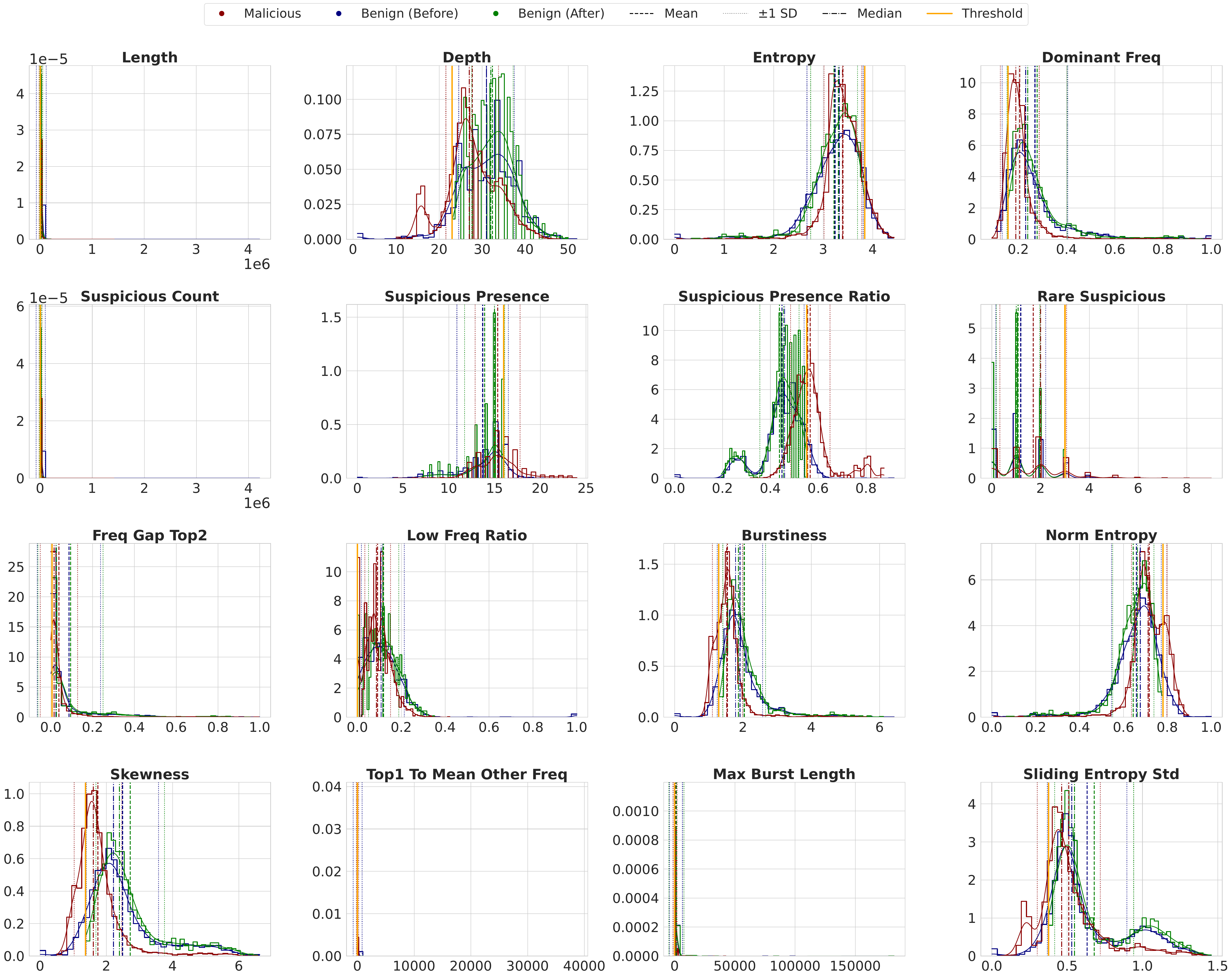}}
\hfill
\subcaptionbox{K=2}[0.32\textwidth]{%
    \includegraphics[width=\linewidth]{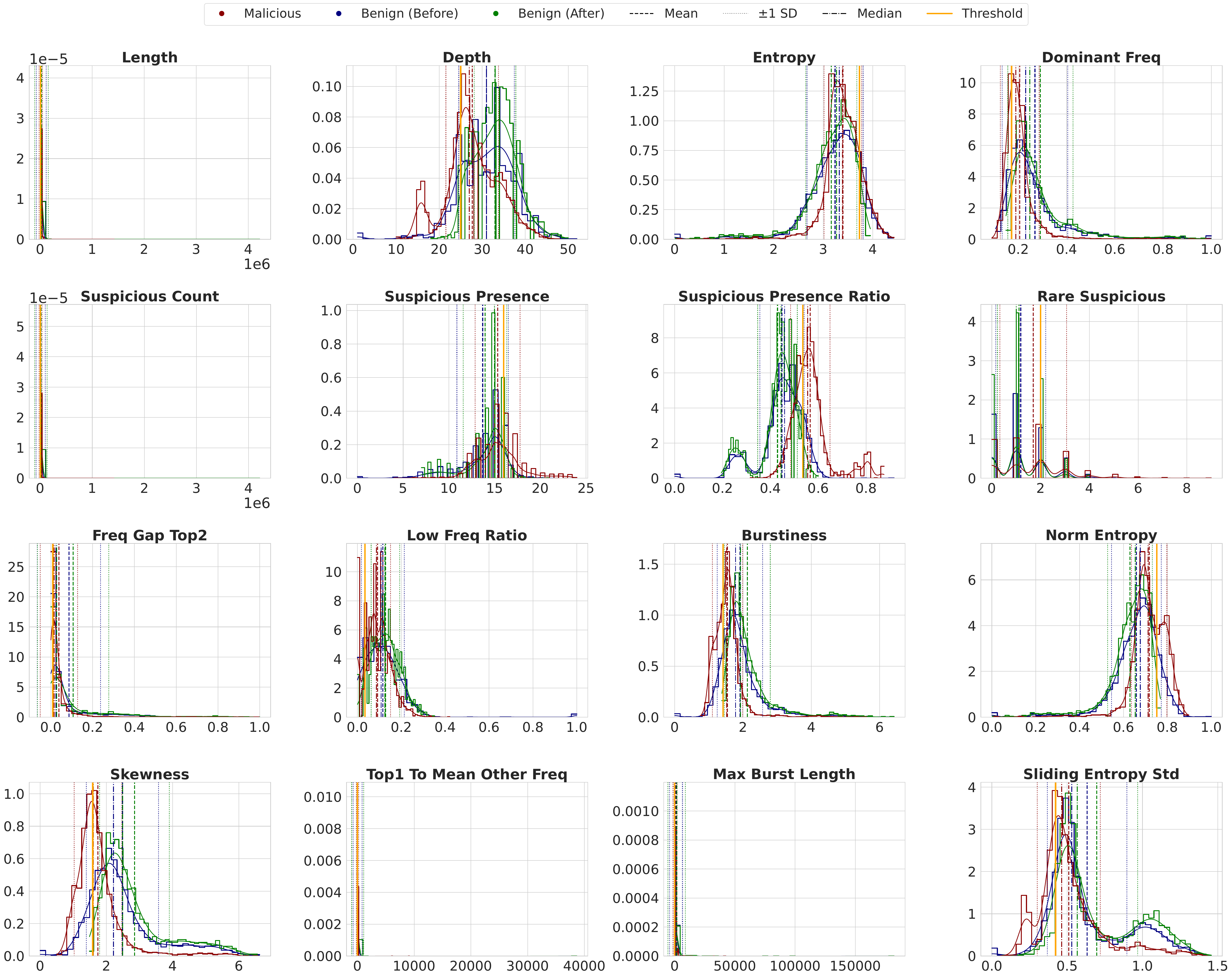}}
\hfill
\subcaptionbox{K=4}[0.32\textwidth]{%
    \includegraphics[width=\linewidth]{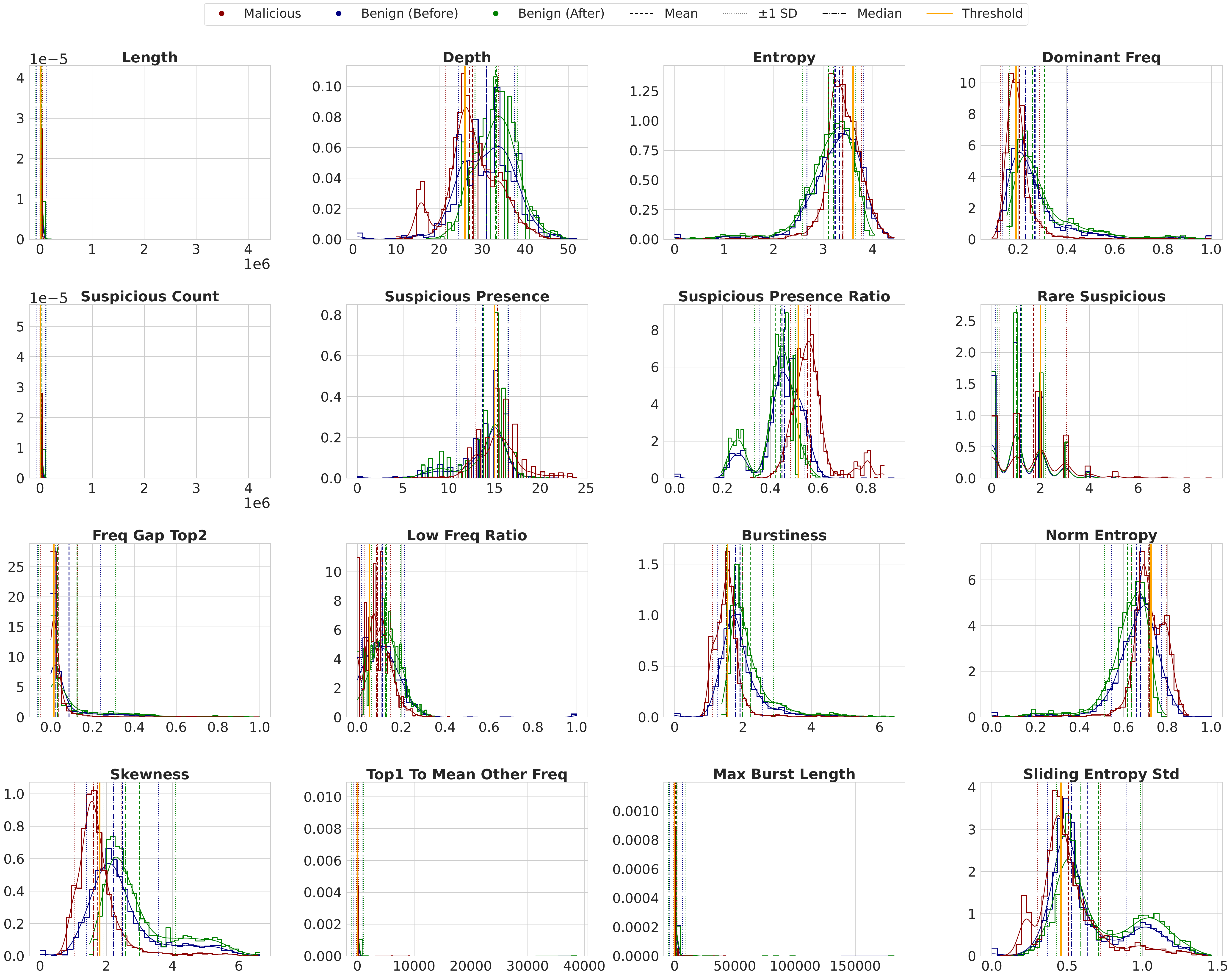}}

% -------- Row 2 --------
\vspace{1em}
\subcaptionbox{K=5}[0.32\textwidth]{%
    \includegraphics[width=\linewidth]{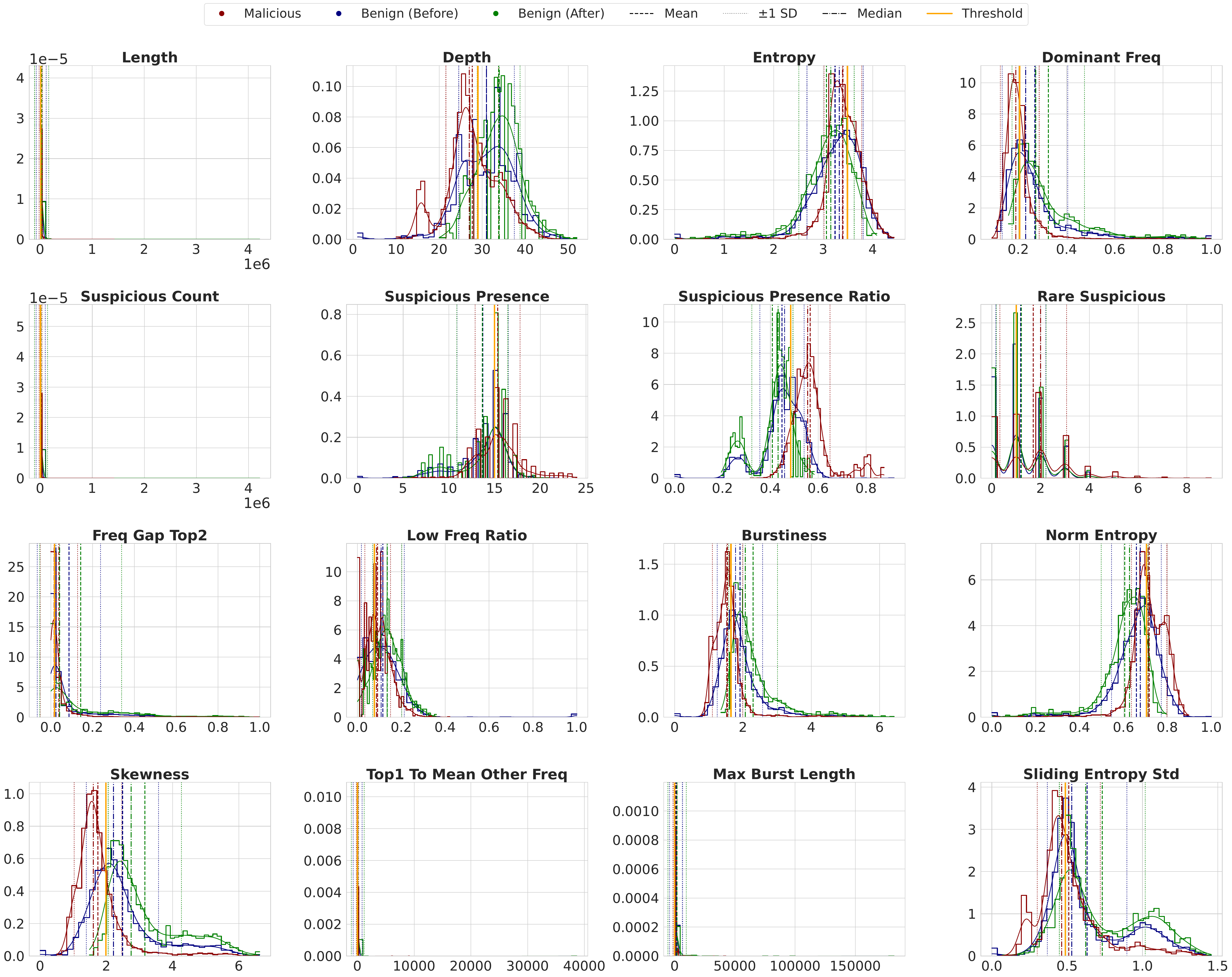}}
\hfill
\subcaptionbox{K=6}[0.32\textwidth]{%
    \includegraphics[width=\linewidth]{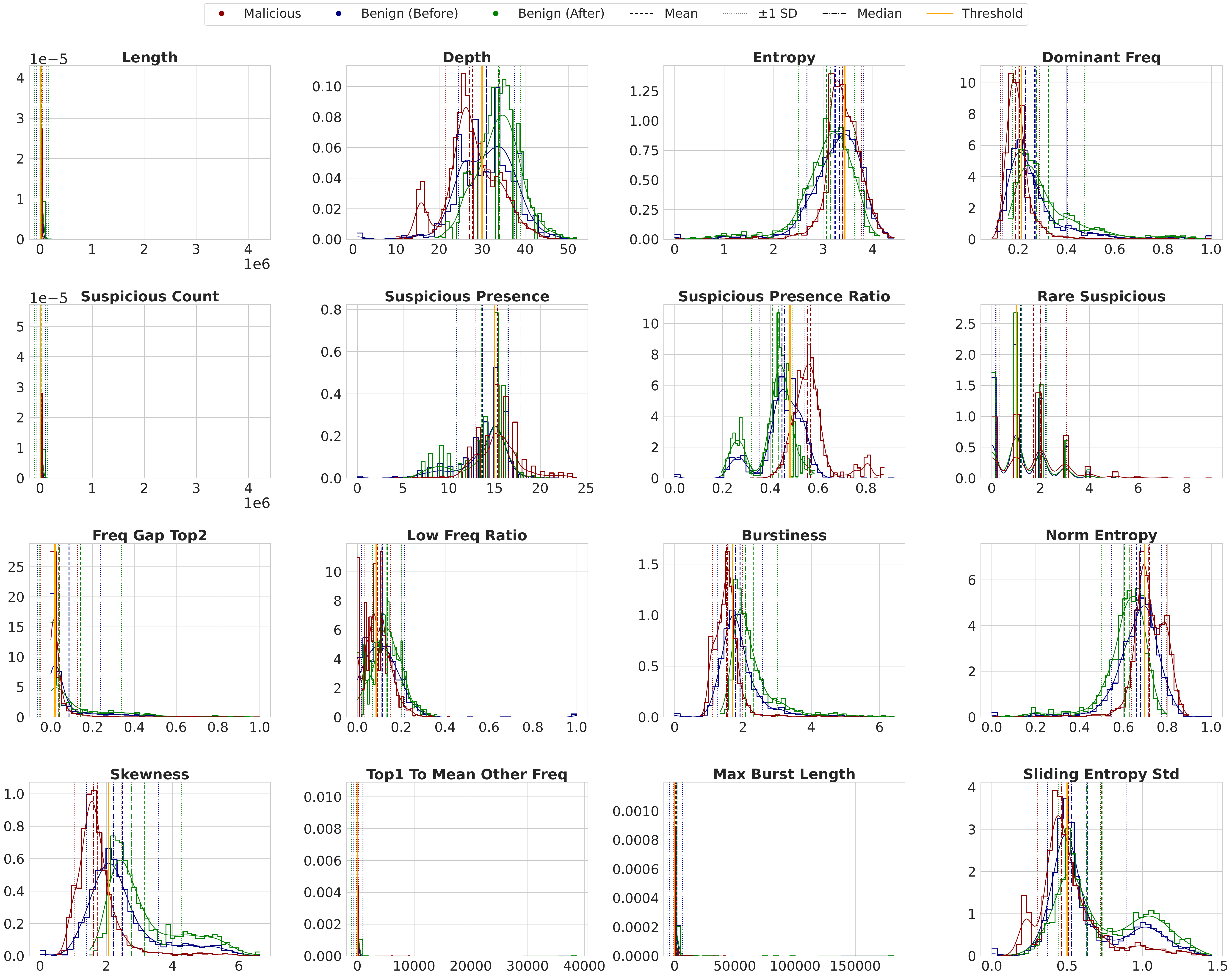}}
\hfill
\subcaptionbox{K=7}[0.32\textwidth]{%
    \includegraphics[width=\linewidth]{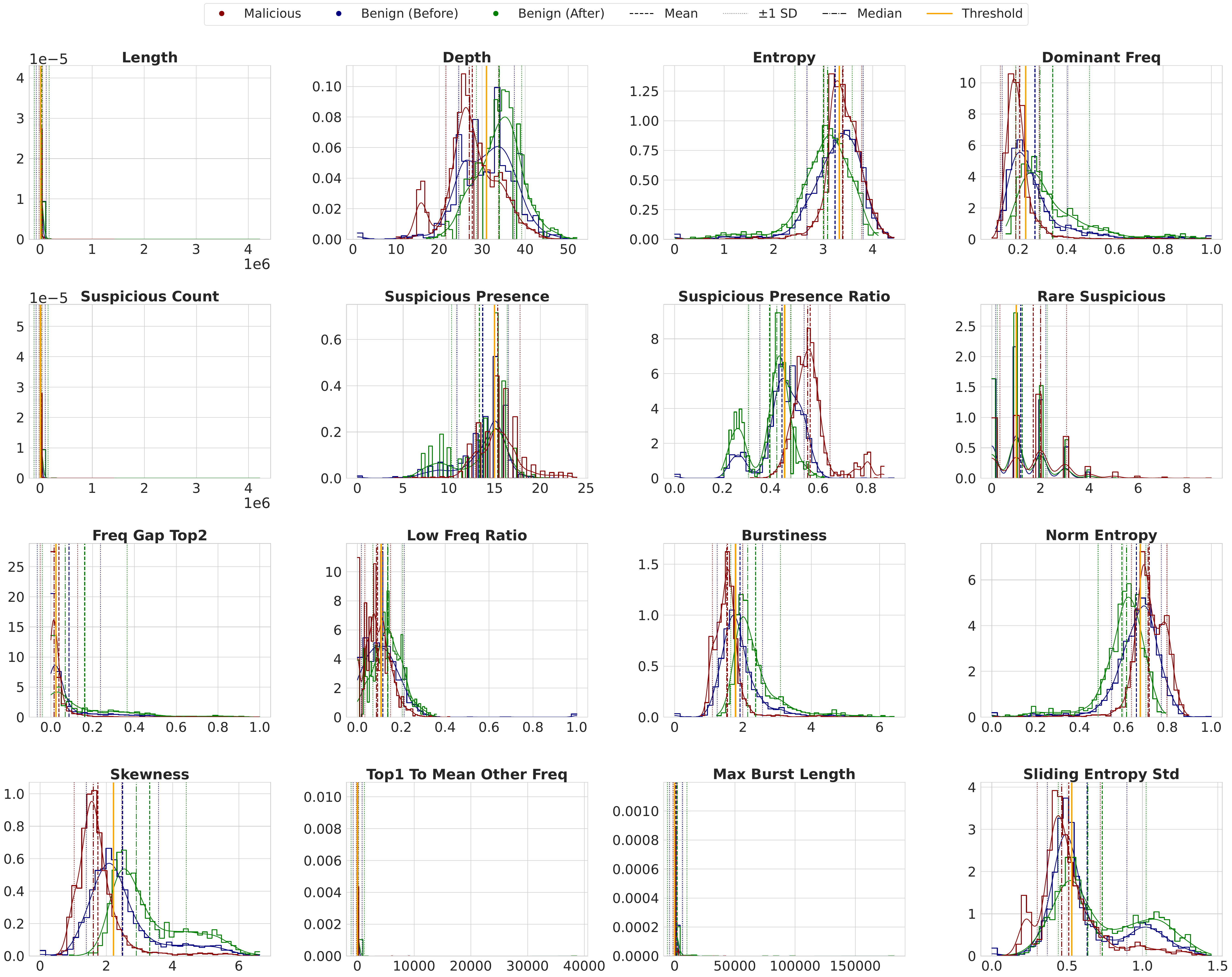}}

% -------- Row 3 --------
\vspace{1em}
\subcaptionbox{K=8}[0.32\textwidth]{%
    \includegraphics[width=\linewidth]{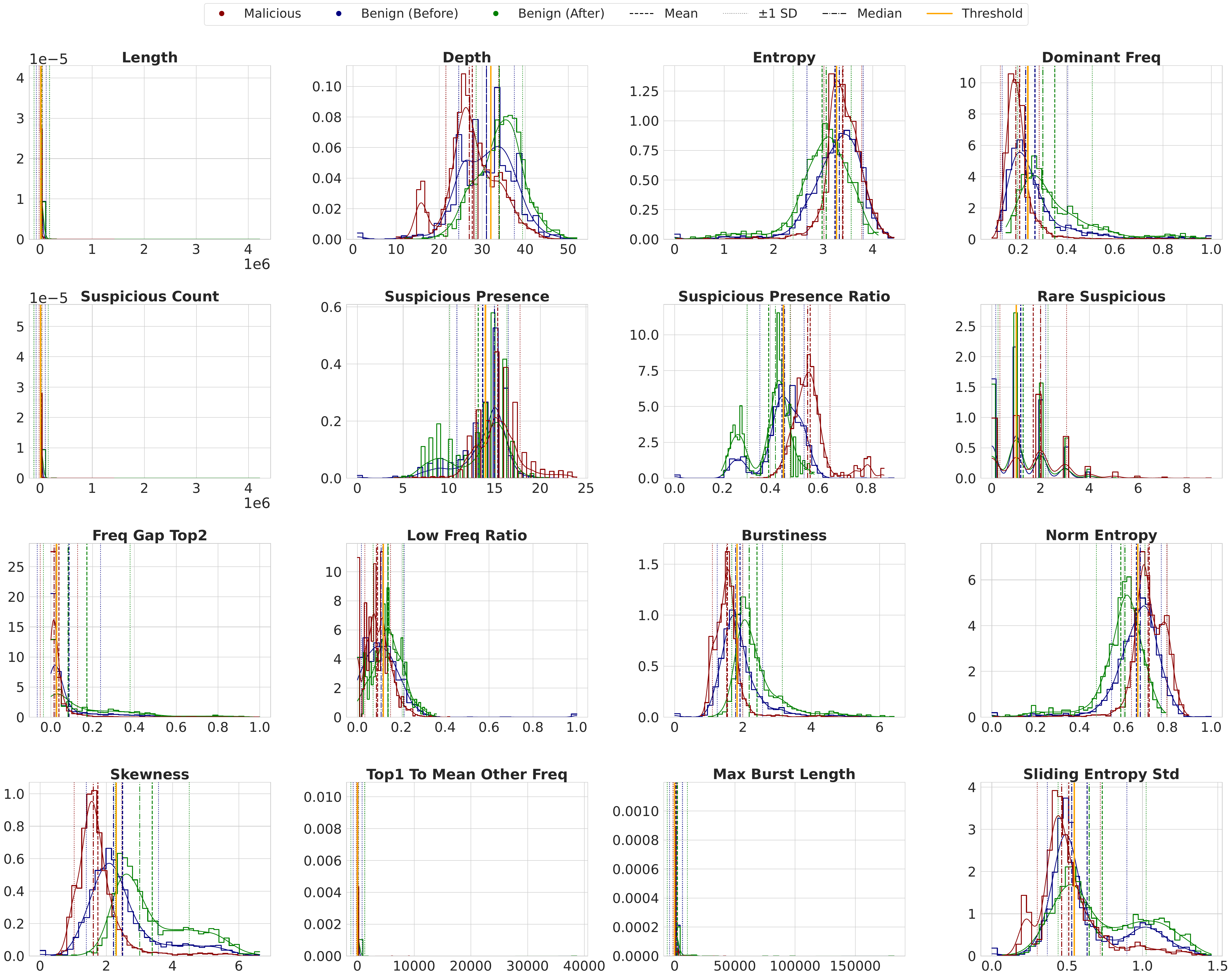}}
\hfill
\subcaptionbox{K=9}[0.32\textwidth]{%
    \includegraphics[width=\linewidth]{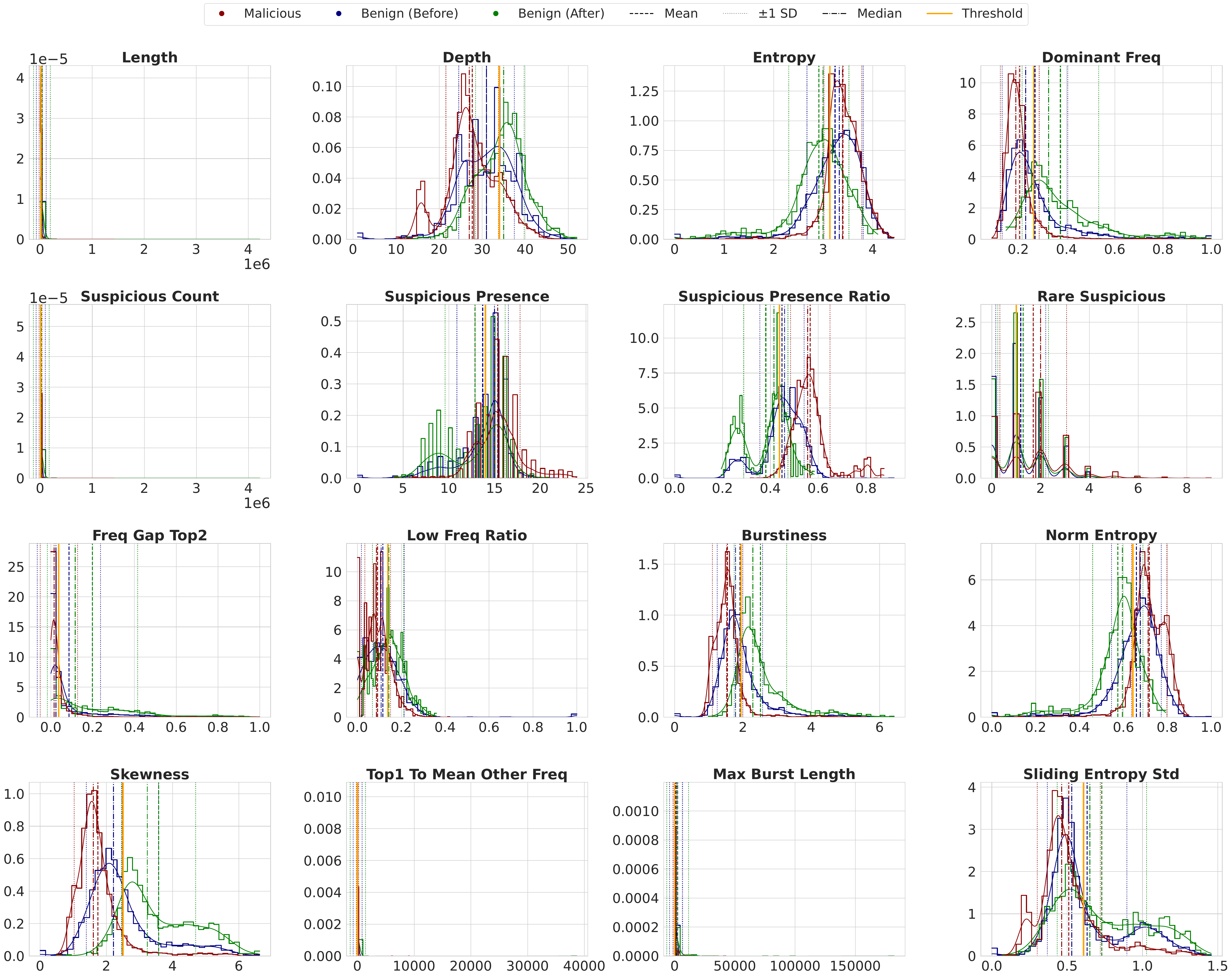}}
\hfill
\subcaptionbox{K=10}[0.32\textwidth]{%
    \includegraphics[width=\linewidth]{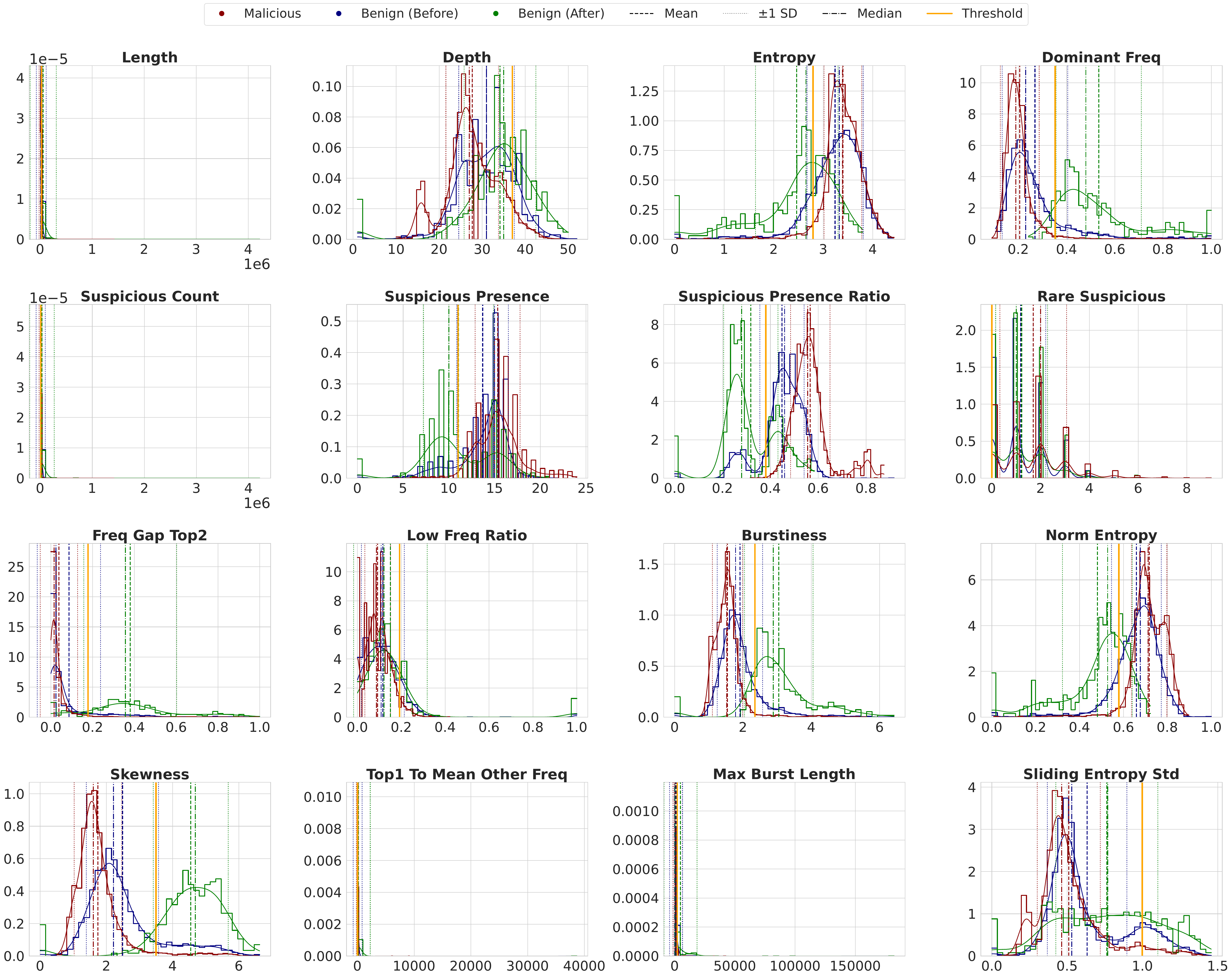}}

\caption{
Visualization of feature distribution shifts after threshold-based sanitization across $k=1$–$10$. Each subfigure shows benign removal and malware-flagging behavior at the optimal percentile threshold for that $k$.
}
\label{fig:feature_sanitization_sweep}
\end{figure}

Figure~\ref{fig:feature_sanitization_sweep} shows benign removal vs.\ malware flagged trade-offs for the same configurations for k=1 to k=10. These figures complement the numeric tables, offering a visual interpretation of separation strength.
In summary, Appendix~A and Appendix~B provide the full sweep of threshold sanitization experiments. 
While only $k=3$, $P_{80}$ is selected in the main text as the optimal balance point, these results demonstrate the systematic evaluation across all settings and justify the final design choice.

\clearpage
\twocolumn

\bibliographystyle{unsrtnat}
\bibliography{cas}

\end{document}